\documentclass[twocolumn]{aastex702}
\usepackage{pgffor}

\usepackage{CJKutf8}

\usepackage{xcolor}

\newif\ifshowedits
\showeditstrue   % <-- flip to \showeditsfalse to revert everything to normal

\shorttitle{Demographics of Accreting Protoplanets on Wide Orbits}
\shortauthors{Jiang et al.}

\received{Aug 27, 2026}
\accepted{Dec 08, 2026}

\begin{document}

\title{Deep H$\alpha$ Imaging Survey of IC 348 with the Hubble Space Telescope:\\ II. Demographics of Accreting Protoplanets on Wide Orbits}

\author[0000-0003-4006-102X, sname=Jiang]{Lillian Yushu Jiang \begin{CJK*}{UTF8}{gbsn}(蒋雨舒)\end{CJK*}}
\email{lyjiang@ucsb.edu}
\affiliation{Department of Physics, University of California, Santa Barbara, Santa Barbara, CA 93106, USA}

\author[0000-0003-2649-2288]{Brendan P. Bowler}
\affiliation{Department of Physics, University of California, Santa Barbara, Santa Barbara, CA 93106, USA}
\email{bpbowler@ucsb.edu}

\author[0000-0003-2969-6040]{Yifan Zhou}
\affiliation{Department of Astronomy, University of Virginia, Charlottesville, VA 22904, USA}
\email{yzhou@virginia.edu}

\author[0000-0001-9811-568X]{Adam L. Kraus}
\affiliation{Department of Astronomy, The University of Texas at Austin, Austin, TX 78712, USA}
\email{alk@astro.as.utexas.edu}

\author[0000-0003-2253-2270]{Sean M. Andrews}
\affiliation{Center for Astrophysics | Harvard \& Smithsonian, Cambridge, MA 02138, USA}
\email{sandrews@cfa.harvard.edu}

\author[0000-0002-7154-6065]{Gregory J. Herczeg}
\affiliation{Kavli Institute for Astronomy and Astrophysics, Peking University, Beijing 100871, China}
\email{gherczeg1@gmail.com}

\author{Lynne A. Hillenbrand}
\affiliation{Department of Astronomy, California Institute of Technology, Pasadena, CA 91125, USA}
\email{lah@astro.caltech.edu}

\author{Michael J. Ireland}
\affiliation{Research School of Astronomy \& Astrophysics, Australian National University, Canberra, ACT 2611, Australia}
\email{michael.ireland@anu.edu.au}

\author[0000-0003-3616-6822]{Zhaohuan Zhu}
\affiliation{Department of Physics and Astronomy, University of Nevada, Las Vegas, NV 89154, USA}
\email{zhaohuan.zhu@unlv.edu}

\begin{abstract}
Traditional direct imaging surveys are limited by their reliance on thermal emission, potentially biasing our understanding of planet demographics at wide separations if a substantial fraction of giant planets lose energy during accretion and form with low temperatures and luminosities. Strong H$\alpha$ emission from young accreting planets can overcome this limitation. This approach provides an alternative assessment of planet occurrence rates that is less reliant on formation history and, with sufficient sensitivity, can enable direct imaging of sub-Saturn-mass planets. We present results from a deep H$\alpha$ imaging survey to identify accreting planets around 229~members of the $\sim$2~Myr old star-forming region IC~348 using HST/WFC3-UVIS. A deep-learning image classifier is employed to distinguish real candidate companions from false positives caused by cosmic rays. One new young brown dwarf companion is identified---2MASS~J03444495+3213364~B, with a mass of $52^{+11}_{-9}\,M_{\mathrm{Jup}}$ and a projected separation of $315$~au---and upper limits are placed on H$\alpha$ line luminosities, accretion luminosities, and mass accretion rates for non-detections. Using a framework that accounts for formation conditions and accretion mechanisms, we compute survey sensitivity to accreting planets across a range of masses and separations. We place a 95\% upper limit of~5.2\% on the occurrence rate of distant accreting protoplanets to $\sim$0.08--2.6~$M_\odot$ stars in IC~348 for 5--13~$M_\mathrm{{Jup}}$ at 100--1000~au---similar to rates from direct imaging surveys targeting older stars ($\sim$10--500~Myr) in the solar neighborhood. This suggests that there is no large population of wide-orbit giant planets at early ages, nor is there a hidden population of faint cold-start planets residing just below the detection limits of thermal imaging surveys.

\end{abstract}


\section{Introduction} \label{sec:intro}
High contrast imaging explores the outer architectures of planetary systems, with sensitivity to high planet masses at young ages \citep[e.g.,][]{Bowler2016}. A growing number of giant planets on wide orbits have been detected using this technique \citep[e.g.,][]{Marois2008, Lagrange2010, Kraus2014, Macintosh2015, Bowler2017, ZJzhang2021, Franson2023, DeRosa2023, Mesa2023, Matthews2024}. 

The masses of imaged planets are typically inferred using an evolutionary model from the luminosity of the companion and the age of the system. Without a dynamical mass \citep[e.g.,][]{Brandt2019}, these estimates heavily depend on the chosen evolutionary models, each with varying initial energy and entropy immediately after formation of the planet. Under the assumption of a high-entropy (``hot start") formation scenario \citep{Baraffe2003, Burrows1997, Saumon2008}, the same measured luminosity of a planet corresponds to a lower mass than that inferred under a low-entropy (``cold start") formation scenario \citep{Marley2007, Fortney2008}. Warm-start models serve as an intermediate approach between these two extremes and assume less accretion luminosity loss during assembly \citep{Spiegel2012, Marleau2014, Mordasini2017}. Most of the current population of directly imaged giant planets is more luminous than cold-start models permit at their inferred masses and ages, suggesting they did not form via a cold-start mechanism, with 51~Eridani~b \citep{Nielsen2019}, COCONUTS~2~b \citep{ZJzhang2021} and TWA~7~b \citep{Lagrange2025} being notable exceptions that can also align with cold-start model predictions. However, the extent to which this emerging trend reflects the true population of giant planets or is a result of a strong sensitivity bias in favor of brighter, hotter planets, remains unclear.

Most past and ongoing high-contrast imaging surveys of exoplanets rely on thermal emission and can reach masses typically down to a few Jupiter masses depending on the achieved contrast and properties of the host star such as age, distance, and mass (e.g., Gemini Deep Planet Survey, \citealt{Lafreniere2007};
Planets Around Low-Mass Stars, PALMS, \citealt{Bowler2015};
the VLT/NaCo large program to probe the occurrence of exoplanets and brown dwarfs at wide orbits, \citealt{Vigan2017};
Large Binocular Telescope Interferometer Exozodi Exoplanet Common Hunt, \citealt{Stone2018};
Gemini Planet Imager Exoplanet Survey, GPIES, \citealt{Nielsen2019};
and SpHere INfrared survey for Exoplanets, SHINE, \citealt{Vigan2021}). These campaigns are largely insensitive to cold-start planets at wide separations. This has resulted in model-dependent observational constraints on long-period giant planet demographics \citep{BowlerNielsen2018}, which has made it challenging to investigate the relative importance of various planet formation pathways because a planet's thermal history can be broadly linked to its origin: planets formed through disk instability are expected to largely follow hot-start trajectories \citep{Bussmann2026}, while those that form through core accretion may follow cold-, warm-, or hot-start cooling curves depending on core mass and accretion-shock conditions \citep{Mordasini2013, Mordasini2017,Berardo2017,Marleau2019}.

Distant giant planets at hundreds to thousands of au can arise from diverse mechanisms, each leaving distinct imprints on exoplanet system architecture. Giant planets formed through gravitationally unstable disks are expected to form at tens to hundreds of au where disks can cool rapidly enough to fragment \citep{Boss1997,Bate2003}. The minimum mass for these planetary embryos is a few $M_\mathrm{Jup}$ \citep{Bate2002,Bate2005}, and a top-heavy mass distribution extending to brown dwarfs is predicted \citep{Kratter2010}. Subsequent rapid gas accretion can further increase the clump masses into the brown dwarf regime \citep{Zhu2012}. Alternatively, planets that initially form close to their host stars via core or pebble accretion \citep{Pollack1996, Johansen2017, Ormel2017, Liu2020} may be dynamically scattered to wider orbits, with lower-mass planets being preferentially scattered outward. Given the bottom-heavy mass distribution of close-in planets revealed by radial velocity surveys \citep{Cumming2008}, there could be a substantial number of low-mass planets on wide orbits \citep{Wagner2019}. In this scenario, the current census excludes cold planets that are simply too faint to detect in most imaging campaigns. Another possible mechanism is stellar flybys in dense clusters at young ages, which may either capture a free-floating planet or excite scattering among the inner planets in a system \citep{Malmberg2007, Parker2012, Li2016}. Examining planetary masses below the fragmentation limit and establishing a comprehensive and unbiased assessment of exoplanet demographics can directly constrain the origin and dynamical histories of planets at wide separations \citep[e.g.,][]{Bowler2020}.

H$\alpha$ emission at 6563 \AA\ from planetary accretion offers a way to overcome limitations associated with imaging planets in thermal emission, allowing for an alternative assessment of planet occurrence rates in a manner that is less dependent on assumptions of formation history. Supported by detailed studies on accretion processes in young brown dwarfs \citep{Muzerolle2005, Mohanty2005, Herczeg2008} and planetary-mass companions \citep[PMCs;][]{Zhou2014,Wagner2018ApJ...863L...8W, Haffert2019NatAs...3..749H, Zhou2021, Balmer2022, Close2025, Li2025}, this bright hydrogen recombination line serves as an alternative tool to identify and study protoplanets in the process of assembling. These include dim giant planets and low-mass planets---potentially even accreting sub-Saturns---that are otherwise too faint to detect by their thermal emission alone \citep[e.g.,][]{Sallum2015, Haffert2019NatAs...3..749H, Follette2023, Zhou2022}.

Detecting this signature requires targeting a population young enough for planetary accretion to remain ongoing. A rich, compact cluster also maximizes the number of systems that can be surveyed with a small number of pointings. IC~348 combines these advantages. This young pre-main-sequence cluster lies in the eastern part of the Perseus dark cloud complex and is one of the nearest sites of ongoing low- and intermediate-mass star formation \citep[e.g.,][]{Herbst2008}. It hosts over 400 confirmed members ranging from low-mass stars to brown dwarfs and planetary-mass objects, concentrated within a compact ($\sim$15$\arcmin \times$15$\arcmin$) core \citep{Herbig1998, Luhman2003, Luhman2016, Olivares2023}. We adopt a distance of $316.3 \pm 0.5$~pc, determined from the weighted-mean Gaia DR3 parallax of cluster members with reliable astrometry \citep{Jiang2026}. About half of the members show evidence of circumstellar disks from infrared excess \citep{Lada2006}, and roughly one-third are actively accreting based on H$\alpha$ line emission \citep{Jiang2026}. 

Motivated by these properties, we conducted a deep \textit{HST} WFC3/UVIS \textit{F656N} imaging survey of IC~348 to characterize accretion across the cluster and search for accreting protoplanets at wide separations. This is the second study in a series based on that survey. In Paper~I \citep{Jiang2026}, we measured H$\alpha$-based accretion rates and upper limits for cluster members with reliable H$\alpha$ photometry, characterizing the $\dot{M}$--$M_\star$ relation from the stellar to the planetary-mass regime. Here, we use the same observations to search for accreting protoplanets around IC~348 members and constrain their occurrence rate at wide orbital separations.

This study is organized as follows. Section~\ref{sec:obs} summarizes the \textit{HST} observations. Details of PSF subtraction and the deployment of a deep-learning-based image classification model to identify accreting protoplanets are described in Section~\ref{sec:searching_pp}. In Section~\ref{sec:candidates}, we discuss a new brown dwarf companion and our approach to generating a survey completeness map. Section~\ref{sec:discussion} presents the occurrence rate of protoplanets at wide separations and explores the implications for planet formation theories. Section~\ref{sec:conclusion} summarizes our findings.

\section{Observations} \label{sec:obs}
The observations and data reduction are described in detail in Paper~I \citep{Jiang2026}; here, we summarize the aspects relevant to the companion search. The survey comprises 12 orbits of \textit{HST} WFC3/UVIS imaging obtained between November 2015 and September 2016 with the narrowband \textit{F656N} filter ($\lambda_{\mathrm{eff}}=6561$~\AA; FWHM${}=17.6$~\AA) as part of program GO~14172 (PI: Bowler). A mosaic observing strategy targeted the densest region of IC~348, producing a total survey footprint of 0.036~deg$^2$ ($\sim130$~arcmin$^2$). The observations employed the \texttt{WFC3-UVIS-MOSAIC-LINE} dither pattern to cover the detector chip gap. The resulting images have a plate scale of $0.04\arcsec$~pixel$^{-1}$.

The images were processed using the standard \texttt{calwf3} pipeline, including corrections for bias, dark current, flat-field variations, and charge-transfer-efficiency losses. The calibrated exposures were then corrected for geometric distortion and combined with \texttt{AstroDrizzle}. We use the resulting \texttt{drc} images as the primary science frames for PSF subtraction and point-source detection.

Our search includes all 229 confirmed IC~348 members within the survey footprint, including 29 excluded from Paper~I because reliable primary-star photometry is not required to detect resolved companions.

\section{Search for Accreting Protoplanets}\label{sec:searching_pp}

We developed an automated image classification method to detect point sources, which enables us reliably and systematically identify new accreting planets around IC 348 members in our H$\alpha$ images. For every known member within the footprint of our survey, we produce a 150 $\times$ 150 pixel (6\arcsec $\times$ 6\arcsec) cutout, corresponding to a search radius of $3\arcsec \approx 949$~au at the adopted distance of $316.3$~pc. The $3\arcsec$ outer working angle probes bound companions out to $\sim1000$~au, beyond which contamination from background stars and unrelated cluster members increases with search area \citep[e.g.,][]{Bowler2016}. Wider sources are readily resolved in wide-field imaging \citep[e.g.,][]{Oliveira2013A&A...549A.123A,Luhman2016} and fall outside the scope of this search. A target-by-target threshold separates the cutout into two regimes: an inner contrast-limited region (Region~2), where PSF subtraction is applied to remove the host star, and an outer background-limited region (Region~1) at wider separations.

\subsection{PSF Subtraction}
We use Reference Differential Imaging (RDI) to construct and subtract a model of the host-star point-spread function (PSF) \citep{Sanghi2022}. RDI is particularly well suited to these observations because the PSF of a space-based telescope is generally more stable than that obtained with ground-based adaptive-optics imaging \citep{Ruane2019}. Candidate reference frames are selected from the IC~348 members with host-star S/N $>3$. Frames affected by cosmic rays, non-finite pixels, or resolved stellar companions are excluded through visual inspection. After these quality cuts, the final reference library contains 139 PSFs spanning a range of source brightnesses and detector positions, thereby sampling position-dependent geometric distortions and PSF variations \citep{Dressel2015}. For each science target, the RDI library comprises all 139 quality-vetted reference PSFs, excluding the target itself, when present, to prevent self-subtraction.

The stellar PSF is modeled and subtracted using the Karhunen--Lo\`eve Image Projection (KLIP) algorithm \citep{Soummer2012}. KLIP constructs an orthogonal basis of eigenimages from the reference PSF library and projects this basis onto the science target. The number of KL modes controls the aggressiveness of the subtraction: increasing the number of modes can suppress more stellar flux but can also remove or distort astrophysical signals \citep{Pueyo2015}. We test 1, 5, 10, 20, 30, and 50 KL modes using the known visual companion LRL 9 B as an empirical recovery test (Appendix Figure~\ref{fig:klmode_test}). 5 KL modes provide a suitable balance between PSF suppression and over-subtraction and are chosen for this work. The image is divided into 3-pixel-wide radial annuli without azimuthal subdivision.

\begin{figure*}
\centering
\includegraphics[width=\textwidth]{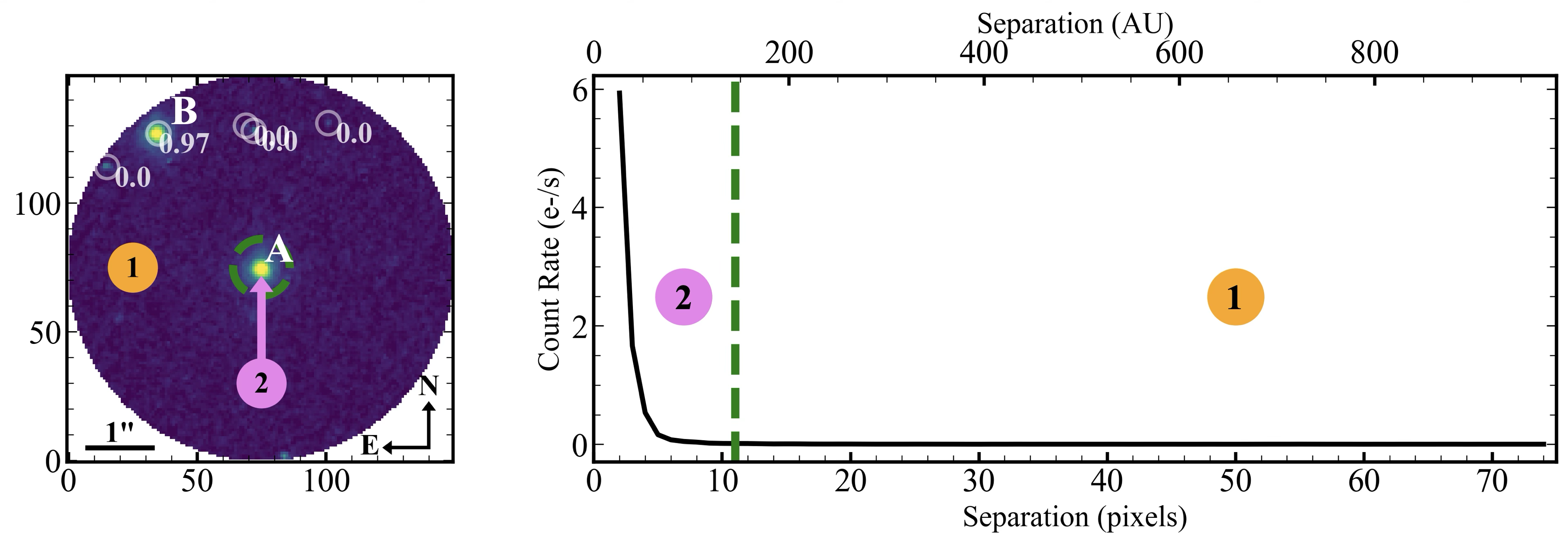}
\caption{HST F656N image cutout (left) and radial profile (right) for the LRL 42AB binary system. LRL 42A is centered in the image. LRL 42B is located to the northeast, with a probability of 0.97 of being a real PSF according to our machine learning model. The green dashed line represents the local threshold, set at 3$\sigma$ above the median local sky background. Inside this threshold is the contrast-limited region, denoted as Region 2, whereas wider separations represent the sky-limited region, denoted as Region 1.} 
\label{fig:radial_profile}
\end{figure*}

\begin{figure}[!tb]
\centering
\includegraphics[width=0.48\textwidth]{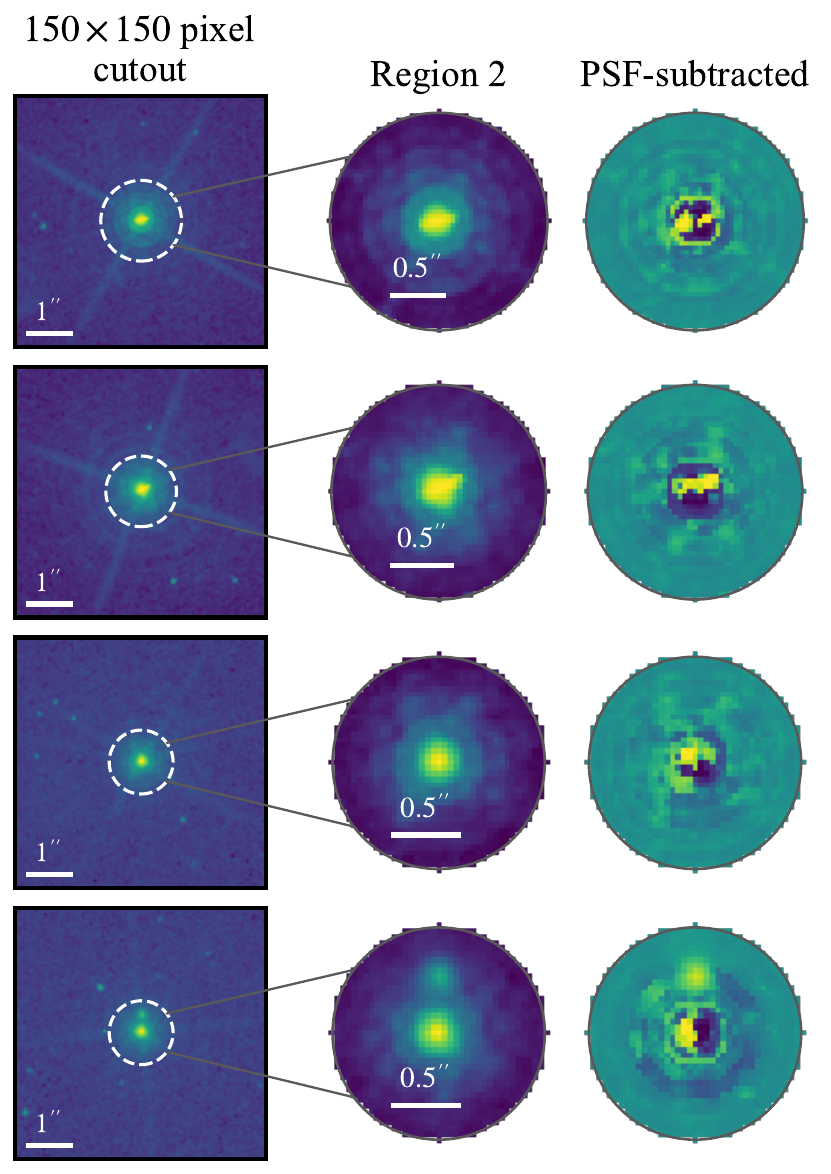}
\caption{Examples of RDI/KLIP PSF subtraction for four IC~348 systems: 2MASS~J03441912+3209313, 2MASS~J03444472+3204024, 2MASS~J03442398+3211000, and 2MASS~J03443916+3209182 (LRL~9, a visual binary identified in Paper~I), from top to bottom. The left panels show the full $150\times150$ pixel ($6\arcsec\times6\arcsec$) HST \textit{F656N} cutouts, with the dashed circles marking the locally determined boundaries of the contrast-limited Region~2. The middle panels show enlarged views of the unsubtracted images within Region~2. The right panels show the corresponding KLIP PSF-subtracted images. Yellow and purple denote positive and negative residuals, respectively.}
\label{fig:rdi_gallery}
\end{figure}

KLIP is applied out to a threshold separation that is individually computed for each source and corresponds to the transition between the contrast-limited and background-limited regimes. This threshold is defined to be where the scatter within an annulus drops below 3 times the rms of the median local sky background. Beyond this threshold, PSF subtraction is not applied to avoid oversubtraction of the sky background. Figure \ref{fig:radial_profile} shows an example of this locally defined threshold as a function of separation for one representative source, 2MASS~J03444207+3209009 (LRL~42). Representative RDI/KLIP reductions for four systems are shown in Figure~\ref{fig:rdi_gallery}.

\subsection{Distinguishing Cosmic Rays from Point Sources}
We adopted a two-point dither pattern for each \textit{HST} pointing to accommodate storage and
buffer-dump constraints while maximizing field-of-view coverage for the survey. This introduces
significant contamination from cosmic rays (CRs), which are otherwise generally well removed with finer
dither patterns. CRs are difficult to reject by visual inspection because their morphology is diverse
\citep{zhang2020}: a CR arriving at normal incidence to the detector plane can closely resemble a real
PSF. CR signals must therefore be carefully identified to distinguish them from potential planet
signals.

After PSF subtraction, we identify sources with SNR $>5$ using the Python \texttt{DAOStarFinder}
function assuming an aperture radius of 3 pixels \citep[approximately twice the \textit{HST} FWHM at
656~nm;][]{daophot1987}. For each detected source, we generate a $10 \times 10$~pixel cutout centered on
the feature of interest. These sources could represent true positives (real PSFs) or false positives
(CRs). The large number recovered in our background-limited images (1451) makes source-by-source visual
vetting impractical and motivates an automated approach. We treat this as an image
classification problem, described below.

\subsubsection{Training Sample}
Our approach to distinguish cosmic rays from real H$\alpha$ point sources is to use a convolutional neural network (CNN) that performs probabilistic image classification. In machine learning, a training set is used to teach models to recognize patterns and make decisions; it serves as the foundational dataset from which the model learns and refines its algorithms \citep{hastie01statisticallearning}. To ensure the training dataset is representative of real sources in the image, we create scaled-down versions of the stellar PSF to serve as analogs for the protoplanet PSF. Additionally, CR events that occurred beyond 3$\arcsec$ from the known cluster members, but were captured within the same image, are randomly selected from the 12 orbits. This approach allows us to incorporate a diverse range of PSF and CR scenarios in the training dataset, ensuring that it accurately represents the different sources of signal and noise present in the data. 

\begin{figure*}[!tb]
\centering
\includegraphics[width=\textwidth]{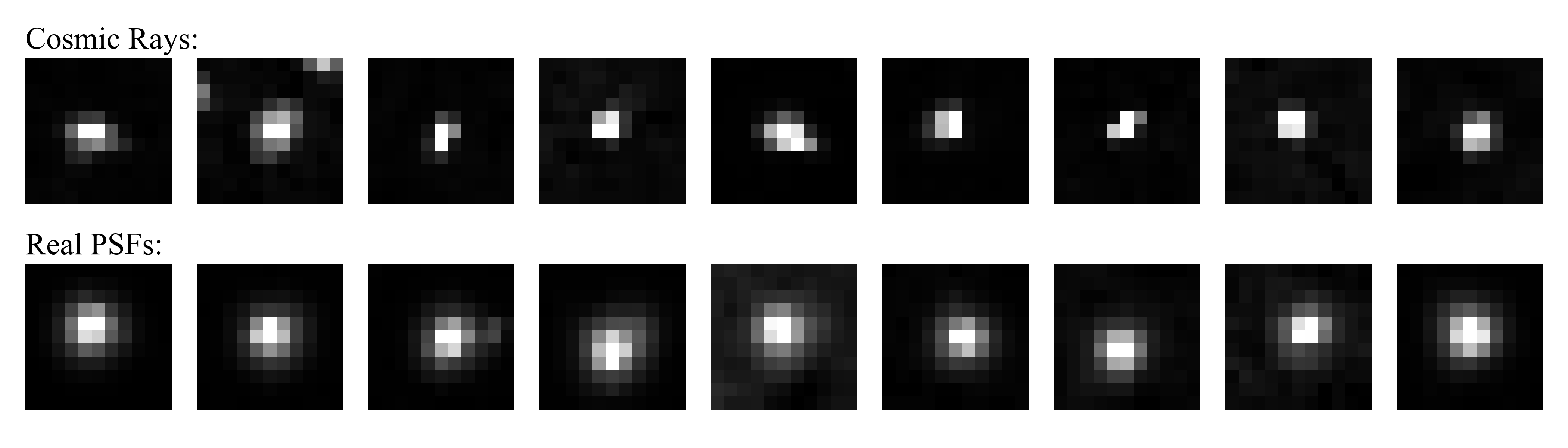}
\caption{Example image stamps from the training set showing cosmic rays (top row) and real PSFs (bottom row). Cosmic rays typically appear as small, sharp, and irregularly shaped features, often limited to a few pixels with steep intensity gradients and asymmetric structure. In contrast, real PSFs are broader, symmetric, and follow a roughly Gaussian radial profile. These morphological differences enable the CNN model to distinguish between cosmic rays and real PSF sources.}
\label{fig:cr_psf_example}
\end{figure*}

In the contrast-limited region (See Region 2 in Figure \ref{fig:radial_profile}), where the subtraction of stellar light significantly distorts the remaining signals, we apply injection-recovery tests using undistorted PSF and CR signals at random positions within the region but find that the machine learning model does not perform reliably at these close separations, likely due to the small number of available frames and the substantially different residual morphology after PSF subtraction. Therefore, the PSF-subtracted Region~2 images are inspected visually, and all bona fide point sources identified there are included in the catalog of close visual binaries presented in Paper~I. The automated source classification is restricted to the sky-limited Region~1, as defined in Figure~\ref{fig:radial_profile}. The dataset is randomly divided into two subsets: 75\% used to train the model and 25\% reserved for testing its performance on unseen data. Mini-batch training is used to balance computational efficiency and convergence stability, with a batch size of 42 \citep{Bottou2010LargeScaleML, Goodfellow-et-al-2016}. In the sky-limited region, there are 106 PSF images and 1663 CR training images (Figure \ref{fig:cr_psf_example}). Random on-the-fly horizontal and vertical flips are applied to each PSF image to improve orientation invariance. The augmented images are shuffled to randomize their order and reduce training bias \citep{Goodfellow-et-al-2016}.

\subsubsection{Model Architecture}
We implement a CNN model with the open source machine learning platform \texttt{TensorFlow} \citep{tensorflow2015-whitepaper} to carry out the binary image classification problem. The model predicts whether a given source is more likely to be PSF-like or CR-like, based on its patterns and features. The architecture includes two convolutional layers with 32 filters of 3$\times$3 to extract the features of an image by scanning through the image with filters. Each layer uses a ReLU activation function---a non-linear function that outputs the input directly if it is positive, and zero if it is negative---to introduce non-linearity in the network and allow the model to learn complex patterns. Max-pooling layers are then applied to downsample feature maps and reduce dimensionality. The final output layer employing softmax activation delivers a probability over the two possible class outcomes. Specifically, it will output a value ranging from 0 to 1 for each source, where 1 indicates a PSF-like source and 0 indicates a CR-like source. A limitation of this method is that it assumes each detection is either a cosmic ray or a point source, while some cases, such as marginally resolved binaries or cosmic rays coincident with stellar PSFs, fall between these categories and may be incorrectly classified.

\subsubsection{Model Performance}
\begin{figure}[!tb]
\centering
\includegraphics[width=0.55\textwidth]{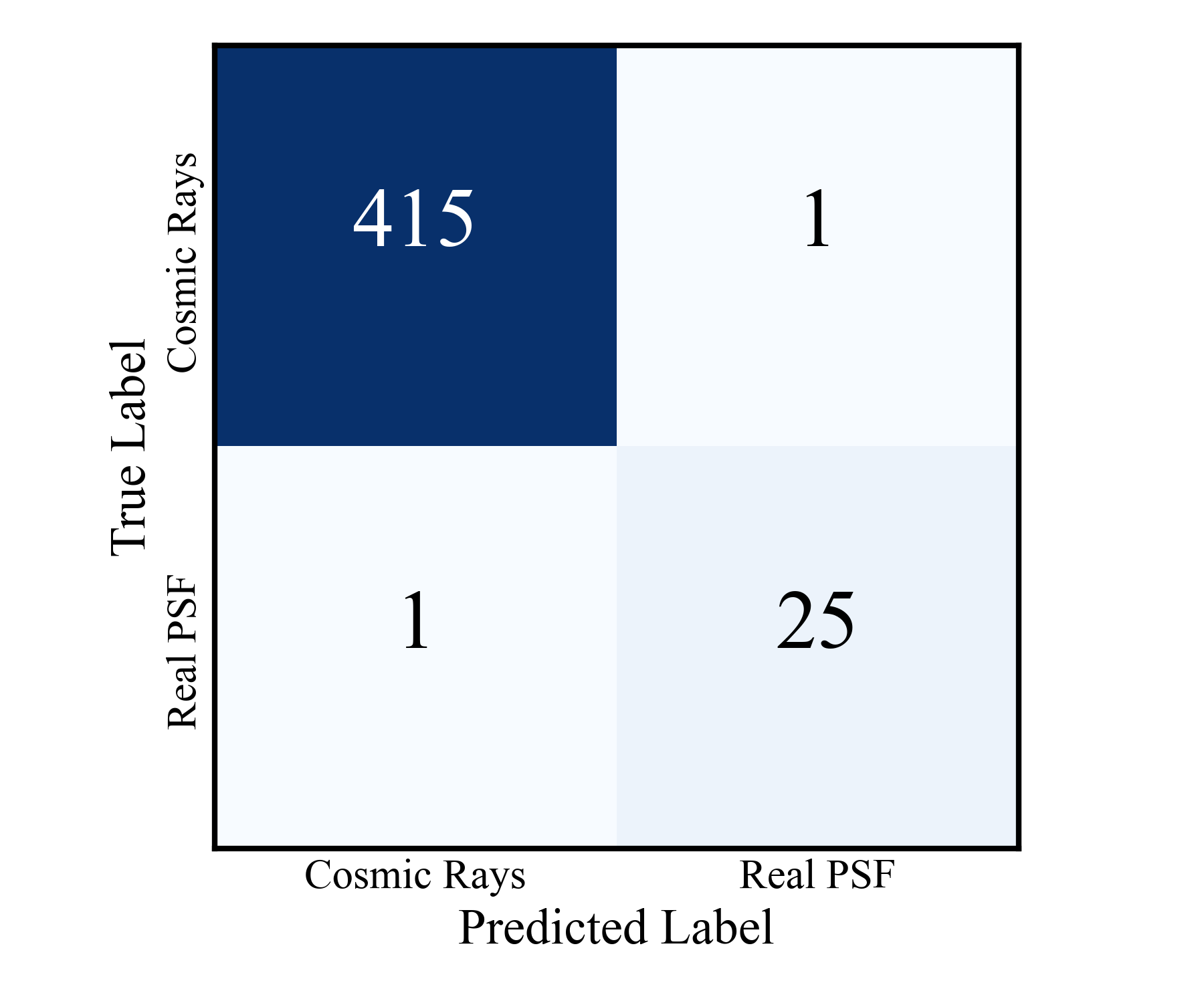}
\caption{Confusion matrix comparing the true labels in the validation set and predicted labels produced by the CNN classifier. Each entry represents the number of sources classified into a given category. The model correctly identifies 415 of 416 cosmic rays and 25 of 26 real PSFs, with only one misclassification in each class.}
\label{fig:confusion_matrix}
\end{figure}

The performance of our model is assessed using a confusion matrix, which offers a more informative evaluation than accuracy alone by distinguishing between correct and incorrect classifications for each class. The model correctly classifies 415 of 416 cosmic rays and 25 of 26 real PSFs in the validation
set (Figure~\ref{fig:confusion_matrix}), corresponding to a false-negative rate (true PSFs misclassified
as CRs) of 3.8\% and a false-positive rate (CRs misclassified as PSFs) of 0.2\%. We define a threshold probability of 0.9 for candidate selection, chosen to balance the trade-off between missing true positives and rejecting false positives. Out of 1451 sources classified, 44 are identified as candidates. (Further vetting is described in detail in Section \ref{sec:candidates}). 

As an example, the left image in Figure \ref{fig:radial_profile} shows nearby detected sources and their corresponding probabilities for the LRL 42AB binary system (2MASS J03444207+3209009). The binary component LRL 42B, located northeast of LRL 42A, is identified as a likely real PSF with a probability of 0.97, while other features resembling cosmic rays have low probabilities near 0.0.

A limitation of this approach is that the classifier assumes that each detection is either a cosmic ray or an isolated point source. It may therefore miss marginally resolved pairs in  hierarchical triples.

\section{Companion Candidates}\label{sec:candidates}
Among the 229 IC 348 members examined in this study, we identify 44 candidate companions spanning 0.7--3\arcsec\ using image classification techniques. To determine whether these correspond to previously known sources, we cross-match the
candidates against the substellar companion search of \citet{Luhman2005}, who
imaged IC 348 members with WFPC2 in F791W and F850LP and classified point
sources near each member as field stars or candidate cluster companions using a
WFPC2 color-magnitude diagram. We additionally query SIMBAD\footnote{\url{http://simbad.u-strasbg.fr/simbad/}} for source classifications and literature identifications. Together, these checks identify 10 of the 44 candidates as known companions or background stars. Table~\ref{tab:candidate_vetting} in Appendix~\ref{sec:vetting} lists the known candidates with its host, classifier probability, and relative astrometry. The remaining 34 candidates are then vetted using \texttt{flc} images, the processed frames from \texttt{calwf3} (not dither-combined). The number of \texttt{flc} frames for each target depends whether the candidate falls within the mosaics overlap region and ranges from 2 to 6 \texttt{flc} exposures. A candidate is treated as a real source if it satisfies the following criteria, with
Figure~\ref{fig:candidate_vetting_examples} in Appendix~\ref{sec:vetting} showing a
representative example of each case:

(1) The source must be detected in all raw \texttt{flc} exposure frames. Sources appearing in only one frame are excluded. This step leads to the exclusion of 24 candidates.

(2) The source must have a consistent separation and position angle (PA) across all raw \texttt{flc} frames. The 10 known binaries among the 44 candidates are used to estimate the characteristic uncertainties in PA and separation we can expect real sources to have. To calibrate the astrometric uncertainties, we measure the positions of known binaries in all individual \texttt{flc} frames. For each binary, we measure the separation and position angle (PA) independently in each frame and calculate the absolute differences between frames. We adopt representative astrometric uncertainties of $0.09$ pixel ($0.0036\arcsec$) in separation and $0.44^\circ$ in PA, empirically derived from the distribution of astrometric offsets measured for previously known binaries. For candidate companions, we then measure the centroids of both the host and the companion in all frames and test whether their relative positions are consistent within 3$\sigma$ of these adopted uncertainties. This procedure excludes an additional 8 candidate companions as being cosmic rays.

(3) Variability is assessed across available \texttt{flc} frames. Targets covered by a single drizzled image have two exposures separated by 12--69 minutes. As a final test, we compare the consistency of brightness levels of real sources and candidates. Accreting planets can exhibit large brightness variations of hundreds of percent over timescales ranging from months to years \citep{Zhou2021, Bowler2025}, while on shorter timescales (hours to days), an average variability of several tens of percent has been observed, such as in GQ Lup b \citep{Demars2023}. Given that our two exposures are separated by less than one hour, we adopt this 30\% variability as a threshold. Applying this criterion, we carefully reject 1 source displaying variability beyond this threshold.

Applying these criteria yields one candidate companion, 2MASS J03444495+3213364 B. Below, we characterize the system, assess whether the companion is a bound brown dwarf, and infer its mass accretion rate based on its H$\alpha$ line luminosity. This newly identified young brown dwarf companion provides an empirical validation of our detection pipeline, demonstrating its ability to recover bona fide companions before we interpret the survey's nondetections statistically.

% We only include sources that are located in the sky-limited region up to search radius of 75 pixels to ensure a fair comparsion because signals are not distorted due to PSF subtraction here. 
\subsection{2MASS J03444495+3213364 B: A New Brown Dwarf Companion}

2MASS J03444495+3213364 (also known as LRL~112) is a spectroscopic binary system with an M3.7 host star and a mass ratio of $0.94\pm0.05$ \citep{Fernandez2017,Kounkel2019}. Our survey identifies a point source approximately $1\arcsec$ from the unresolved Aa--Ab spectroscopic binary with a probability of 0.998 of having a PSF-like morphology.

\subsubsection{Astrometry and Physical Association}

Relative astrometry is determined from the mean of the two individual HST/WFC3 UVIS measurements, whose sample standard deviations are 2.20~mas in separation and $0.080^\circ$ in PA. Following the astrometric error-budget framework of \citet{Bowler2018}, these measurement uncertainties are combined in quadrature with the plate-scale calibration uncertainty associated with a scale of $39.773\pm0.003$~mas~pixel$^{-1}$ \citep{2011PASP..123..622B} and a residual geometric-distortion uncertainty of 2~mas per source per coordinate \citep{Pagul2024}. The resulting angular separation is $0.9970\pm0.0036\arcsec$, and the PA is $354.20\pm0.18^\circ$. This corresponds to a projected separation of $315.3\pm1.2$~au at the adopted distance of IC~348.

Both 2MASS J03444495+3213364 A, the unresolved Aa--Ab spectroscopic binary (Gaia DR3 source ID 216705190554952832), and the wide companion B (Gaia DR3 source ID 216705190556558592) are independently recovered in Gaia DR3 with well-behaved astrometric solutions (RUWE $=1.166$ and $1.026$, respectively). Their parallaxes, $\varpi_{\rm Aab}=3.169\pm0.116$~mas and $\varpi_{\rm B}=3.276\pm0.466$~mas, agree within $0.22\sigma$. The proper motion of component B, $(\mu_{\alpha*},\mu_{\delta})=(+4.936\pm0.556,-6.509\pm0.328)\,\mathrm{mas\,yr^{-1}}$, is consistent with that of the unresolved Aab subsystem, $(+4.127\pm0.133,-6.332\pm0.085)\,\mathrm{mas\,yr^{-1}}$, with a difference of $1.58\sigma$. At the Gaia DR3 reference epoch of 2016.0, the relative positions of Aab and B yield a separation of $0.99338\pm0.00024\arcsec$ and a PA of $354.27\pm0.02^\circ$ \citep{gaiamission,Gaiadr3}.

The 2MASS J03444495+3213364 Aab--B system was previously imaged and resolved with HST/WFPC2 in the \textit{F814W} filter under program GO~11544 (PI: A.~Kraus), providing an earlier astrometric epoch. From the eight individual exposures obtained at epoch 2008.568, we measure a separation of $0.9965\pm0.0097\arcsec$ and a PA of $354.29\pm0.43^\circ$. The uncertainties combine the frame-to-frame scatter with the plate-scale calibration uncertainty and residual geometric-distortion uncertainty in quadrature, following \citet{Bowler2018} and adopting the HST calibration uncertainties reported by \citet{2021PASP..133f4505C}. The relative astrometry from HST/WFPC2 \textit{F814W}, Gaia DR3, and HST/WFC3 \textit{F656N} is mutually consistent and shows no significant evolution in separation or PA. Together with the consistent Gaia parallaxes and proper motions, these measurements support a physical association between the Aab subsystem and component B.

\subsubsection{Photometry and Physical Properties}

Gaia DR3 reports a mean magnitude of $G=19.0381\pm0.0034$~mag for component B. No $G_{\rm BP}$ or $G_{\rm RP}$ photometry is available. This is likely caused by blending with the brighter Aab subsystem: Gaia's BP/RP windows span approximately $3.5\arcsec\times2.1\arcsec$, and sources separated by less than approximately $1.05\arcsec$ are expected to be blended at all scan angles \citep{Riello2021}.

\begin{figure}
\centering
\includegraphics[width=0.47\textwidth]{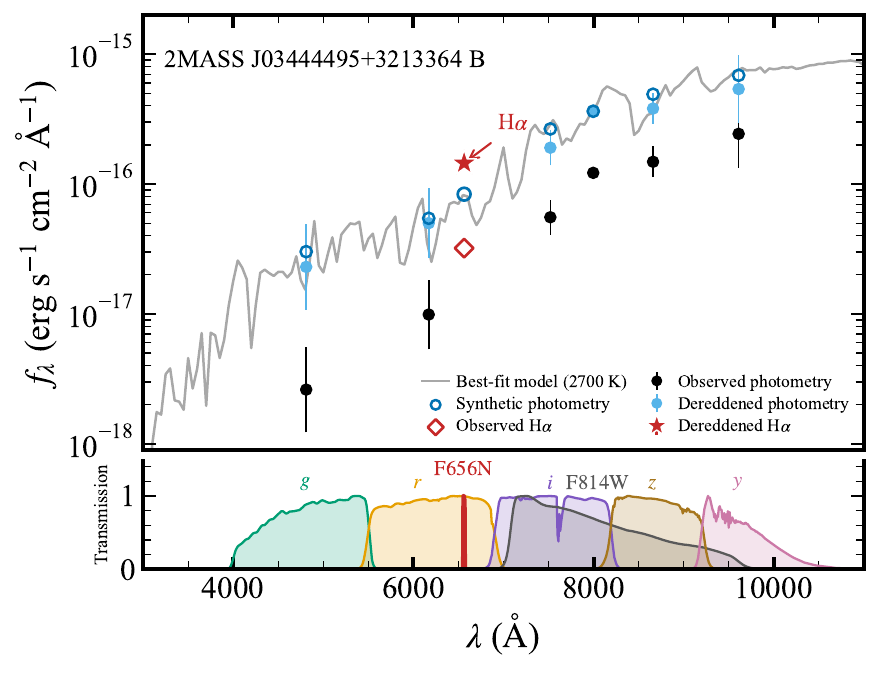}
\caption{SED of the new brown dwarf companion 2MASS~J03444495+3213364~B. Observed broadband photometry is shown as black circles, and the corresponding dereddened photometry, assuming the extinction measured toward the host ($A_V=2.0$~mag), is shown as filled blue circles. The gray curve represents the best-fitting $T_{\mathrm{eff}}=2700$~K model spectrum, with its synthetic photometry marked by open blue circles. The observed and dereddened HST/WFC3 \textit{F656N} measurements are shown as an open red diamond and a red star, respectively; the excess above the synthetic \textit{F656N} continuum traces H$\alpha$ emission. The lower panel shows the filter-transmission curves, each normalized to its maximum transmission.}
\label{fig:new_bd_sed}
\end{figure}

We construct the optical SED of 2MASS J03444495+3213364 B using archival Pan-STARRS1 \textit{grizy} and HST/WFPC2 \textit{F814W} imaging, together with our HST/WFC3 \textit{F656N} H$\alpha$ measurement (Figure~\ref{fig:new_bd_sed}). 2MASS J03444495+3213364 AB appears extended and marginally resolved in the red-optical Pan-STARRS1 \textit{grizy} images \citep{Chambers2016}. We measure separate photometry for the brown dwarf companion from the blended Pan-STARRS1 images by simultaneously fitting two PSFs with a variable brightness ratio and fixed separation and position angle, as measured from our dataset.

To construct realistic empirical PSF models, we select 25 single-star systems in IC~348 with magnitudes comparable to that of the LRL~112 host and retrieve their \textit{grizy}-band images from the Pan-STARRS1 archive. Because our goal is to measure the relative brightness ratio between the host and the companion, we use the same PSF model for both components. For each trial, a random PSF from the single-star sample is scaled to match the host's peak flux, and a duplicate of this PSF is inserted at the expected companion location with a range of relative intensity ratios. We then compute the residuals between the data and model and identify the flux ratio that minimizes the RMS of the residual image.

This fitting procedure is repeated 20 times while changing the separation and position angle within their respective uncertainties ($\pm0.002\arcsec$ and $\pm0.08^\circ$). The median of the resulting best-fit flux ratios is adopted as the final value, and the standard deviation among the trials is taken as the uncertainty. The flux ratios are converted to magnitude differences, and, assuming that the Pan-STARRS1 photometry represents the blended light of both components, we derive the companion's photometry in each band based on these flux ratios\footnote{Defining the companion-to-host flux ratio as $r_\lambda=F_{B,\lambda}/F_{A,\lambda}$, the magnitude difference is $\Delta m_\lambda=-2.5\log r_\lambda$. Because $F_{{\rm tot},\lambda}=F_{A,\lambda}+F_{B,\lambda}$, the companion magnitude is $m_{B,\lambda}=m_{{\rm tot},\lambda}-2.5\log[r_\lambda/(1+r_\lambda)]$.} We obtain $\Delta m_g=2.86\pm0.88$~mag, $\Delta m_r=2.90\pm0.72$~mag, $\Delta m_i=2.69\pm0.36$~mag, $\Delta m_z=2.30\pm0.36$~mag, and $\Delta m_y=2.22\pm0.75$~mag.

To measure the \textit{F814W} flux, we use products from the \textit{Hubble Legacy Archive} (HLA)\footnote{\url{https://hla.stsci.edu/}; \url{https://hla.stsci.edu/hla_faq.html}}, which provides uniformly processed WFPC2 archival data as calibrated images in units of electrons~s$^{-1}$. Aperture photometry is performed using a circular aperture with a radius of $0.30\arcsec$ (3.0 WF pixels), and the resulting count rates are corrected using an encircled-energy fraction of 0.88 based on Table~2(b) of \citet{Holtzman1995}. We adopt a PHOTFLAM value of $3.56\times10^{-19}~\mathrm{erg~cm^{-2}~\text{\AA}^{-1}~electrons^{-1}}$ from the WFPC2 image header to convert the measured count rate to flux density, yielding $f_\lambda=1.23\times10^{-16}~\mathrm{erg~s^{-1}~cm^{-2}~\text{\AA}^{-1}}$ for component B.

An extinction of $A_V=2.0\pm0.4$~mag is measured for the host (see Section~3.3 in Paper~I), and we assume that the companion is subject to the same line-of-sight extinction. The best-fit effective temperature is $2700^{+300}_{-200}$~K given the extinction-corrected \textit{grizy} and \textit{F814W} photometry. Fitting only the redder optical bands ($i$, \textit{F814W}, $z$, and $y$) to test for contamination by a blue accretion excess yields the same best-fit temperature of $2700^{+700}_{-1000}$~K, albeit with substantially larger uncertainties.

The mass of 2MASS J03444495+3213364 B is estimated from its extinction-corrected absolute $i$-band magnitude using a Monte Carlo interpolation of the BHAC15 pre-main-sequence evolutionary models \citep{BHAC15}. We generate 5000 realizations by drawing from Gaussian distributions of $i=18.85\pm0.34$~mag, $A_V=2.0\pm0.4$~mag, cluster distance $d=316.3\pm0.5$~pc, and age $2.0\pm0.5$~Myr. For each realization, we calculate the extinction-corrected absolute magnitude and interpolate the mass from the age--absolute-magnitude model grid. This yields a mass of $52^{+11}_{-9}~M_{\mathrm{Jup}}$.\footnote{We retain 2~Myr for consistency with Paper~I and \citet{Luhman2003}, also consistent with the 2--3~Myr adopted by \citet{alma2018}, and assume a Gaussian age uncertainty of 0.5~Myr. Older age estimates have also been reported for IC~348, including $\sim$6~Myr based on semi-empirical pre-main-sequence isochrones \citep{Bell2013} and $5\pm2$~Myr based on comparison with the low-mass stellar sequence of Upper Sco \citep{Luhman2024}. For comparison, at an age of 6~Myr, the inferred companion mass is $78^{+27}_{-21}~M_{\mathrm{Jup}}$, near the hydrogen-burning limit.} At the adopted age of 2~Myr, the resulting mass ratio, $q=M_{\rm B}/M_{\rm Aab}=0.095^{+0.021}_{-0.016}$, is low for stellar binaries \citep{Duchene2013,Ward-Duong2015}, but comparable to those of some known wide brown dwarf companions \citep[e.g.,][]{Deacon2014}.

\subsubsection{H$\alpha$ Emission and Accretion}

The source is detected in both individual HST/WFC3 UVIS \texttt{flc} exposures with consistent relative astrometry. Its F656N flux densities are $(3.31\pm0.14)\times10^{-17}$ and $(3.11\pm0.14)\times10^{-17}$~erg~s$^{-1}$~cm$^{-2}$~\AA$^{-1}$, respectively, corresponding to a difference of 6.1\%.

Although LRL~112~B exhibits H$\alpha$ emission above the estimated photospheric continuum, its inferred accretion luminosity ($\log_{10}(L_{\mathrm{acc}}/L_{\mathrm{bol}})=-3.04^{+0.45}_{-0.49}$) lies only $\sim0.4\sigma$ above the level expected from chromospheric emission at its temperature \citep{Manara2017}. We therefore cannot distinguish weak accretion from chromospheric activity.

The H$\alpha$ excess is computed following Section~4 of Paper~I. Assuming this excess arises from accretion, the accretion luminosity and mass accretion rate are derived using the same methodology, adopting the $L_{\mathrm{acc}}$--$L_{\mathrm{H}\alpha}$ relation of \citet{2017A&A...600A..20A} and the magnetospheric accretion relation of \citet{Gullbring1998} with $R_{\rm in}=5R_\star$. This gives $\log_{10}(L_{\mathrm{H}\alpha,\mathrm{excess}}/L_\odot)=-5.48^{+0.20}_{-0.31}$, $\log_{10}(L_{\mathrm{acc}}/L_\odot)=-4.48^{+0.49}_{-0.52}$, and $\log_{10}[\dot{M}/(M_\odot\,\mathrm{yr}^{-1})]=-10.82^{+0.49}_{-0.57}$. Under this assumption, these values align with the empirical $L_{\mathrm{acc}}$--$M_\star$ and $\dot{M}$--$M_\star$ relations observed for low-mass members of IC~348, suggesting that the companion would accrete at a rate consistent with other young brown dwarfs in the cluster.

\begin{table*}[!t]
\caption{Properties of the 2MASS J03444495+3213364 Aab--B System}
\resizebox{\textwidth}{!}{
\begin{tabular}{lccc}
\hline\hline
\textbf{Parameter}
& \textbf{Primary (Aab)}
& \textbf{Secondary (B)}
& \textbf{Reference} \\
\hline
\multicolumn{4}{c}{Physical Properties} \\
\hline

Age (Myr)
& \multicolumn{2}{c}{$2.0\pm0.5$}
& \citealt{Luhman2003} \\

Gaia-inferred distance (pc)
& $309^{+24}_{-21}$
& $331^{+50}_{-39}$
& \citealt{Bailer-Jones2021AJ....161..147B} \\

Adopted cluster distance (pc)
& \multicolumn{2}{c}{$316.3\pm0.5$}
& This work \\

$\mu_{\alpha*}$ (mas yr$^{-1}$)
& $4.127\pm0.133$
& $4.936\pm0.556$
& \citealt{Gaiadr3} \\

$\mu_{\delta}$ (mas yr$^{-1}$)
& $-6.332\pm0.085$
& $-6.509\pm0.328$
& \citealt{Gaiadr3} \\

Projected separation (au)
& \multicolumn{2}{c}{$315.3\pm1.2$}
& This work \\

Spectral type
& M3.7
& --
& \citealt{Kounkel2019} \\

Mass
& $0.27\,M_\odot+0.25\,M_\odot$
& $52^{+11}_{-9}\,M_{\mathrm{Jup}}$
& Aab: \citealt{Kervella2022}; B: This work \\

$T_{\mathrm{eff}}$ (K)
& $3151\pm10$\tablenotemark{a}
& $2700^{+300}_{-200}$
& Aab: \citealt{Cottaar2014}; B: This work \\

$A_V$ (mag)
& \multicolumn{2}{c}{$2.0\pm0.4$}
& This work \\
\hline

\multicolumn{4}{c}{Photometry} \\
\hline

$g$\tablenotemark{b} (mag)
& $20.27\pm0.03$
& $23.14\pm0.82$
& \citealt{Chambers2016}, This work \\

$r$\tablenotemark{b} (mag)
& $18.26\pm0.01$
& $21.15\pm0.67$
& \citealt{Chambers2016}, This work \\

$i$\tablenotemark{b} (mag)
& $16.16\pm0.01$
& $18.85\pm0.34$
& \citealt{Chambers2016}, This work \\

$z$\tablenotemark{b} (mag)
& $15.14\pm0.01$
& $17.48\pm0.30$
& \citealt{Chambers2016}, This work \\

$y$\tablenotemark{b} (mag)
& $14.48\pm0.01$
& $16.71\pm0.65$
& \citealt{Chambers2016}, This work \\

\textit{F814W}\tablenotemark{c} (mag)
& $15.34\pm0.02$
& $17.44\pm0.03$
& This work \\

\textit{F656N}\tablenotemark{d} (mag)
& $16.68\pm0.03$
& $19.32\pm0.05$
& This work \\

$J_{\mathrm{2MASS}}$ (mag)
& $12.61\pm0.02$
& --
& \citealt{2mass} \\

$H_{\mathrm{2MASS}}$ (mag)
& $11.75\pm0.02$
& --
& \citealt{2mass} \\

$K_{\mathrm{s,2MASS}}$ (mag)
& $11.35\pm0.02$
& --
& \citealt{2mass} \\

WISE \textit{W1} (mag)
& $11.02\pm0.03$
& --
& \citealt{Cutri2012} \\

WISE \textit{W2} (mag)
& $10.73\pm0.02$
& --
& \citealt{Cutri2012} \\

\hline

\multicolumn{4}{c}{Accretion Properties} \\
\hline

$L_{\mathrm{H}\alpha,\mathrm{excess}}$ ($L_\odot$)
& $(2.5^{+3.3}_{-2.2})\times10^{-5}$
& $(3.3^{+1.9}_{-1.7})\times10^{-6}$
& This work \\

$L_{\mathrm{acc}}$ ($L_\odot$)
& $(4.3^{+11.6}_{-3.1})\times10^{-4}$
& $(3.3^{+6.8}_{-2.3})\times10^{-5}$
& This work \\

$\dot{M}$ ($M_\odot\,\mathrm{yr}^{-1}$)
& $(7.4^{+20.5}_{-5.4})\times10^{-11}$
& $(1.5^{+3.1}_{-1.1})\times10^{-11}$
& This work \\

\hline
\end{tabular}
}

\tablenotetext{a}{The uncertainty in the Aab effective temperature is
the formal uncertainty reported in the IN-SYNC catalog.}

\tablenotetext{b}{The Pan-STARRS1 \textit{grizy} photometry of Aab and B was
derived by decomposing the unresolved system photometry using the measured
component flux ratios. Magnitudes are reported in the AB system.}

\tablenotetext{c}{The HST/\textit{F814W} magnitudes are the means of measurements
from eight individual WFPC2 exposures; the uncertainties are their sample
standard deviations. Magnitudes are reported in the VEGAMAG system.}

\tablenotetext{d}{The HST/\textit{F656N} magnitudes are the means of measurements
from two individual WFC3/UVIS exposures. The quoted uncertainties represent
the frame-to-frame scatter. Magnitudes are
reported in the VEGAMAG system.}

\end{table*}

\begin{figure}
\centering
\includegraphics[width=0.5\textwidth]{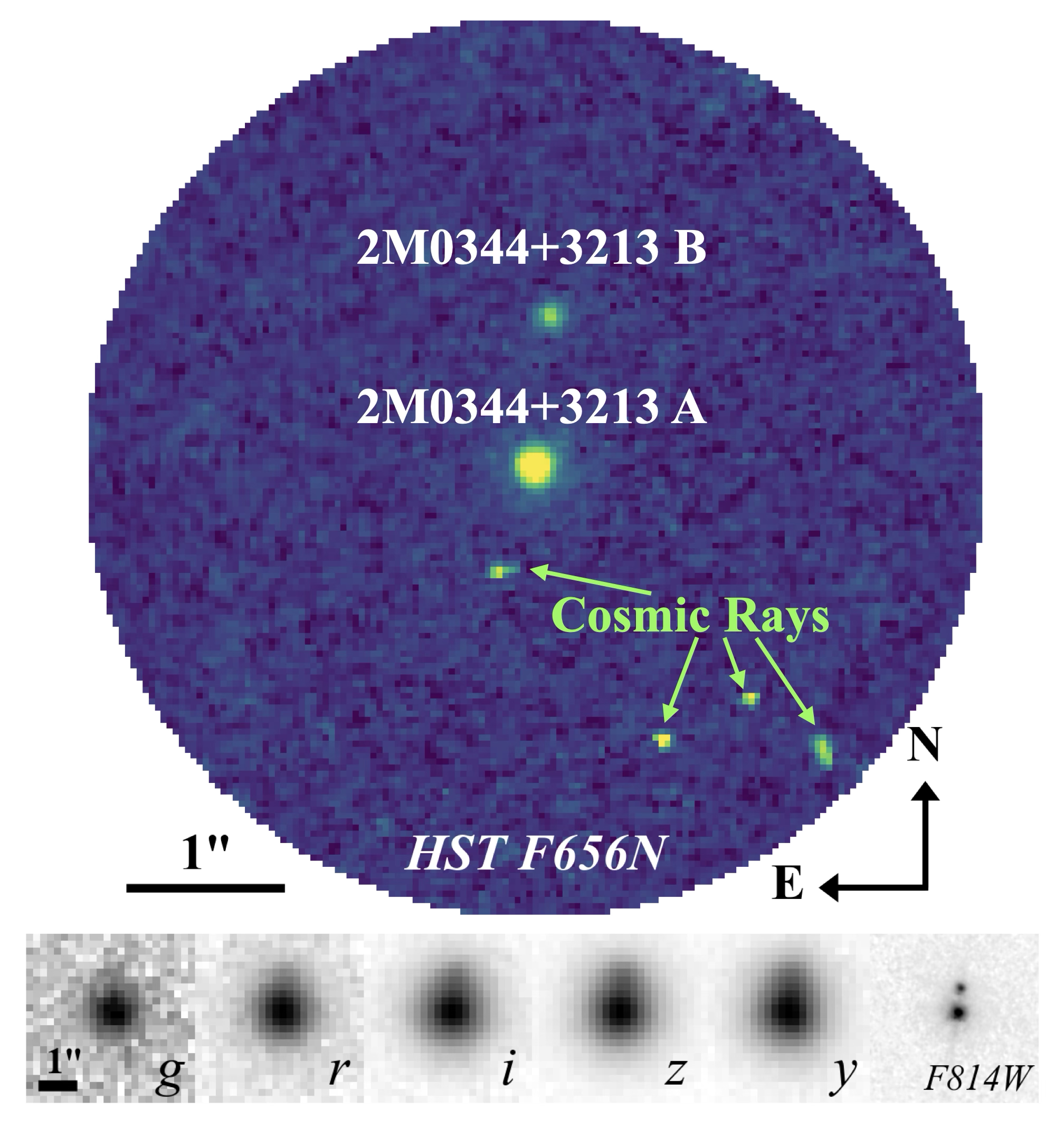}
\caption{The new brown dwarf 2MASS J03444495+3213364 B as seen in HST/WFC3 UVIS \textit{F656N} (top panel). The bottom panel displays co-added images in each \textit{grizy} band from the Pan-STARRS survey and HST WFPC2 \textit{F814W} images from HST GO 11544. The image cutouts for the PS1, HST \textit{F656N}, and \textit{F814W} images are \(6\arcsec \times 6\arcsec\) in size. 2MASS J03444495+3213364 A and B are not resolved in blue optical PAN-STARRS1 images, but they are extended and marginally resolved in the red optical Pan-STARRS bandpasses and easily resolved with HST. }
\label{fig:new_bd}
\end{figure}

Altogether, we identified one new brown dwarf companion in our program but did not uncover any
accreting planets. The absence of accreting planets can nevertheless be used to derive an upper limit
on the occurrence rate of accreting planets among members of IC~348. To evaluate the survey's
sensitivity in the sky-limited region, it is necessary to convert observed characteristics like
H$\alpha$ limiting flux and on-sky separation into physical parameters such as mass, mass accretion
rate, and semi-major axis.

\subsection{Contrast Curve}\label{sec:contrast}
For Region~1, the outer sky-background-limited part of each target, 5$\sigma$ contrast curves for all
229 targets are assembled to convert count rates into limiting H$\alpha$ fluxes using the
\texttt{PHOTFLAM} calibration and the effective F656N bandpass. The resulting inner separations have a
median of $0.20\arcsec$ and range from $0.04\arcsec$ to $1.04\arcsec$ across the sample.
These limits are dereddened at 6563~\AA\ using each host's $A_V$ from Paper~I and the
\citet{ccm1989} extinction law with $R_V=3.1$, assuming that companions experience the same
line-of-sight extinction as their hosts. These limiting fluxes are then converted into detection
limits on mass accretion rate and planet mass using the framework described in
Section~\ref{sec:mass-mdot-degeneracy}.

\subsection{Estimating Mass Accretion Rates and Masses}\label{sec:mass-mdot-degeneracy}
The conversion of contrast into constraints on companion mass and separation differs for H$\alpha$
imaging surveys compared to traditional direct-imaging planet-search programs in thermal emission.
In H$\alpha$ observations, the detectability depends on photospheric brightness, accretion rate, and
accretion structure. In contrast, thermal-emission surveys probe the intrinsic photospheric flux, where
the contrast directly maps to mass through evolutionary cooling models. To determine detection
probabilities and subsequently assess population characteristics for protoplanets, it is necessary to
take into account how their masses and accretion rates influence the luminosities observed in the
accretion-tracing spectral line. The survey sensitivity is calculated by combining the photospheric contribution with the accretion framework detailed
in \citet{Plunkett2025}, which considers different accretion relations onto the object
($L_\mathrm{acc}$--$L_{H\alpha}$) and the formation mechanism of the object ($\dot{M}$--$M$).
Because no accreting planets were detected, this framework is applied to upper limits: at each
separation, the limiting H$\alpha$ flux density is mapped to upper limits on $L_{\mathrm{H}\alpha}$,
$L_{\rm acc}$, and $\dot{M}$.

\subsubsection{Accretion and the $L_\mathrm{acc}-L_{H\alpha}$ Relation}\label{sec:acc_mech_lacc_lha}
The conversion from an H$\alpha$ luminosity measurement (or upper limit) to a total accretion luminosity depends on the physical origin of the H$\alpha$ emission and therefore on the adopted $L_{\rm acc}$--$L_{\mathrm{H}\alpha}$ relation. Recent hydrodynamic modeling by \citet{Aoyama2021} suggests that the H$\alpha$ emission may be lower than expected in planetary accretion shocks for a given $L_\mathrm{acc}$. In the stellar regime, emission lines primarily originate from magnetospheric-induced accretion columns, and the UV and optical excess continuum arises from accretion hotspots on the stellar surface at the base of these streams \citep{Hartmann2016}. However, this mechanism may not directly translate to planetary accretion, where infalling material may be too cold to emit substantially at H$\alpha$; instead, the shock-heated gas in the post-shock region is expected to contribute to hydrogen-line emission. This emission is strong enough to be detectable yet result in a lower H$\alpha$ production efficiency \citep{Aoyama2018_1dmodel}. Despite predictions from planetary accretion modeling, observations have shown that accretion from forming planets could result in a high ratio of H$\alpha$ line emission to total accretion luminosity ($L_{H\alpha}/L_{\mathrm{acc}}$) similar to that observed in accreting stars \citep{Zhou2014, Zhou2021, Herczeg2009, 2014A&A...561A...2A, 2017A&A...600A..20A}. For instance, observations from a single HST epoch indicated that the H$\alpha$ luminosity of GSC~6214-210~b constituted $\sim$50\% of its total accretion luminosity \citep{Zhou2014}. For PDS~70~b, fluxes averaged over six HST epochs spanning five months yielded an H$\alpha$ contribution of $\sim$36\% \citep{Zhou2021}.

Therefore, to calculate $L_\mathrm{acc}$ for our upper limits on H$\alpha$ line luminosity, we assume two cases: (1) the empirical stellar $L_\mathrm{acc}-L_{H\alpha}$ derived from low-mass stars from \citep{2017A&A...600A..20A}: $\log \left(L_{acc}/L_{\odot}\right)=1.13\ \log \left(L_{H\alpha}/L_{\odot}\right)+1.74$, with a spread of $\sigma$ = 0.41 dex, and (2) the theoretical hydrogen line-to-accretion luminosity relation derived from simulations of accretion flows onto planets by \citet{Aoyama2021}: $\log\left(L_{acc}/L_{\odot}\right)=0.95\ \log \left(L_{H\alpha}/L_{\odot}\right)+1.61$ with a spread of $\sigma$ = 0.30 dex. Similar to the analysis in Section 3.3 of Paper I for known cluster members, the H$\alpha$ limiting flux is corrected using the calibrated extinction of the host stars. 
Lastly, the mass accretion rate ($\dot{M}=\left(1-\frac{R_\star}{R_{\text {in }}}\right)^{-1} \frac{L_{\mathrm{acc}} R_\star}{G M})$ links $\dot{M}$ and $L_\mathrm{acc}$ together. The truncation radius $R_\mathrm{in}$ is assumed to be $5R_\star$, and the object radius $R$ is obtained from the BHAC15 and ATMO2020 evolutionary models at each mass and age. These values are typical of magnetospheric accretion models for young giant planets as they truncate the disk at a few planetary radii 
(\(R_\mathrm{in} \sim 3\mbox{--}5R\)) \citep{Ginzburg2019}, and evolutionary models for young (1--5 Myr) giant planets predict radii of \(1.5-3\,R_\mathrm{Jup}\)\citep{Fortney2008b, Davis2025}. 

\subsubsection{Formation and the $\dot{M}-M$ Relation}
\label{sec:formation_condition_mdot_m}
Few accreting planets have been discovered, so the underlying behavior of mass accretion rate as a function of planet mass has not yet been empirically established. It is tempting to assume protoplanets might follow the $\dot{M}-M$ relation derived from brown dwarfs and stars in the same region. However, the validity of these relations has not been observationally verified for planets. For instance, the unusually high mass accretion rate from PDS 70 b of $1.4 \pm 0.2 \times 10^{-8} \ M_{\mathrm{Jup}}\ \mathrm{yr}^{-1}$ \citep{Zhou2021} compared to the empirical sequence extrapolated from the stellar and brown dwarf regimes could point to a break in the trend or a large spread of accretion properties in the planetary-mass region \citep{Stamatellos2015}. Accretion may also depend on environment: embedded planets such as PDS~70~b can be replenished by circumstellar-disk flows, whereas wide-orbit companions may be isolated from this reservoir and accrete more slowly \citep{Li2023, Taylor2026}.

There is an inherent degeneracy between \(\dot{M}\) and \(M\), because the same accretion luminosity can arise from very different combinations of mass and accretion rate. A low-mass planet can produce a high accretion luminosity if its accretion rate is high, while a high-mass planet can produce a low accretion luminosity if its accretion rate is low.
To address this degeneracy, we compare the following two scenarios to constrain the plausible range of companion properties corresponding to our sensitivity limits. Specifically, we test all four combinations of the two adopted $L_{\rm acc}$--$L_{\mathrm{H}\alpha}$ relations and the two adopted $\dot{M}$--$M$ relations.

Case 1: We assume an empirical stellar $\dot{M}-M$ relationship, re-derived by \citet{Betti2023} from 798 low-mass and substellar objects in the literature, using a uniform set of stellar distance and age estimates, empirical scaling relations, and pre-main sequence evolutionary models: $\log \dot{M} /\left(M_{\odot}\ \mathrm{yr}^{-1}\right)=2.02 \log M / M_{\odot}-8.02$, with an associated spread of $\sigma$ = 0.85 dex.

Case 2: We assume that the substellar companions follow a shallower slope in the accretion rate diagram, which could be more consistent with formation via a massive, gravitationally unstable circumstellar disk, following \citet{Stamatellos2015}. Simulations of disk fragmentation indicate that the resulting circumsecondary disks are more massive than predicted by isolated evolutionary models because these disks continuously accumulate more mass from the natal system, leading to elevated accretion rates. This theoretical planetary $\dot{M}-M$ relation is given by \citet{Stamatellos2015}: $\log \dot{M} /\left(M_{\odot}\ \mathrm{yr}^{-1}\right)=0.12 \log M / M_{\odot}-10.5$, which has a spread of $\sigma$ = 0.3 dex.

\subsection{Survey Completeness Maps}

Completeness maps are constructed by injecting synthetic companions across a grid of separations and masses and measuring the recovery fraction at each location following the framework in \citet{Bowler2015}. The completeness map for each star has grid points of 50 logarithmically uniform bins in mass and separation, ranging from 0.1 to 100 \(M_{\text{Jup}}\) and 10 to 1000 au. We assume log-uniform priors on both mass ($m_{\rm p}$) and semi-major axis ($a$). For each specified $m_\mathrm{p}$ and $a$ within the grid, we generate a population of artificial planets on random circular orbits (\textit{e} = 0) in a Monte Carlo fashion. For other orbital parameters, we assume isotropic viewing angles. Specifically, the inclination angle \(i\) is distributed uniformly over \(\cos(i) \in(-1, 1)\), and the argument of periastron \(\omega\) uniformly over \(\omega \in (0, 2\pi]\). The results are compared with the 5$\sigma$ contrast curve to compute the fractional sensitivity at each planet mass-separation grid point. Completeness maps are generated for each object via injection-and-recovery tests, and the resulting maps are averaged to obtain the survey-wide sensitivity. 

\begin{figure}[!t]
\centering
\includegraphics[width=0.5\textwidth]{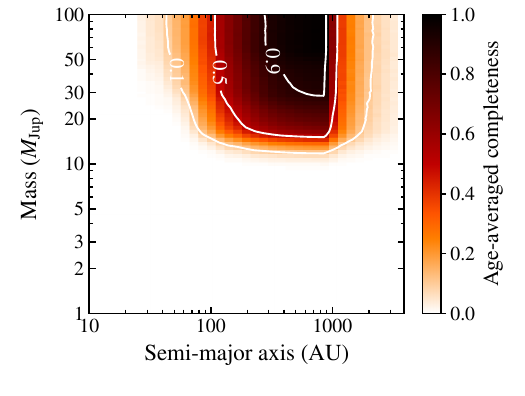}
\caption{Photosphere-only F656N completeness for companions to the 157 G0--M6 stellar hosts, with contours showing the 10\%, 50\%, and 90\% completeness levels.}
\label{fig:photospheric_completness}
\end{figure}

\begin{figure*}[htbp]
\centering
\includegraphics[width=\textwidth]{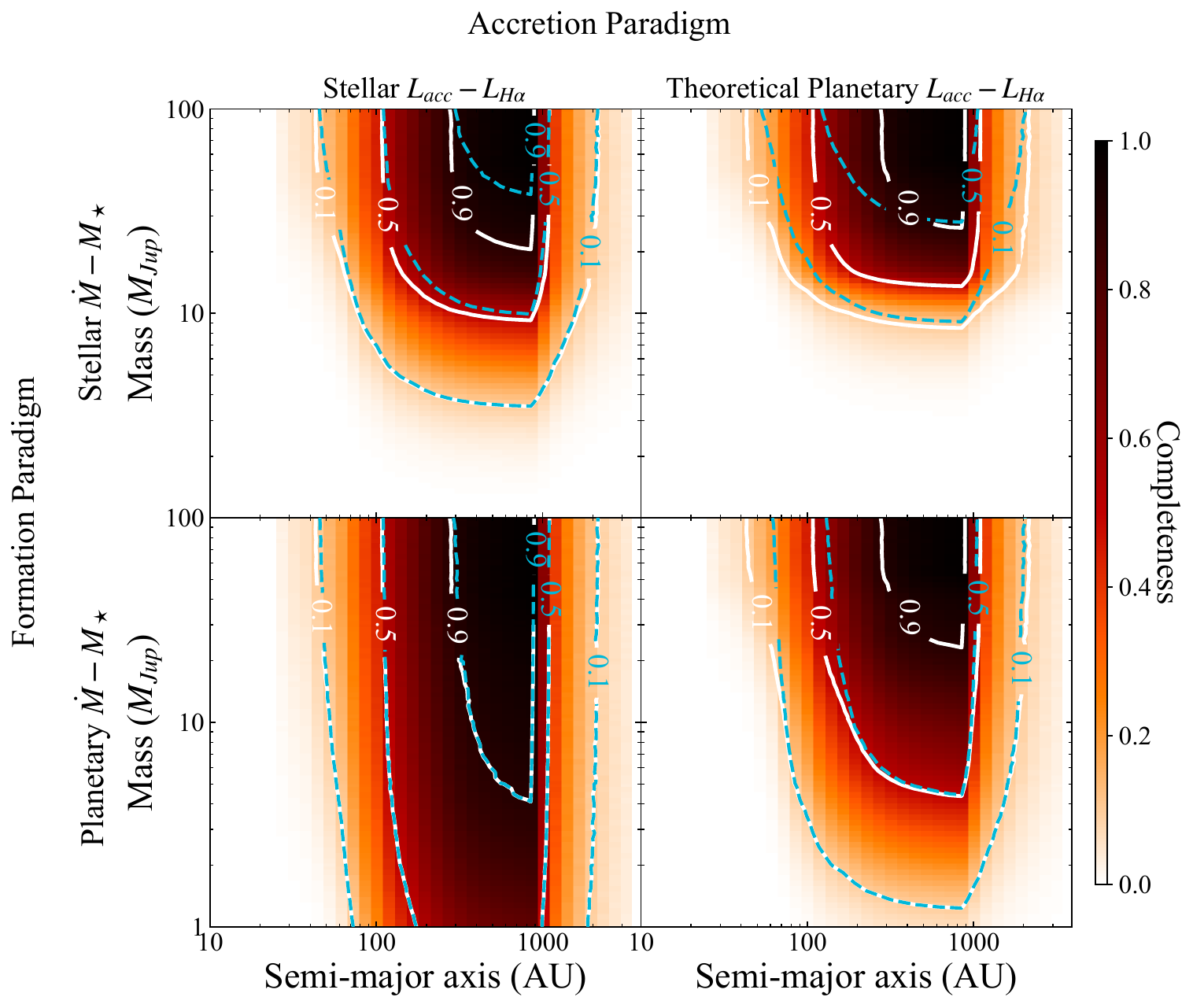}
\caption{Survey completeness for companions to 157 G0--M6 stellar hosts. Colors and solid white contours show the combined photospheric and accretion completeness, while dashed cyan contours show the accretion-only completeness. Contours mark 10\%, 50\%, and 90\% completeness. Four model combinations are presented: the top row features the stellar $\dot{M} - M$ relationship and the bottom row the planetary $\dot{M} - M$ from \citet{Betti2023}; the left column shows $L_{\text{acc}} - L_{H\alpha}$ from \citet{2017A&A...600A..20A}, and the right column presents the theoretical planetary $L_{\text{acc}} - L_{H\alpha}$ from \citet{Aoyama2021}. The hard cut around 10 au corresponds to the inner working angle constrained by the diffraction limit of HST at \textit{F656N} wavelength.}
\label{fig:completeness}
\end{figure*}

Our deep F656N observations are sensitive to photospheric emission from stars and brown dwarfs, so both photospheric and accretion emission must be considered when estimating the survey completeness. We first estimate the completeness assuming purely photospheric emission (Figure~\ref{fig:photospheric_completness}). We obtain companion effective temperatures and radii from the BHAC15 \citep{BHAC15} and ATMO2020 \citep{ATMO2020} evolutionary models and predict their F656N fluxes using BT-Settl atmosphere spectra \citep{Allard2014} for $T_{\rm eff}\geq1100$~K and ATMO2020 chemical-equilibrium spectra at lower temperatures. Adopting an age of $2.0 \pm 0.5$~Myr, we reach approximately 50\% completeness for non-accreting companions of $\sim15\,M_{\rm Jup}$ at background-limited regions. We then compute the accretion sensitivity using the framework of \citet{Plunkett2025}. Figure \ref{fig:completeness} shows the survey-averaged completeness to accreting companions as a function of $m_\mathrm{p}$ and $a$ for the four combinations of accretion and formation models we consider. In the ``planetary'' $\dot{M}$--$M$ (Section~\ref{sec:formation_condition_mdot_m}) to ``stellar'' $L_{\mathrm{acc}}$--$L_{\mathrm{H}\alpha}$ (Section~\ref{sec:acc_mech_lacc_lha}) analysis, the sensitivities are the deepest, reaching down to 1~$M_{\mathrm{Jup}}$ at 300--800~au with approximately 65--75\% detection probability. For the ``stellar'' $\dot{M}$--$M$ to ``stellar'' $L_{\mathrm{acc}}$--$L_{\mathrm{H}\alpha}$ model, the detection probability reaches approximately 50\% for companions of $\sim10~M_{\mathrm{Jup}}$ at semi-major axes of 300--800~au. These estimates assume that companions experience the same line-of-sight extinction as their hosts and neglect additional attenuation by circumplanetary material, which would reduce the survey sensitivity. The final survey sensitivity accounts for both components by summing the photospheric and accretion contributions to the F656N flux.

\section{Discussion} \label{sec:discussion}
\subsection{The Occurrence Rate of Accreting Protoplanets at Wide Separations in IC 348}

Upper limits on the occurrence rate of accreting protoplanets in IC 348 are calculated following the methods outlined in \citet{Bowler2015}. Each system is treated as an independent Bernoulli trial, and by aggregating them into a population survey, the probability distribution follows a binomial distribution. We model the probability distribution of occurrence rates $f$ as a binomial distribution given by the following
equation: 
$$
P(f \mid n, k)=\frac{\Gamma(n+1)}{\Gamma(k+1) \Gamma(n-k+1)} f^k(1-f)^{n-k}(n+1),
$$ 
where $n$ is the number of effective trials and $k$ is the number of successes, i.e., the number of planets detected in a given range of $m_\mathrm{p}$ and $a$.\footnote{Equivalently, this is a beta distribution,
$\mathrm{Beta}(f;\alpha,\beta)=
\frac{\Gamma(\alpha+\beta)}{\Gamma(\alpha)\Gamma(\beta)}
f^{\alpha-1}(1-f)^{\beta-1}$,
with $\alpha=k+1$ and $\beta=n-k+1$.} The last \((n{+}1)\) term ensures that the posterior normalizes to \(f\in[0,1]\). The binomial distribution is generalized by extending the binomial coefficient to non-integer trials using Gamma functions. The effective number of trials is the summed completeness over the adopted sample within a given range of $m_{\rm p}$ and $a$.

Direct-imaging demographic surveys commonly report statistical constraints for a specific range of host mass or spectral type. For example, PALMS targets low-mass stars \citep{Bowler2012,Bowler2013,Bowler2015}; GPIES analyzed hosts spanning $0.2M_\odot<M_\ast<5M_\odot$ and divided the sample at $M_\ast=1.5\,M_\odot$ to investigate the host-mass dependence of giant-planet occurrence \citep{Nielsen2019}; SHINE reported separate occurrence rates for its BA, FGK, and M subsamples \citep{Vigan2021}; and BEAST targets B-type stars \citep{Janson2021}. Our full sample comprises 229 systems: 157 G0--M6 stellar hosts, 61 brown dwarf and planetary-mass hosts, and 11 B-, A-, and F-type hosts. No accreting planet candidates are detected in either sample. We calculate completeness, effective trial counts, and occurrence-rate upper limits for both the full sample and the 157 stellar hosts (Table~\ref{table:oc_rate}). For the full 229-system sample, we obtain a 95\% upper limit of 3.2\% on the occurrence of 5--13~$M_{\mathrm{Jup}}$ accreting protoplanets at 100--1000~au when adopting the stellar $\dot{M}$--$M$ and stellar $L_{\mathrm{acc}}$--$L_{\mathrm{H}\alpha}$ relations. We adopt the 157 G0--M6 stellar hosts as our primary statistical sample because it provides a more homogeneous host population and a clearer basis for comparison with previous surveys. The completeness map for this subsample is shown in Figure~\ref{fig:completeness}, while that of the full 229-system sample is provided in Appendix~\ref{sec:compmap_229}.

For the stellar-host sample, over the separation range of 100--1000~au, we derive a 95\% confidence upper limit of 5.2\% on the occurrence of 5--13~$M_\mathrm{Jup}$ accreting protoplanets when adopting the stellar $\dot{M}$--$M$ and stellar $L_\mathrm{acc}$--$L_{\mathrm{H}\alpha}$ relations. Adopting the planetary $L_\mathrm{acc}$--$L_{\mathrm{H}\alpha}$ relation while retaining the stellar $\dot{M}$--$M$ relation reduces the mean completeness from 0.35 to 0.10 and weakens the 95\% upper limit to 16.6\%. In contrast, adopting the planetary $\dot{M}$--$M$ relation with the stellar $L_\mathrm{acc}$--$L_{\mathrm{H}\alpha}$ relation increases the mean completeness to 0.78 and yields a 95\% upper limit of 2.4\%.

\begin{deluxetable}{ccccc}
\tablecaption{Survey Completeness and Accreting Protoplanet Occurrence Rates Including Photospheric Emission\label{table:oc_rate}}
\tablehead{
\colhead{Mass Range} & \colhead{SMA Range} & \colhead{$\bar{C}$} & \colhead{$f_\mathrm{agp}, 68\%$} & \colhead{$f_\mathrm{agp}, 95\%$} \\
\colhead{($M_\mathrm{Jup}$)} & \colhead{(au)} & \colhead{} & \colhead{(\%)} & \colhead{(\%)}
}
\startdata
\hline \hline
\multicolumn{5}{c}{\textbf{G0--M6 Star Hosts ($N$ = 157)}} \\
\hline \hline
\multicolumn{5}{c}{Stellar $\dot{M}\!-\!M$ \,---\, Stellar $L_{\mathrm{acc}}\!-\!L_{\mathrm{H}\alpha}$} \\
\hline
1--13 & 100--1000 & 0.16 & $<$4.3 & $<$11.0 \\
5--13 & 100--1000 & 0.35 & $<$2.0 & $<$5.2 \\
13--20 & 100--1000 & 0.68 & $<$1.1 & $<$2.7 \\
1--20 & 20--1000 & 0.15 & $<$4.7 & $<$11.8 \\
\hline
\multicolumn{5}{c}{Stellar $\dot{M}\!-\!M$ \,---\, Planetary $L_{\mathrm{acc}}\!-\!L_{\mathrm{H}\alpha}$} \\
\hline
1--13 & 100--1000 & 0.04 & $<$15.0 & $<$34.7 \\
5--13 & 100--1000 & 0.10 & $<$6.7 & $<$16.6 \\
13--20 & 100--1000 & 0.54 & $<$1.3 & $<$3.4 \\
1--20 & 20--1000 & 0.07 & $<$9.3 & $<$22.6 \\
\hline
\multicolumn{5}{c}{Planetary $\dot{M}\!-\!M$ \,---\, Stellar $L_{\mathrm{acc}}\!-\!L_{\mathrm{H}\alpha}$} \\
\hline
1--13 & 100--1000 & 0.73 & $<$1.0 & $<$2.6 \\
5--13 & 100--1000 & 0.78 & $<$0.9 & $<$2.4 \\
13--20 & 100--1000 & 0.80 & $<$0.9 & $<$2.3 \\
1--20 & 20--1000 & 0.47 & $<$1.5 & $<$3.9 \\
\hline
\multicolumn{5}{c}{Planetary $\dot{M}\!-\!M$ \,---\, Planetary $L_{\mathrm{acc}}\!-\!L_{\mathrm{H}\alpha}$} \\
\hline
1--13 & 100--1000 & 0.33 & $<$2.1 & $<$5.5 \\
5--13 & 100--1000 & 0.54 & $<$1.3 & $<$3.4 \\
13--20 & 100--1000 & 0.68 & $<$1.0 & $<$2.7 \\
1--20 & 20--1000 & 0.24 & $<$2.9 & $<$7.5 \\
\hline \hline
\multicolumn{5}{c}{\textbf{All Systems ($N$ = 229)}} \\
\hline \hline
\multicolumn{5}{c}{Stellar $\dot{M}\!-\!M$ \,---\, Stellar $L_{\mathrm{acc}}\!-\!L_{\mathrm{H}\alpha}$} \\
\hline
1--13 & 100--1000 & 0.18 & $<$2.7 & $<$6.9 \\
5--13 & 100--1000 & 0.39 & $<$1.2 & $<$3.2 \\
13--20 & 100--1000 & 0.72 & $<$0.7 & $<$1.8 \\
1--20 & 20--1000 & 0.18 & $<$2.7 & $<$7.0 \\
\hline
\multicolumn{5}{c}{Stellar $\dot{M}\!-\!M$ \,---\, Planetary $L_{\mathrm{acc}}\!-\!L_{\mathrm{H}\alpha}$} \\
\hline
1--13 & 100--1000 & 0.05 & $<$9.1 & $<$22.1 \\
5--13 & 100--1000 & 0.12 & $<$3.8 & $<$9.8 \\
13--20 & 100--1000 & 0.59 & $<$0.8 & $<$2.2 \\
1--20 & 20--1000 & 0.09 & $<$5.4 & $<$13.5 \\
\hline
\multicolumn{5}{c}{Planetary $\dot{M}\!-\!M$ \,---\, Stellar $L_{\mathrm{acc}}\!-\!L_{\mathrm{H}\alpha}$} \\
\hline
1--13 & 100--1000 & 0.76 & $<$0.7 & $<$1.7 \\
5--13 & 100--1000 & 0.80 & $<$0.6 & $<$1.6 \\
13--20 & 100--1000 & 0.82 & $<$0.6 & $<$1.6 \\
1--20 & 20--1000 & 0.53 & $<$0.9 & $<$2.4 \\
\hline
\multicolumn{5}{c}{Planetary $\dot{M}\!-\!M$ \,---\, Planetary $L_{\mathrm{acc}}\!-\!L_{\mathrm{H}\alpha}$} \\
\hline
1--13 & 100--1000 & 0.38 & $<$1.3 & $<$3.3 \\
5--13 & 100--1000 & 0.59 & $<$0.8 & $<$2.2 \\
13--20 & 100--1000 & 0.72 & $<$0.7 & $<$1.8 \\
1--20 & 20--1000 & 0.29 & $<$1.7 & $<$4.3 \\
\enddata
\end{deluxetable}

\subsection{Comparison to Other Surveys}
Our goal is to compare accretion-based occurrence limits for accreting planets with results from thermal emission surveys; the latter probe photospheric luminosity via cooling models, whereas our constraints trace accretion and a generally earlier evolutionary phase. A compilation of previous and ongoing deep imaging surveys dedicated to exoplanet searches is summarized in \citet{BowlerNielsen2018} and Table 5 of \citet{Launhardt2020}. This study focuses on wide-orbit ($>$100 au) protoplanets, so we focus our comparison here on the following surveys: those drawn from nearby young moving groups and young field stars ($\sim$10--500 Myr) -- \citet{Bowler2016, Vigan2017, Baron2019}, and recent targeted surveys of protoplanetary disks or transition disks ($<$15 Myr) -- \citet{Cugno2023naco, Plunkett2025}. The occurrence rate reported as our primary constraint adopts the stellar $\dot{M}$--$M$ and stellar $L_{\mathrm{acc}}$--$L_{\mathrm{H}\alpha}$ relations because both are empirically calibrated using observations of accreting stars and brown dwarfs. In contrast, the corresponding planetary relations are primarily derived from formation and accretion-shock models and remain only sparsely tested against observations of planetary-mass objects. The stellar relations therefore provide an observationally anchored baseline.
 
\citet{Bowler2016} conducted a meta-analysis of 384 B-to-M type stars with published direct imaging data, finding the occurrence rate of 5--13 $M_{\mathrm{Jup}}$ planets on orbits of 10--1000 au to be $0.8_{-0.6}^{+1.0}\%$. For orbits of 100--1000 au, the giant planet occurrence rate is less than 2.1\%, based on hot-start planet cooling models from \citet{Baraffe2003}. The majority of targets in their study comprised a mixture of T Tauri Stars ($\sim$1--10 Myr) and members of young moving groups ($\approx$ 10--150 Myr), which have been the primary targets of first- and second-generation high-contrast imaging searches over the past two decades \citep[e.g.,][]{Biller2013, Nielsen2019}. For the range of 5--13 $M_{\mathrm{Jup}}$ at 100--1000 au, our constraint ($f < 5.2\%$ at the 95\% confidence level) is consistent with the findings of \citet{Bowler2016}. However, our sample is more strongly weighted toward M dwarfs, which comprise 135 of our 157 hosts, compared with 118 of the 384 stars in \citet{Bowler2016}. To better match the host populations, we restrict our analysis to M0--M6 hosts and obtain a 95\% upper limit of $f<5.6\%$ for 5--13 $M_{\mathrm{Jup}}$ companions at 100--1000 au, compared with $f<7.3\%$ for the M-dwarf subset of \citet{Bowler2016}.

Other direct imaging surveys probe orbital separations overlapping those explored in our study. An analysis of the VLT/NaCo large program (NaCo-LP) by \citet{Vigan2017} found an occurrence rate of $1.00_{-0.25}^{+2.30}\%$ for 5--14 $M_{\mathrm{Jup}}$ companions at semi-major axes of 5--500 au. The survey observed 85 stars with NaCo and combined these observations with previously published samples to assemble 199 FGK stars spanning ages of 10 Myr to 8 Gyr. Similarly, \citet{Baron2019} compiled direct imaging surveys searching for planets through their thermal emission and reported a frequency of $2.17_{-0.73}^{+6.85}\%$ for 1--20 $M_{\mathrm{Jup}}$ companions at 20--1000 au. Their sample contains 344 targets spanning spectral types B--L, including 120 M dwarfs, with a median age of 24 Myr and adopted association ages spanning approximately 3.7--260 Myr. Both studies therefore probe older populations than our $\sim2$ Myr sample in IC~348. Using both stellar relations, our limited sensitivity at low masses and small separations yields 95\% upper limits of 13.0\% and 11.8\% over the respective parameter ranges of \citet{Vigan2017} and \citet{Baron2019}. For the ranges used in \citet{Baron2019}, adopting the planetary $\dot{M}$--$M$ relation gives tighter limits of 3.9\% and 7.5\% with the stellar and planetary $L_{\mathrm{acc}}$--$L_{\mathrm{H}\alpha}$ relations, respectively.

\citet{Plunkett2025} developed the framework we adopt in this work to compute sensitivities to accreting protoplanets in emission-line direct-imaging surveys. They apply the method to the Magellan Giant Accreting Protoplanet Survey and report the first occurrence-rate constraints for accreting protoplanets in systems with transitional circumstellar disks, finding \(f_p = 16^{+19}_{-10}\%\) under stellar accretion scaling relations. Transitional disks are protoplanetary disks with large, dust-depleted inner cavities, often attributed to planet–disk interactions, and are prime targets for H$\alpha$ searches for accreting protoplanets \citep{Follette2023}.
In comparison, we measure a per-star upper limit of \(5.2\%\) for accreting giants at wide orbits (100--1000~au) in a $\sim$2~Myr cluster, implying that wide-orbit formation with on-going accretion is either intrinsically uncommon or short-lived. One key difference is that \citet{Plunkett2025} constrain a rate conditional on transitional-disk hosts and smaller separations (\(\leq 200\)~au), whereas our IC~348 limits are marginal over stellar hosts and probe wide orbits (100--1000~au); the two results therefore have different host star and disk characteristics.

\subsection{Implications for Planet Formation}
Altogether, we find that the occurrence rate of accreting planets at ultra-wide separations in IC 348 aligns with results from other direct imaging surveys carried out in thermal emission. In particular, the strongest statement we can make given the upper limit from this program is that there is no significant decreasing trend in the occurrence rate over time; however, even this statement is conditioned on several assumptions inherent in comparing the demographics of accreting protoplanets and planet campaigns in thermal emission. Given the degeneracy between mass and mass accretion rate for a given H$\alpha$ detection, interpreting the occurrence rate of accreting planets on wide orbits is complex and can be broadly categorized into ``dynamical" and ``thermal'' perspectives. Below we discuss these interpretations in more detail. One important assumption about accreting giant planets that we make throughout the following analysis is that accretion (and therefore H$\alpha$ emission) is stable, meaning accreting planets are not ``hiding'' during phases when the accretion rate is low.  If accretion is highly variable \citep[e.g.,][]{Demars2023, Bowler2025}, then we might be missing young planets, which would make the accreting planet occurrence rate higher than we report.

\subsubsection{Ultra-Wide Giant Planets Are Not Dynamically Stripped from Planetary Systems Over Time}
Giant planets on wide orbits challenge the conventional framework of planet formation theories. They can be explained through three formation mechanisms: core accretion plus outward scattering, where they initially form close to the host star \citep[e.g.,][]{Pollack1996, Goldreich2004} before being dynamically ejected to long-period orbits \citep[e.g.,][]{Scharf2009, Raymond2010}, gravitational fragmentation through disk instability \citep[e.g.,][]{Boss1997, Bate2003, Rafikov2005, Stamatellos2009, Dodson2009}, and cloud fragmentation \citep[][]{Bate2009}. Regardless of their origin, gas giant planets on wide orbits are susceptible to dynamical perturbations such as close stellar encounters, which can potentially disrupt their orbits and alter the demographics of the initial wide-orbit population. This mechanism has been offered as a possible explanation of the low occurrence rates revealed by high-contrast imaging surveys \citep{Carter2023}, where distant planets could have been more common at earlier times. 

However, we do not observe a decreasing trend in occurrence rate between 2 Myr and later evolutionary stages. Our upper limit of 5.2\% is consistent with frequencies measured at intermediate ages. Stellar encounters are unlikely to have removed most wide companions by the cluster's present age from dynamical evolution. The efficiency of planet ejection by stellar encounters depends strongly on the cluster environment, with lower stellar densities reducing the encounter rate \citep{Wang2024}. Approximating the surveyed volume as spherical, the 229 members within 0.036~deg$^2$ (1.10~pc$^2$) imply $n_\star\sim270$~pc$^{-3}$. \citet{Lada1995} measured a mass density of $\sim220~M_\odot$~pc$^{-3}$, equivalent to $\sim370$ stars pc$^{-3}$ for a mean stellar mass of $0.6~M_\odot$. Taking a characteristic relative velocity of $v\simeq1.8$~km~s$^{-1}$ from the measured one-dimensional dispersion of $0.72\pm0.07$~km~s$^{-1}$ \citep{Cottaar2015}, the geometric encounter time is
\begin{equation}
t_{\rm enc}\sim\left(n_\star\pi b^2v\right)^{-1},
\end{equation}
where $n_\star$ is the stellar number density and $b$ is the maximum encounter distance. For $n_\star=270$--370~pc$^{-3}$ and $b=1000$~au, $t_{\rm enc}\sim$20--30~Myr \citep[e.g.,][]{Binney2008}, well beyond the cluster age. Most planets at $\sim500$~au should therefore have avoided potentially disruptive encounters, although some depletion is possible for the widest systems and in the dense cluster center.

While a larger sample is needed to confirm any statistically significant decline, our current results show no evidence for a significantly enhanced occurrence rate of accreting planets at young ages compared to older populations.

\subsubsection{Wide Cold Start Planets Are Rare}
Here, we discuss the implications for the thermal history of giant planets. These observations are in principle sensitive to cold-start planets at young ages by using H$\alpha$ emission as a ``beacon'' of planets in the process of assembling. Cold-start planets are also expected to have smaller radii than hot-start planets \citep{Spiegel2012}. Because $L_{\rm acc}\propto M\dot{M}/R$, they should produce higher accretion luminosities at fixed mass and accretion rate, making our use of radii from the BHAC15 and ATMO2020 evolutionary models conservative and further enhancing their detectability in H$\alpha$. The occurrence rate of wide accreting planet candidates from this study is consistent with observations of distant giant planets interpreted using hot-start evolutionary models \citep{Baron2019}. Assuming all protoplanets are accreting at detectable levels and that this accretion is constant rather than variable, this would indicate that there is no large hidden population of cold-start or low-mass planets at these separations. If the populations of cold-start and hot-start planets were comparable, we would expect approximately twice the frequency observed at older ages.

\subsubsection{Accretion Variability}
Recent observations demonstrate that accretion onto protoplanets and young planetary-mass companions can vary substantially. The H$\alpha$ flux of PDS~70~b decreased by a factor of approximately five between 2022 and 2024, while that of PDS~70~c increased by a factor of approximately 2.5 over the same interval \citep{Close2025_pds70}; independent HST observations also show that the H$\alpha$ flux of PDS~70~c more than doubled between 2020 and 2024 \citep{Zhou2025}. Pa$\beta$ fluxes of the young companions GQ~Lup~b and GSC~06214-00210~b vary by less than 50\% on short timescales but by approximately an order of magnitude over decade-long baselines \citep{Bowler2011, Lachapelle2015, Demars2023}. Accretion bursts have been detected as well: the mass accretion rate of the free-floating planetary-mass object Cha~1107-7626 increased by a factor of 6--8 during a burst lasting at least two months \citep{Almendros-Abad2025}.

Consequently, a single-epoch H$\alpha$ survey constrains the fraction of planets that are above the detection threshold at the time of observation, rather than the total underlying planet population. If accretion is highly variable, and we are seeing only a fraction of the actual population of wide companions at any given epoch, then accreting planets could outnumber older ultra-wide planets, implying that cold-start or low-mass planets could be abundant. Multi-epoch monitoring of young planetary-mass objects is therefore needed to measure the variability pattern and to incorporate the duty cycle into occurrence-rate constraints.

\section{Conclusions}\label{sec:conclusion}
We conduct a comprehensive H$\alpha$ imaging survey using HST to explore the demographics of accreting planets at wide separations within the 2 Myr old star-forming cluster IC 348. Our survey represents an efficient method for discovering accreting planets using H$\alpha$ emission. Unlike traditional large ground-based direct imaging programs, our efficient HST program covers similar sample sizes and achieves comparable depths in mass and semi-major axis. 

As part of this effort we have identified a new young brown dwarf companion, 2MASS J03444495+3213364~B. The companion lies $0.9970\pm0.0036\arcsec$ from the unresolved spectroscopic binary 2MASS J03444495+3213364 Aab, corresponding to a projected separation of approximately $315.3\pm1.2$~au at the adopted cluster distance. Modeling its extinction-corrected SED yields an effective temperature of $2700^{+300}_{-200}$~K, and its extinction-corrected absolute $i$-band magnitude yields a mass of $52^{+11}_{-9}\,M_{\mathrm{Jup}}$ at an age of $2.0\pm0.5$~Myr. Assuming its H$\alpha$ excess arises from accretion, the inferred accretion luminosity is $(3.3^{+6.8}_{-2.3})\times10^{-5}\,L_\odot$ and the mass accretion rate is $(1.5^{+3.1}_{-1.1})\times10^{-11}\,M_\odot\,\mathrm{yr}^{-1}$, consistent with the empirical accretion relations for young low-mass objects in IC~348. These properties establish the system as a young hierarchical triple containing a wide brown dwarf companion.

We find an occurrence rate of $<3.2\%$ for the full sample of 229 systems and $<5.2\%$ for the 157 G0--M6 stellar hosts for 5--13~$M_{\mathrm{Jup}}$ accreting protoplanets at 100--1000~au, adopting the stellar $\dot{M}$--$M$ and $L_{\mathrm{acc}}$--$L_{\mathrm{H}\alpha}$ relations. These limits are consistent with giant-planet occurrence rates inferred from thermal-emission surveys of nearby young stars. By circumventing the observational biases inherent in traditional direct imaging methods that favor hot-start planets, this work provides an alternative demographic survey through the detection of H$\alpha$ emission. Depending on the (largely unknown) variability properties of accretion and H$\alpha$ emission of protoplanets, there are two broad interpretations from this program:

(1) Assuming that accretion is constant:

    \indent \indent $\bullet$ Ultra-wide giant planets are not dynamically stripped over time. Our upper limit on the frequency of wide-orbit accreting planets at $\sim$2 Myr is consistent with results for older samples, suggesting that these systems are not preferentially disrupted at early times. This implies that giant planets on wide orbits are not significantly more abundant at formation, as we find no evidence for a declining occurrence rate with age.
    
    \indent \indent $\bullet$ Cold start planets are rare. Our study is sensitive to cold-start planets; however, our measured upper limit on the observed occurrence rate of wide-orbit accreting planet candidates aligns closely with surveys of wide giant planets derived from hot-start models.
    
(2) Alternatively, if H$\alpha$ emission is strongly variable, then we may be only seeing a fraction of the long-period accreting planets. In this scenario, the occurrence rate of distant accreting planets could be higher, and there could be a substantial number of cold-start planets or heavily accreting and lower-mass planets.

Increasing the sample size of deep H$\alpha$ observations of young stars and developing a better understanding of variability in the planetary regime \citep[e.g.,][]{Demars2023, Bowler2025, Zhou2025, Close2025_pds70} will help disentangle these interpretations.

\begin{acknowledgments}
We thank the anonymous referee for their constructive feedback. L. Y. Jiang thanks Aniket Sanghi for assistance with the RDI analysis, as well as Stella Offner for valuable feedback. This research is based on observations made with the NASA/ESA Hubble Space Telescope obtained from the Space Telescope Science Institute, which is operated by the Association of Universities for Research in Astronomy, Inc., under NASA contract NAS 5–26555. These observations are associated with programs GO 14172 and GO 11544. This research has made use of NASA’s Astrophysics Data System Bibliographic Services. B.P.B. acknowledges support from the National Science Foundation grant AST-1909209, NASA Exoplanet Research Program grant 20-XRP20$\_$2-0119, and the Alfred P. Sloan Foundation.

The HST data analyzed in this work were obtained from the Mikulski Archive for Space Telescopes (MAST) at the Space Telescope Science Institute. The F656N observations can be accessed via \dataset[doi:10.17909/wg87-p850]{https://doi.org/10.17909/wg87-p850}, and the archival F814W observations via \dataset[doi:10.17909/then-sf95]{https://doi.org/10.17909/then-sf95}. The Pan-STARRS1 Surveys (PS1) and the PS1 public science archive have been made possible through contributions by the Institute for Astronomy, the University of Hawaii, the Pan-STARRS Project Office, the Max-Planck Society and its participating institutes, the Max Planck Institute for Astronomy, Heidelberg and the Max Planck Institute for Extraterrestrial Physics, Garching, The Johns Hopkins University, Durham University, the University of Edinburgh, the Queen's University Belfast, the Harvard-Smithsonian Center for Astrophysics, the Las Cumbres Observatory Global Telescope Network Incorporated, the National Central University of Taiwan, the Space Telescope Science Institute, the National Aeronautics and Space Administration under Grant No. NNX08AR22G issued through the Planetary Science Division of the NASA Science Mission Directorate, the National Science Foundation Grant No. AST-1238877, the University of Maryland, Eotvos Lorand University (ELTE), the Los Alamos National Laboratory, and the Gordon and Betty Moore Foundation.

\end{acknowledgments}

\vspace{5mm}
\facility{HST(WFC3)}
\software{astropy \citep{2013A&A...558A..33A,2018AJ....156..123A, 2022ApJ...935..167A}, AstroDrizzle, DAOStarFinder, TensorFlow \citep{tensorflow2015-whitepaper}
          }

\clearpage

\appendix
\section{Number of KL Modes}
\label{sec:appendix_klmode}
To select the number of KL modes, we reduce LRL~9 using 1, 5, 10, 20, 30, and 50 modes and use its
known visual companion as an empirical recovery test, as shown in Figure~\ref{fig:klmode_test}. A
five-mode reduction retains approximately 90\% of the companion flux while reducing the residual RMS by
33\% relative to one mode. We repeated this test on hosts spanning the full brightness range of
the survey and find five modes to be a suitable compromise between PSF suppression and point-source
preservation across the sample.

\section{Candidate Vetting Details}\label{sec:vetting}
\begin{figure*}[p]
\begin{minipage}[t][\textheight][t]{\textwidth}
\centering
\includegraphics[width=0.65\textwidth]{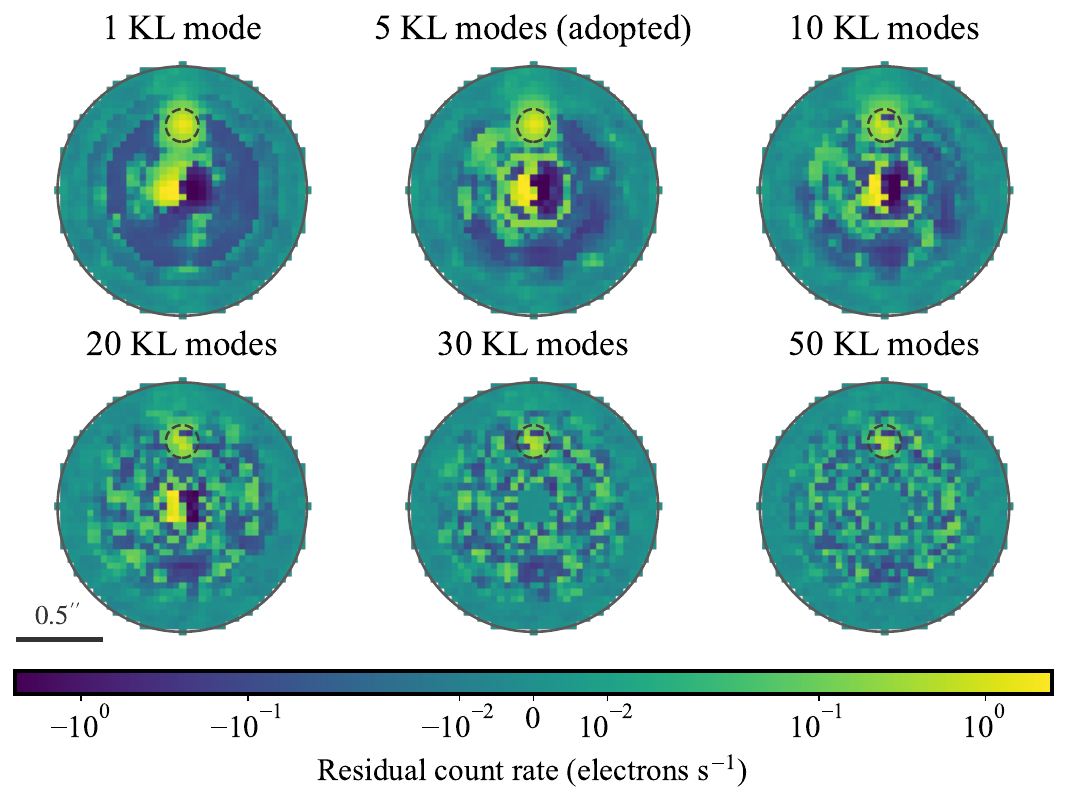}
\caption{KLIP reductions of LRL~9 using 1, 5, 10, 20, 30, and 50 KL modes. All panels use the same
symmetric logarithmic color normalization, and the dashed circles mark the position of the known
companion LRL~9 B.}
\label{fig:klmode_test}

\vfill

\centering
\includegraphics[width=0.95\textwidth]{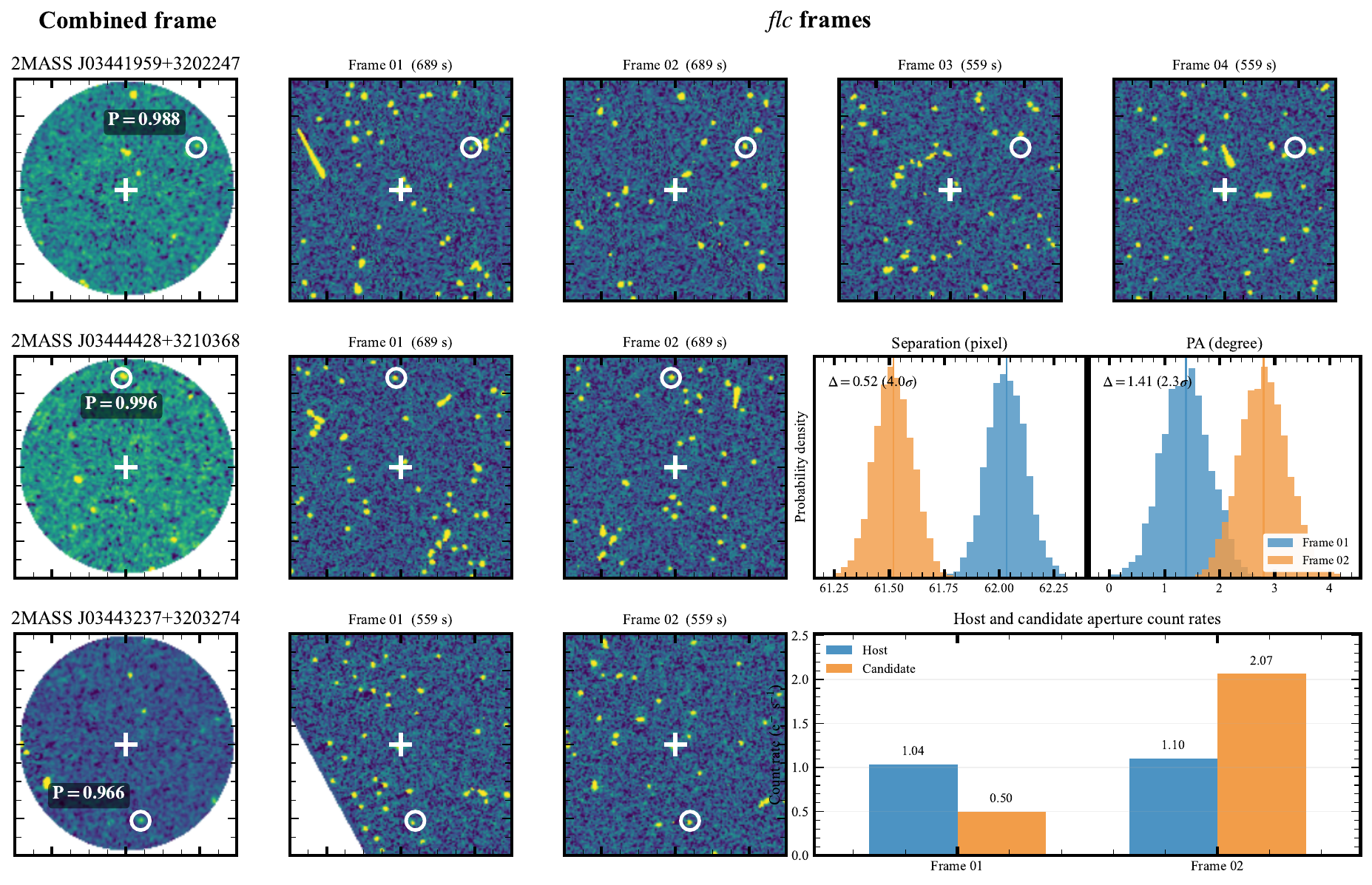}
\caption{Representative candidate-vetting examples using the combined images (left) and individual
north-up, east-left \texttt{flc} frames. From top to bottom, candidates are rejected because they are
absent from two exposures, show inconsistent astrometry ($\Delta\rho=4.0\sigma$;
$\Delta\mathrm{PA}=2.3\sigma$), and exceed the brightness-variability threshold while the host remains
stable. The astrometric distributions adopt uncertainties of 0.09~pixel and $0.44^\circ$. White crosses
and circles mark the hosts and candidate locations, respectively.}
\label{fig:candidate_vetting_examples}
\end{minipage}
\end{figure*}

The image-classification search identified 44 candidate companions. Of these, 10 are previously
reported companions or background stars; 24 are not detected in all individual \texttt{flc} frames, 8
have inconsistent separations or position angles across frames, and 1 exceeds the adopted
brightness-variability threshold. One candidate, LRL~112~B, remains.
Table~\ref{tab:candidate_vetting} lists the frame detections, model probability, separation, position
angle, and outcome for the candidates confirmed as real point sources, and
Figure~\ref{fig:candidate_vetting_examples} shows representative calibrated exposures.

\section{Completeness Maps for the Full 229-System Sample}
\label{sec:compmap_229}

\begin{figure*}[htbp]
\centering
\includegraphics[width=\textwidth]{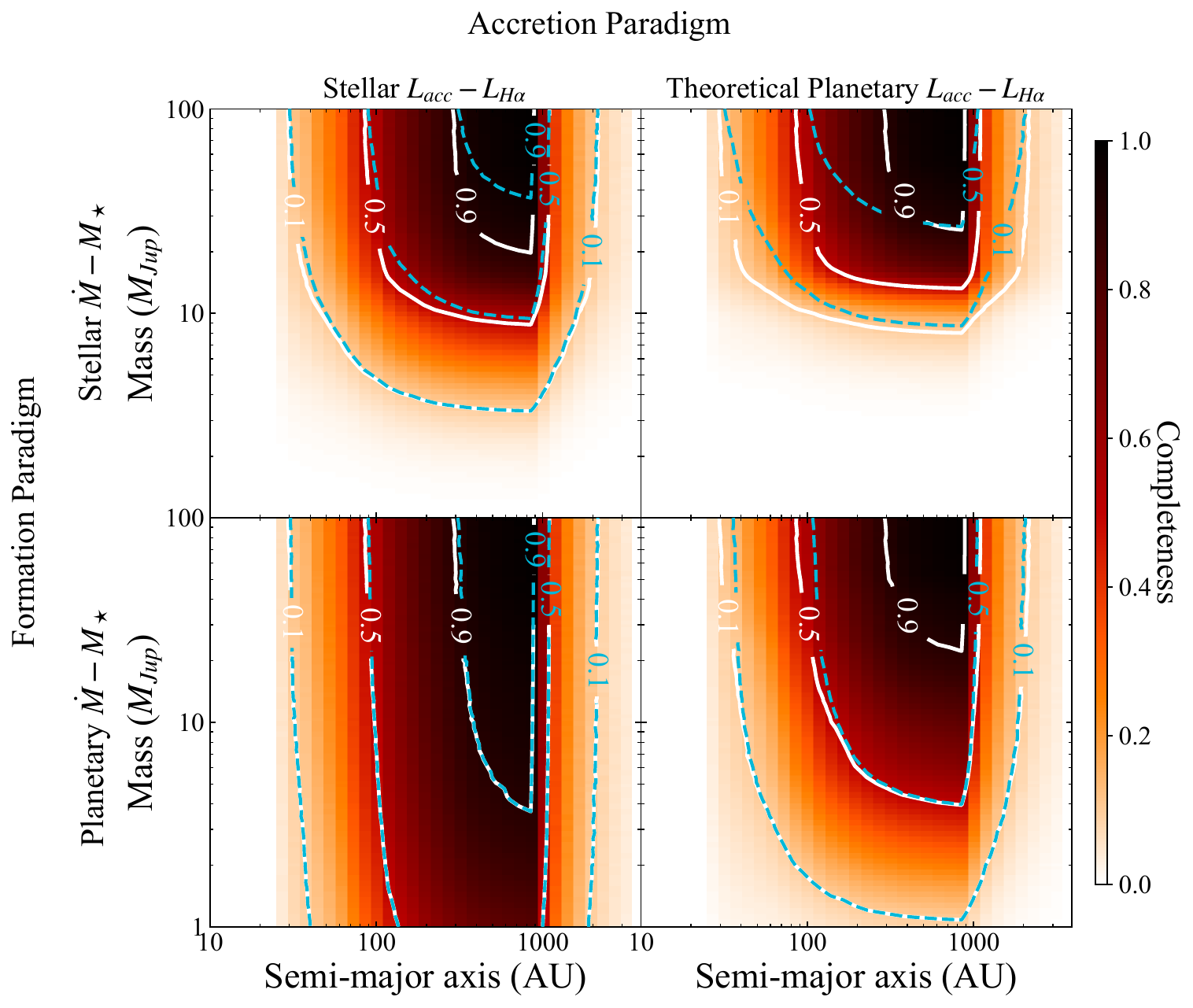}
\caption{Survey completeness for accreting companions across all 229 stars surveyed. Colors and solid white contours show the combined photospheric and accretion completeness, while dashed cyan contours show the accretion-only completeness. Contours mark 10\%, 50\%, and 90\% completeness.  Four model combinations are presented: the top row features the stellar $\dot{M} - M$ relationship and the bottom row the planetary $\dot{M} - M$ from \citet{Betti2023}; the left column shows $L_{\text{acc}} - L_{H\alpha}$ from \citet{2017A&A...600A..20A}, and the right column presents the theoretical planetary $L_{\text{acc}} - L_{H\alpha}$ from \citet{Aoyama2021}.The hard cut around 10 au corresponds to the inner working angle constrained by the diffraction limit of HST at \textit{F656N} wavelength.}
\label{fig:stars_completeness}
\end{figure*}

We present the survey completeness maps calculated using all 229 systems (Figure~\ref{fig:stars_completeness}), including the 61 substellar hosts and 11 BAF stars. The maps correspond to the four combinations of the $\dot{M}$--$M$ and $L_{\mathrm{acc}}$--$L_{\mathrm{H}\alpha}$ relations considered in Section~\ref{sec:mass-mdot-degeneracy}. The contours mark the 10\%, 50\%, and 90\% completeness levels, following the format of Figure~\ref{fig:completeness}.

\begin{deluxetable*}{llccccccl}[!b]
\tablecaption{Vetting for the candidate companions\label{tab:candidate_vetting}}
\tabletypesize{\scriptsize}
\tablewidth{0pt}
\tablehead{\colhead{Catalog identifier} & \colhead{Host} &
\colhead{$N_{\rm flc,host}$\tablenotemark{a}} &
\colhead{$P_{\rm PSF}$\tablenotemark{b}} & \colhead{$\rho$\tablenotemark{c}} &
\colhead{PA\tablenotemark{c}} &
\colhead{$N_{\rm flc,cand}$\tablenotemark{d}} &
\colhead{Ref.\tablenotemark{e}} & \colhead{Note} \\
\colhead{} & \colhead{} & \colhead{} & \colhead{} & \colhead{(\arcsec)} & \colhead{(deg)} &
\colhead{} & \colhead{} & \colhead{}}
\startdata
2MASS J03440613+3207070 & LRL 187 A & 2 & 0.996 & $1.341\pm0.006$ & $112.81\pm0.12$ & 2 & 2 & Known: LRL 187 B \\
IC 348 IRS J03440621+3207067 & LRL 187 B & 2 & 1.000 & $1.341\pm0.006$ & $292.81\pm0.12$ & 2 & 2 & Known: LRL 187 A \\
2MASS J03443137+3200140 & LRL 55 A  & 2 & 0.995 & $1.663\pm0.003$ & $161.67\pm0.21$ & 2 & 4 & Catalogued: LRL 55 B \\
2MASS J03443141+3211293 & LRL 226 A & 2 & 0.996 & $0.693\pm0.003$ & $221.51\pm0.23$ & 2 & 3 & Known: LRL 226 B \\
2MASS J03444207+3209009 & LRL 42 A  & 2 & 0.968 & $2.631\pm0.003$ & $37.78\pm0.06$  & 2 & 1, 2 & Known: LRL 42 B \\
IC 348 IRS J03444215+3209022 & LRL 42 B & 2 & 0.978 & $2.631\pm0.003$ & $217.78\pm0.06$ & 2 & 1, 2 & Known: LRL 42 A \\
2MASS J03444256+3210025 & LRL 166 A & 4 & 1.000 & $0.802\pm0.006$ & $7.03\pm0.49$   & 4 & 3 & Known: LRL 166 B \\
2MASS J03444351+3207427 & LRL 52 A  & 4 & 1.000 & $1.049\pm0.003$ & $155.94\pm0.16$ & 4 & 3 & Known: LRL 52 B \\
2MASS J03442554+3206171 & LRL 97    & 4 & 0.998 & $0.732\pm0.004$ & $285.24\pm0.24$ & 4 & 3 & Known: LRL 30055 \\
2MASS J03444376+3210304 & LRL 75    & 2 & 1.000 & $0.919\pm0.003$ & $50.19\pm0.24$  & 2 & 3 & Known: LRL 30187 \\
2MASS J03444495+3213364 & LRL 112 A & 2 & 0.998 & $0.997\pm0.004$ & $354.20\pm0.18$ & 2 & \nodata & this work: LRL 112 B \\
\enddata
\tablenotetext{a}{Number of individual \texttt{flc} frames in which the host system is detected.}
\tablenotetext{b}{Probability assigned by the CNN classifier that the source is PSF-like.}
\tablenotetext{c}{Relative astrometry from host and candidate centroids measured in each individual
\texttt{flc} frame in which the candidate is detected. Uncertainties combine the frame-to-frame sample
standard deviation with the plate-scale and residual geometric-distortion terms of the
\citet{Bowler2018} error budget, following the procedure described in Section~3.}
\tablenotetext{d}{Number of individual \texttt{flc} frames in which the candidate is also detected.}
\tablenotetext{e}{Reference reporting the first detection of the companion.}

\tablerefs{(1) \citet{Herbig1998}; (2) \citet{Luhman2003}; (3) \citet{Luhman2005};
(4) \citet{Gaiadr3}.}
\end{deluxetable*}

\clearpage
\bibliography{sample631}{}

@ARTICLE{Bowler2017,
       author = {{Bowler}, Brendan P. and {Liu}, Michael C. and {Mawet}, Dimitri and {Ngo}, Henry and {Malo}, Lison and {Mace}, Gregory N. and {McLane}, Jacob N. and {Lu}, Jessica R. and {Tristan}, Isaiah I. and {Hinkley}, Sasha and {Hillenbrand}, Lynne A. and {Shkolnik}, Evgenya L. and {Benneke}, Bj{\"o}rn and {Best}, William M.~J.},
        title = "{Planets around Low-mass Stars (PALMS). VI. Discovery of a Remarkably Red Planetary-mass Companion to the AB Dor Moving Group Candidate 2MASS J22362452+4751425*}",
      journal = {\aj},
         year = 2017,
        month = jan,
       volume = {153},
       number = {1},
          eid = {18},
        pages = {18},
          doi = {10.3847/1538-3881/153/1/18},
archivePrefix = {arXiv},
       eprint = {1611.00364},
 primaryClass = {astro-ph.EP},
       adsurl = {https://ui.adsabs.harvard.edu/abs/2017AJ....153...18B}
}

@ARTICLE{Wang2024,
       author = {{Wang}, Yihan and {Perna}, Rosalba and {Zhu}, Zhaohuan},
        title = "{Free-floating binary planets from ejections during close stellar encounters}",
      journal = {Nature Astronomy},
         year = 2024,
        month = jun,
       volume = {8},
        pages = {756-764},
          doi = {10.1038/s41550-024-02239-2},
archivePrefix = {arXiv},
       eprint = {2310.06016},
 primaryClass = {astro-ph.EP},
       adsurl = {https://ui.adsabs.harvard.edu/abs/2024NatAs...8..756W}
}

@ARTICLE{2022ApJ...935..167A,
       author = {{Astropy Collaboration} and {Price-Whelan}, Adrian M. and {Lim}, Pey Lian and {Earl}, Nicholas and {Starkman}, Nathaniel and {Bradley}, Larry and {Shupe}, David L. and {Patil}, Aarya A. and {Corrales}, Lia and {Brasseur}, C.~E. and {N{\"o}the}, Maximilian and {Donath}, Axel and {Tollerud}, Erik and {Morris}, Brett M. and {Ginsburg}, Adam and {Vaher}, Eero and {Weaver}, Benjamin A. and {Tocknell}, James and {Jamieson}, William and {van Kerkwijk}, Marten H. and {Robitaille}, Thomas P. and {Merry}, Bruce and {Bachetti}, Matteo and {G{\"u}nther}, H. Moritz and {Aldcroft}, Thomas L. and {Alvarado-Montes}, Jaime A. and {Archibald}, Anne M. and {B{\'o}di}, Attila and {Bapat}, Shreyas and {Barentsen}, Geert and {Baz{\'a}n}, Juanjo and {Biswas}, Manish and {Boquien}, M{\'e}d{\'e}ric and {Burke}, D.~J. and {Cara}, Daria and {Cara}, Mihai and {Conroy}, Kyle E. and {Conseil}, Simon and {Craig}, Matthew W. and {Cross}, Robert M. and {Cruz}, Kelle L. and {D'Eugenio}, Francesco and {Dencheva}, Nadia and {Devillepoix}, Hadrien A.~R. and {Dietrich}, J{\"o}rg P. and {Eigenbrot}, Arthur Davis and {Erben}, Thomas and {Ferreira}, Leonardo and {Foreman-Mackey}, Daniel and {Fox}, Ryan and {Freij}, Nabil and {Garg}, Suyog and {Geda}, Robel and {Glattly}, Lauren and {Gondhalekar}, Yash and {Gordon}, Karl D. and {Grant}, David and {Greenfield}, Perry and {Groener}, Austen M. and {Guest}, Steve and {Gurovich}, Sebastian and {Handberg}, Rasmus and {Hart}, Akeem and {Hatfield-Dodds}, Zac and {Homeier}, Derek and {Hosseinzadeh}, Griffin and {Jenness}, Tim and {Jones}, Craig K. and {Joseph}, Prajwel and {Kalmbach}, J. Bryce and {Karamehmetoglu}, Emir and {Ka{\l}uszy{\'n}ski}, Miko{\l}aj and {Kelley}, Michael S.~P. and {Kern}, Nicholas and {Kerzendorf}, Wolfgang E. and {Koch}, Eric W. and {Kulumani}, Shankar and {Lee}, Antony and {Ly}, Chun and {Ma}, Zhiyuan and {MacBride}, Conor and {Maljaars}, Jakob M. and {Muna}, Demitri and {Murphy}, N.~A. and {Norman}, Henrik and {O'Steen}, Richard and {Oman}, Kyle A. and {Pacifici}, Camilla and {Pascual}, Sergio and {Pascual-Granado}, J. and {Patil}, Rohit R. and {Perren}, Gabriel I. and {Pickering}, Timothy E. and {Rastogi}, Tanuj and {Roulston}, Benjamin R. and {Ryan}, Daniel F. and {Rykoff}, Eli S. and {Sabater}, Jose and {Sakurikar}, Parikshit and {Salgado}, Jes{\'u}s and {Sanghi}, Aniket and {Saunders}, Nicholas and {Savchenko}, Volodymyr and {Schwardt}, Ludwig and {Seifert-Eckert}, Michael and {Shih}, Albert Y. and {Jain}, Anany Shrey and {Shukla}, Gyanendra and {Sick}, Jonathan and {Simpson}, Chris and {Singanamalla}, Sudheesh and {Singer}, Leo P. and {Singhal}, Jaladh and {Sinha}, Manodeep and {Sip{\H{o}}cz}, Brigitta M. and {Spitler}, Lee R. and {Stansby}, David and {Streicher}, Ole and {{\v{S}}umak}, Jani and {Swinbank}, John D. and {Taranu}, Dan S. and {Tewary}, Nikita and {Tremblay}, Grant R. and {de Val-Borro}, Miguel and {Van Kooten}, Samuel J. and {Vasovi{\'c}}, Zlatan and {Verma}, Shresth and {de Miranda Cardoso}, Jos{\'e} Vin{\'\i}cius and {Williams}, Peter K.~G. and {Wilson}, Tom J. and {Winkel}, Benjamin and {Wood-Vasey}, W.~M. and {Xue}, Rui and {Yoachim}, Peter and {Zhang}, Chen and {Zonca}, Andrea and {Astropy Project Contributors}},
        title = "{The Astropy Project: Sustaining and Growing a Community-oriented Open-source Project and the Latest Major Release (v5.0) of the Core Package}",
      journal = {\apj},
         year = 2022,
        month = aug,
       volume = {935},
       number = {2},
          eid = {167},
        pages = {167},
          doi = {10.3847/1538-4357/ac7c74},
archivePrefix = {arXiv},
       eprint = {2206.14220},
 primaryClass = {astro-ph.IM},
       adsurl = {https://ui.adsabs.harvard.edu/abs/2022ApJ...935..167A}
}

@ARTICLE{Zhu2012,
       author = {{Zhu}, Zhaohuan and {Hartmann}, Lee and {Nelson}, Richard P. and {Gammie}, Charles F.},
        title = "{Challenges in Forming Planets by Gravitational Instability: Disk Irradiation and Clump Migration, Accretion, and Tidal Destruction}",
      journal = {\apj},
         year = 2012,
        month = feb,
       volume = {746},
       number = {1},
          eid = {110},
        pages = {110},
          doi = {10.1088/0004-637X/746/1/110},
archivePrefix = {arXiv},
       eprint = {1111.6943},
 primaryClass = {astro-ph.SR},
       adsurl = {https://ui.adsabs.harvard.edu/abs/2012ApJ...746..110Z}
}

@ARTICLE{Berardo2017,
       author = {{Berardo}, David and {Cumming}, Andrew and {Marleau}, Gabriel-Dominique},
        title = "{The Evolution of Gas Giant Entropy During Formation by Runaway Accretion}",
      journal = {\apj},
         year = 2017,
        month = jan,
       volume = {834},
       number = {2},
          eid = {149},
        pages = {149},
          doi = {10.3847/1538-4357/834/2/149},
archivePrefix = {arXiv},
       eprint = {1609.09126},
 primaryClass = {astro-ph.EP},
       adsurl = {https://ui.adsabs.harvard.edu/abs/2017ApJ...834..149B}
}

@ARTICLE{Mordasini2013,
       author = {{Mordasini}, C.},
        title = "{Luminosity of young Jupiters revisited. Massive cores make hot planets}",
      journal = {\aap},
         year = 2013,
        month = oct,
       volume = {558},
          eid = {A113},
        pages = {A113},
          doi = {10.1051/0004-6361/201321617},
archivePrefix = {arXiv},
       eprint = {1306.5746},
 primaryClass = {astro-ph.EP},
       adsurl = {https://ui.adsabs.harvard.edu/abs/2013A&A...558A.113M}
}

@ARTICLE{Bussmann2026,
       author = {{Bussmann}, Mirco and {Helled}, Ravit},
        title = "{Evolutionary tracks of giant planets formed by disk instability}",
      journal = {\aap},
         year = 2026,
        month = oct,
       volume = {714},
          eid = {A183},
        pages = {A183},
          doi = {10.1051/0004-6361/202661805},
archivePrefix = {arXiv},
       eprint = {2608.11984},
 primaryClass = {astro-ph.EP},
       adsurl = {https://ui.adsabs.harvard.edu/abs/2026A&A...714A.183B}
}

@ARTICLE{Jiang2026,
       author = {{Jiang}, Lillian Yushu and {Bowler}, Brendan P. and {Zhou}, Yifan and {Kraus}, Adam L. and {Andrews}, Sean M. and {Hillenbrand}, Lynne A. and {Ireland}, Michael J. and {Zhu}, Zhaohuan},
        title = "{Deep H{\ensuremath{\alpha}} Imaging Survey of IC 348 with the Hubble Space Telescope. I. Accretion Properties of Stellar and Substellar Objects}",
      journal = {\aj},
         year = 2026,
        month = nov,
       volume = {172},
       number = {5},
          eid = {286},
        pages = {286},
          doi = {10.3847/1538-3881/aea84d},
archivePrefix = {arXiv},
       eprint = {2609.05620},
 primaryClass = {astro-ph.SR},
       adsurl = {https://ui.adsabs.harvard.edu/abs/2026AJ....172..286J}
}

@ARTICLE{Bell2013,
       author = {{Bell}, Cameron P.~M. and {Naylor}, Tim and {Mayne}, N.~J. and {Jeffries}, R.~D. and {Littlefair}, S.~P.},
        title = "{Pre-main-sequence isochrones - II. Revising star and planet formation time-scales}",
      journal = {\mnras},
         year = 2013,
        month = sep,
       volume = {434},
       number = {1},
        pages = {806-831},
          doi = {10.1093/mnras/stt1075},
archivePrefix = {arXiv},
       eprint = {1306.3237},
 primaryClass = {astro-ph.SR},
       adsurl = {https://ui.adsabs.harvard.edu/abs/2013MNRAS.434..806B}
}

@ARTICLE{Bate2002,
       author = {{Bate}, Matthew R. and {Bonnell}, Ian A. and {Bromm}, Volker},
        title = "{The formation mechanism of brown dwarfs}",
      journal = {\mnras},
         year = 2002,
        month = may,
       volume = {332},
       number = {3},
        pages = {L65-L68},
          doi = {10.1046/j.1365-8711.2002.05539.x},
archivePrefix = {arXiv},
       eprint = {astro-ph/0206365},
 primaryClass = {astro-ph},
       adsurl = {https://ui.adsabs.harvard.edu/abs/2002MNRAS.332L..65B}
}

@INCOLLECTION{Dressel2015,
       author = {{Dressel}, Linda},
        title = "{WFC3 Instrument Handbook for Cycle 23 v. 7}",
    booktitle = {WFC3 Instrument Handbook for Cycle 23 v. 7},
         year = 2015,
       volume = {7},
        pages = {7},
       adsurl = {https://ui.adsabs.harvard.edu/abs/2015wfci.book....7D}
}

@ARTICLE{Janson2021,
       author = {{Janson}, Markus and {Squicciarini}, Vito and {Delorme}, Philippe and {Gratton}, Raffaele and {Bonnefoy}, Micka{\"e}l and {Reffert}, Sabine and {Mamajek}, Eric E. and {Eriksson}, Simon C. and {Vigan}, Arthur and {Langlois}, Maud and {Engler}, Natalia and {Chauvin}, Ga{\"e}l and {Desidera}, Silvano and {Mayer}, Lucio and {Marleau}, Gabriel-Dominique and {Bohn}, Alexander J. and {Samland}, Matthias and {Meyer}, Michael and {d'Orazi}, Valentina and {Henning}, Thomas and {Quanz}, Sascha and {Kenworthy}, Matthew and {Carson}, Joseph C.},
        title = "{BEAST begins: sample characteristics and survey performance of the B-star Exoplanet Abundance Study}",
      journal = {\aap},
         year = 2021,
        month = feb,
       volume = {646},
          eid = {A164},
        pages = {A164},
          doi = {10.1051/0004-6361/202039683},
archivePrefix = {arXiv},
       eprint = {2101.02043},
 primaryClass = {astro-ph.EP},
       adsurl = {https://ui.adsabs.harvard.edu/abs/2021A&A...646A.164J}
}

@ARTICLE{Cottaar2014,
       author = {{Cottaar}, Michiel and {Covey}, Kevin R. and {Meyer}, Michael R. and {Nidever}, David L. and {Stassun}, Keivan G. and {Foster}, Jonathan B. and {Tan}, Jonathan C. and {Chojnowski}, S. Drew and {da Rio}, Nicola and {Flaherty}, Kevin M. and {Frinchaboy}, Peter M. and {Skrutskie}, Michael and {Majewski}, Steven R. and {Wilson}, John C. and {Zasowski}, Gail},
        title = "{IN-SYNC I: Homogeneous Stellar Parameters from High-resolution APOGEE Spectra for Thousands of Pre-main Sequence Stars}",
      journal = {\apj},
         year = 2014,
        month = oct,
       volume = {794},
       number = {2},
          eid = {125},
        pages = {125},
          doi = {10.1088/0004-637X/794/2/125},
archivePrefix = {arXiv},
       eprint = {1408.7113},
 primaryClass = {astro-ph.SR},
       adsurl = {https://ui.adsabs.harvard.edu/abs/2014ApJ...794..125C}
}

@ARTICLE{Close2025_pds70,
       author = {{Close}, Laird M. and {Males}, Jared R. and {Li}, Jialin and {Haffert}, Sebastiaan Y. and {Long}, Joseph D. and {Hedglen}, Alexander D. and {Weinberger}, Alycia J. and {Follette}, Katherine B. and {Apai}, Daniel and {Doyon}, Rene and {Foster}, Warren and {Gasho}, Victor and {Van Gorkom}, Kyle and {Guyon}, Olivier and {Kautz}, Maggie Y. and {Kueny}, Jay and {Lumbres}, Jennifer and {McLeod}, Avalon and {McEwen}, Eden and {Pavao}, Clarissa and {Pearce}, Logan and {Perez}, Laura and {Schatz}, Lauren and {Szul{\'a}gyi}, Judit and {Wagner}, Kevin and {Wu}, Ya-Lin},
        title = "{Three Years of High-contrast Imaging of the PDS 70 b and c Exoplanets at H{\ensuremath{\alpha}} with MagAO-X: Evidence of Strong Protoplanet H{\ensuremath{\alpha}} Variability and Circumplanetary Dust}",
      journal = {\aj},
         year = 2025,
        month = jan,
       volume = {169},
       number = {1},
          eid = {35},
        pages = {35},
          doi = {10.3847/1538-3881/ad8648},
archivePrefix = {arXiv},
       eprint = {2502.14038},
 primaryClass = {astro-ph.EP},
       adsurl = {https://ui.adsabs.harvard.edu/abs/2025AJ....169...35C}
}

@ARTICLE{Riello2021,
       author = {{Riello}, M. and {De Angeli}, F. and {Evans}, D.~W. and {Montegriffo}, P. and {Carrasco}, J.~M. and {Busso}, G. and {Palaversa}, L. and {Burgess}, P.~W. and {Diener}, C. and {Davidson}, M. and {Rowell}, N. and {Fabricius}, C. and {Jordi}, C. and {Bellazzini}, M. and {Pancino}, E. and {Harrison}, D.~L. and {Cacciari}, C. and {van Leeuwen}, F. and {Hambly}, N.~C. and {Hodgkin}, S.~T. and {Osborne}, P.~J. and {Altavilla}, G. and {Barstow}, M.~A. and {Brown}, A.~G.~A. and {Castellani}, M. and {Cowell}, S. and {De Luise}, F. and {Gilmore}, G. and {Giuffrida}, G. and {Hidalgo}, S. and {Holland}, G. and {Marinoni}, S. and {Pagani}, C. and {Piersimoni}, A.~M. and {Pulone}, L. and {Ragaini}, S. and {Rainer}, M. and {Richards}, P.~J. and {Sanna}, N. and {Walton}, N.~A. and {Weiler}, M. and {Yoldas}, A.},
        title = "{Gaia Early Data Release 3. Photometric content and validation}",
      journal = {\aap},
         year = 2021,
        month = may,
       volume = {649},
          eid = {A3},
        pages = {A3},
          doi = {10.1051/0004-6361/202039587},
archivePrefix = {arXiv},
       eprint = {2012.01916},
 primaryClass = {astro-ph.IM},
       adsurl = {https://ui.adsabs.harvard.edu/abs/2021A&A...649A...3R}
}

@ARTICLE{Bate2005,
       author = {{Bate}, Matthew R. and {Bonnell}, Ian A.},
        title = "{The origin of the initial mass function and its dependence on the mean Jeans mass in molecular clouds}",
      journal = {\mnras},
         year = 2005,
        month = feb,
       volume = {356},
       number = {4},
        pages = {1201-1221},
          doi = {10.1111/j.1365-2966.2004.08593.x},
archivePrefix = {arXiv},
       eprint = {astro-ph/0411084},
 primaryClass = {astro-ph},
       adsurl = {https://ui.adsabs.harvard.edu/abs/2005MNRAS.356.1201B}
}

@ARTICLE{Lagrange2025,
       author = {{Lagrange}, A.-M. and {Wilkinson}, C. and {M{\^a}lin}, M. and {Boccaletti}, A. and {Perrot}, C. and {Matr{\`a}}, L. and {Combes}, F. and {Beust}, H. and {Rouan}, D. and {Chomez}, A. and {Milli}, J. and {Charnay}, B. and {Mazevet}, S. and {Flasseur}, O. and {Olofsson}, J. and {Bayo}, A. and {Kral}, Q. and {Carter}, A. and {Crotts}, K.~A. and {Delorme}, P. and {Chauvin}, G. and {Thebault}, P. and {Rubini}, P. and {Kiefer}, F. and {Radcliffe}, A. and {Mazoyer}, J. and {Bodrito}, T. and {Stasevic}, S. and {Langlois}, M.},
        title = "{Evidence for a sub-Jovian planet in the young TWA 7 disk}",
      journal = {\nat},
         year = 2025,
        month = jun,
       volume = {642},
       number = {8069},
        pages = {905-908},
          doi = {10.1038/s41586-025-09150-4},
archivePrefix = {arXiv},
       eprint = {2502.15081},
 primaryClass = {astro-ph.EP},
       adsurl = {https://ui.adsabs.harvard.edu/abs/2025Natur.642..905L}
}

@ARTICLE{Malmberg2007,
       author = {{Malmberg}, Daniel and {de Angeli}, Francesca and {Davies}, Melvyn B. and {Church}, Ross P. and {Mackey}, Dougal and {Wilkinson}, Mark I.},
        title = "{Close encounters in young stellar clusters: implications for planetary systems in the solar neighbourhood}",
      journal = {\mnras},
         year = 2007,
        month = jul,
       volume = {378},
       number = {3},
        pages = {1207-1216},
          doi = {10.1111/j.1365-2966.2007.11885.x},
archivePrefix = {arXiv},
       eprint = {astro-ph/0702524},
 primaryClass = {astro-ph},
       adsurl = {https://ui.adsabs.harvard.edu/abs/2007MNRAS.378.1207M}
}

@ARTICLE{gaiamission,
       author = {{Gaia Collaboration} and {Prusti}, T. and {de Bruijne}, J.~H.~J. and {Brown}, A.~G.~A. and {Vallenari}, A. and {Babusiaux}, C. and {Bailer-Jones}, C.~A.~L. and {Bastian}, U. and {Biermann}, M. and {Evans}, D.~W. and {Eyer}, L. and {Jansen}, F. and {Jordi}, C. and {Klioner}, S.~A. and {Lammers}, U. and {Lindegren}, L. and {Luri}, X. and {Mignard}, F. and {Milligan}, D.~J. and {Panem}, C. and {Poinsignon}, V. and {Pourbaix}, D. and {Randich}, S. and {Sarri}, G. and {Sartoretti}, P. and {Siddiqui}, H.~I. and {Soubiran}, C. and {Valette}, V. and {van Leeuwen}, F. and {Walton}, N.~A. and {Aerts}, C. and {Arenou}, F. and {Cropper}, M. and {Drimmel}, R. and {H{\o}g}, E. and {Katz}, D. and {Lattanzi}, M.~G. and {O'Mullane}, W. and {Grebel}, E.~K. and {Holland}, A.~D. and {Huc}, C. and {Passot}, X. and {Bramante}, L. and {Cacciari}, C. and {Casta{\~n}eda}, J. and {Chaoul}, L. and {Cheek}, N. and {De Angeli}, F. and {Fabricius}, C. and {Guerra}, R. and {Hern{\'a}ndez}, J. and {Jean-Antoine-Piccolo}, A. and {Masana}, E. and {Messineo}, R. and {Mowlavi}, N. and {Nienartowicz}, K. and {Ord{\'o}{\~n}ez-Blanco}, D. and {Panuzzo}, P. and {Portell}, J. and {Richards}, P.~J. and {Riello}, M. and {Seabroke}, G.~M. and {Tanga}, P. and {Th{\'e}venin}, F. and {Torra}, J. and {Els}, S.~G. and {Gracia-Abril}, G. and {Comoretto}, G. and {Garcia-Reinaldos}, M. and {Lock}, T. and {Mercier}, E. and {Altmann}, M. and {Andrae}, R. and {Astraatmadja}, T.~L. and {Bellas-Velidis}, I. and {Benson}, K. and {Berthier}, J. and {Blomme}, R. and {Busso}, G. and {Carry}, B. and {Cellino}, A. and {Clementini}, G. and {Cowell}, S. and {Creevey}, O. and {Cuypers}, J. and {Davidson}, M. and {De Ridder}, J. and {de Torres}, A. and {Delchambre}, L. and {Dell'Oro}, A. and {Ducourant}, C. and {Fr{\'e}mat}, Y. and {Garc{\'\i}a-Torres}, M. and {Gosset}, E. and {Halbwachs}, J.-L. and {Hambly}, N.~C. and {Harrison}, D.~L. and {Hauser}, M. and {Hestroffer}, D. and {Hodgkin}, S.~T. and {Huckle}, H.~E. and {Hutton}, A. and {Jasniewicz}, G. and {Jordan}, S. and {Kontizas}, M. and {Korn}, A.~J. and {Lanzafame}, A.~C. and {Manteiga}, M. and {Moitinho}, A. and {Muinonen}, K. and {Osinde}, J. and {Pancino}, E. and {Pauwels}, T. and {Petit}, J.-M. and {Recio-Blanco}, A. and {Robin}, A.~C. and {Sarro}, L.~M. and {Siopis}, C. and {Smith}, M. and {Smith}, K.~W. and {Sozzetti}, A. and {Thuillot}, W. and {van Reeven}, W. and {Viala}, Y. and {Abbas}, U. and {Abreu Aramburu}, A. and {Accart}, S. and {Aguado}, J.~J. and {Allan}, P.~M. and {Allasia}, W. and {Altavilla}, G. and {{\'A}lvarez}, M.~A. and {Alves}, J. and {Anderson}, R.~I. and {Andrei}, A.~H. and {Anglada Varela}, E. and {Antiche}, E. and {Antoja}, T. and {Ant{\'o}n}, S. and {Arcay}, B. and {Atzei}, A. and {Ayache}, L. and {Bach}, N. and {Baker}, S.~G. and {Balaguer-N{\'u}{\~n}ez}, L. and {Barache}, C. and {Barata}, C. and {Barbier}, A. and {Barblan}, F. and {Baroni}, M. and {Barrado y Navascu{\'e}s}, D. and {Barros}, M. and {Barstow}, M.~A. and {Becciani}, U. and {Bellazzini}, M. and {Bellei}, G. and {Bello Garc{\'\i}a}, A. and {Belokurov}, V. and {Bendjoya}, P. and {Berihuete}, A. and {Bianchi}, L. and {Bienaym{\'e}}, O. and {Billebaud}, F. and {Blagorodnova}, N. and {Blanco-Cuaresma}, S. and {Boch}, T. and {Bombrun}, A. and {Borrachero}, R. and {Bouquillon}, S. and {Bourda}, G. and {Bouy}, H. and {Bragaglia}, A. and {Breddels}, M.~A. and {Brouillet}, N. and {Br{\"u}semeister}, T. and {Bucciarelli}, B. and {Budnik}, F. and {Burgess}, P. and {Burgon}, R. and {Burlacu}, A. and {Busonero}, D. and {Buzzi}, R. and {Caffau}, E. and {Cambras}, J. and {Campbell}, H. and {Cancelliere}, R. and {Cantat-Gaudin}, T. and {Carlucci}, T. and {Carrasco}, J.~M. and {Castellani}, M. and {Charlot}, P. and {Charnas}, J. and {Charvet}, P. and {Chassat}, F. and {Chiavassa}, A. and {Clotet}, M. and {Cocozza}, G. and {Collins}, R.~S. and {Collins}, P. and {Costigan}, G.},
        title = "{The Gaia mission}",
      journal = {\aap},
         year = 2016,
        month = nov,
       volume = {595},
          eid = {A1},
        pages = {A1},
          doi = {10.1051/0004-6361/201629272},
archivePrefix = {arXiv},
       eprint = {1609.04153},
 primaryClass = {astro-ph.IM},
       adsurl = {https://ui.adsabs.harvard.edu/abs/2016A&A...595A...1G}
}

@ARTICLE{Gaiadr3,
       author = {{Gaia Collaboration} and {Vallenari}, A. and {Brown}, A.~G.~A. and {Prusti}, T. and {de Bruijne}, J.~H.~J. and {Arenou}, F. and {Babusiaux}, C. and {Biermann}, M. and {Creevey}, O.~L. and {Ducourant}, C. and {Evans}, D.~W. and {Eyer}, L. and {Guerra}, R. and {Hutton}, A. and {Jordi}, C. and {Klioner}, S.~A. and {Lammers}, U.~L. and {Lindegren}, L. and {Luri}, X. and {Mignard}, F. and {Panem}, C. and {Pourbaix}, D. and {Randich}, S. and {Sartoretti}, P. and {Soubiran}, C. and {Tanga}, P. and {Walton}, N.~A. and {Bailer-Jones}, C.~A.~L. and {Bastian}, U. and {Drimmel}, R. and {Jansen}, F. and {Katz}, D. and {Lattanzi}, M.~G. and {van Leeuwen}, F. and {Bakker}, J. and {Cacciari}, C. and {Casta{\~n}eda}, J. and {De Angeli}, F. and {Fabricius}, C. and {Fouesneau}, M. and {Fr{\'e}mat}, Y. and {Galluccio}, L. and {Guerrier}, A. and {Heiter}, U. and {Masana}, E. and {Messineo}, R. and {Mowlavi}, N. and {Nicolas}, C. and {Nienartowicz}, K. and {Pailler}, F. and {Panuzzo}, P. and {Riclet}, F. and {Roux}, W. and {Seabroke}, G.~M. and {Sordo}, R. and {Th{\'e}venin}, F. and {Gracia-Abril}, G. and {Portell}, J. and {Teyssier}, D. and {Altmann}, M. and {Andrae}, R. and {Audard}, M. and {Bellas-Velidis}, I. and {Benson}, K. and {Berthier}, J. and {Blomme}, R. and {Burgess}, P.~W. and {Busonero}, D. and {Busso}, G. and {C{\'a}novas}, H. and {Carry}, B. and {Cellino}, A. and {Cheek}, N. and {Clementini}, G. and {Damerdji}, Y. and {Davidson}, M. and {de Teodoro}, P. and {Nu{\~n}ez Campos}, M. and {Delchambre}, L. and {Dell'Oro}, A. and {Esquej}, P. and {Fern{\'a}ndez-Hern{\'a}ndez}, J. and {Fraile}, E. and {Garabato}, D. and {Garc{\'\i}a-Lario}, P. and {Gosset}, E. and {Haigron}, R. and {Halbwachs}, J.-L. and {Hambly}, N.~C. and {Harrison}, D.~L. and {Hern{\'a}ndez}, J. and {Hestroffer}, D. and {Hodgkin}, S.~T. and {Holl}, B. and {Jan{\ss}en}, K. and {Jevardat de Fombelle}, G. and {Jordan}, S. and {Krone-Martins}, A. and {Lanzafame}, A.~C. and {L{\"o}ffler}, W. and {Marchal}, O. and {Marrese}, P.~M. and {Moitinho}, A. and {Muinonen}, K. and {Osborne}, P. and {Pancino}, E. and {Pauwels}, T. and {Recio-Blanco}, A. and {Reyl{\'e}}, C. and {Riello}, M. and {Rimoldini}, L. and {Roegiers}, T. and {Rybizki}, J. and {Sarro}, L.~M. and {Siopis}, C. and {Smith}, M. and {Sozzetti}, A. and {Utrilla}, E. and {van Leeuwen}, M. and {Abbas}, U. and {{\'A}brah{\'a}m}, P. and {Abreu Aramburu}, A. and {Aerts}, C. and {Aguado}, J.~J. and {Ajaj}, M. and {Aldea-Montero}, F. and {Altavilla}, G. and {{\'A}lvarez}, M.~A. and {Alves}, J. and {Anders}, F. and {Anderson}, R.~I. and {Anglada Varela}, E. and {Antoja}, T. and {Baines}, D. and {Baker}, S.~G. and {Balaguer-N{\'u}{\~n}ez}, L. and {Balbinot}, E. and {Balog}, Z. and {Barache}, C. and {Barbato}, D. and {Barros}, M. and {Barstow}, M.~A. and {Bartolom{\'e}}, S. and {Bassilana}, J.-L. and {Bauchet}, N. and {Becciani}, U. and {Bellazzini}, M. and {Berihuete}, A. and {Bernet}, M. and {Bertone}, S. and {Bianchi}, L. and {Binnenfeld}, A. and {Blanco-Cuaresma}, S. and {Blazere}, A. and {Boch}, T. and {Bombrun}, A. and {Bossini}, D. and {Bouquillon}, S. and {Bragaglia}, A. and {Bramante}, L. and {Breedt}, E. and {Bressan}, A. and {Brouillet}, N. and {Brugaletta}, E. and {Bucciarelli}, B. and {Burlacu}, A. and {Butkevich}, A.~G. and {Buzzi}, R. and {Caffau}, E. and {Cancelliere}, R. and {Cantat-Gaudin}, T. and {Carballo}, R. and {Carlucci}, T. and {Carnerero}, M.~I. and {Carrasco}, J.~M. and {Casamiquela}, L. and {Castellani}, M. and {Castro-Ginard}, A. and {Chaoul}, L. and {Charlot}, P. and {Chemin}, L. and {Chiaramida}, V. and {Chiavassa}, A. and {Chornay}, N. and {Comoretto}, G. and {Contursi}, G. and {Cooper}, W.~J. and {Cornez}, T. and {Cowell}, S. and {Crifo}, F. and {Cropper}, M. and {Crosta}, M. and {Crowley}, C. and {Dafonte}, C. and {Dapergolas}, A. and {David}, M. and {David}, P. and {de Laverny}, P. and {De Luise}, F. and {De March}, R.},
        title = "{Gaia Data Release 3. Summary of the content and survey properties}",
      journal = {\aap},
         year = 2023,
        month = jun,
       volume = {674},
          eid = {A1},
        pages = {A1},
          doi = {10.1051/0004-6361/202243940},
archivePrefix = {arXiv},
       eprint = {2208.00211},
 primaryClass = {astro-ph.GA},
       adsurl = {https://ui.adsabs.harvard.edu/abs/2023A&A...674A...1G}
}

@book{hastie01statisticallearning,
  address = {New York, NY, USA},
  author = {Hastie, Trevor and Tibshirani, Robert and Friedman, Jerome},
  publisher = {Springer New York Inc.},
  series = {Springer Series in Statistics},
  title = {The Elements of Statistical Learning},
  year = 2001
}

@book{Goodfellow-et-al-2016,
    title={Deep Learning},
    author={Ian Goodfellow and Yoshua Bengio and Aaron Courville},
    publisher={MIT Press},
    note={\url{http://www.deeplearningbook.org}},
    year={2016}
}

@inproceedings{Bottou2010LargeScaleML,
  title={Large-Scale Machine Learning with Stochastic Gradient Descent},
  author={L{\'e}on Bottou},
  booktitle={International Conference on Computational Statistics},
  year={2010},
  url={https://api.semanticscholar.org/CorpusID:115963355}
}

@ARTICLE{Pueyo2015,
       author = {{Pueyo}, L. and {Soummer}, R. and {Hoffmann}, J. and {Oppenheimer}, R. and {Graham}, J.~R. and {Zimmerman}, N. and {Zhai}, C. and {Wallace}, J.~K. and {Vescelus}, F. and {Veicht}, A. and {Vasisht}, G. and {Truong}, T. and {Sivaramakrishnan}, A. and {Shao}, M. and {Roberts}, Jr., L.~C. and {Roberts}, J.~E. and {Rice}, E. and {Parry}, I.~R. and {Nilsson}, R. and {Lockhart}, T. and {Ligon}, E.~R. and {King}, D. and {Hinkley}, S. and {Hillenbrand}, L. and {Hale}, D. and {Dekany}, R. and {Crepp}, J.~R. and {Cady}, E. and {Burruss}, R. and {Brenner}, D. and {Beichman}, C. and {Baranec}, C.},
        title = "{Reconnaissance of the HR 8799 Exosolar System. II. Astrometry and Orbital Motion}",
      journal = {\apj},
         year = 2015,
        month = apr,
       volume = {803},
       number = {1},
          eid = {31},
        pages = {31},
          doi = {10.1088/0004-637X/803/1/31},
archivePrefix = {arXiv},
       eprint = {1409.6388},
 primaryClass = {astro-ph.SR},
       adsurl = {https://ui.adsabs.harvard.edu/abs/2015ApJ...803...31P}
}

@ARTICLE{daophot1987,
       author = {{Stetson}, Peter B.},
        title = "{DAOPHOT: A Computer Program for Crowded-Field Stellar Photometry}",
      journal = {\pasp},
         year = 1987,
        month = mar,
       volume = {99},
        pages = {191},
          doi = {10.1086/131977},
       adsurl = {https://ui.adsabs.harvard.edu/abs/1987PASP...99..191S}
}

@ARTICLE{Li2016,
       author = {{Li}, Gongjie and {Adams}, Fred C.},
        title = "{Interaction Cross Sections and Survival Rates for Proposed Solar System Member Planet Nine}",
      journal = {\apjl},
         year = 2016,
        month = may,
       volume = {823},
       number = {1},
          eid = {L3},
        pages = {L3},
          doi = {10.3847/2041-8205/823/1/L3},
archivePrefix = {arXiv},
       eprint = {1602.08496},
 primaryClass = {astro-ph.EP},
       adsurl = {https://ui.adsabs.harvard.edu/abs/2016ApJ...823L...3L}
}

@ARTICLE{Bowler2020,
       author = {{Bowler}, Brendan P. and {Blunt}, Sarah C. and {Nielsen}, Eric L.},
        title = "{Population-level Eccentricity Distributions of Imaged Exoplanets and Brown Dwarf Companions: Dynamical Evidence for Distinct Formation Channels}",
      journal = {\aj},
         year = 2020,
        month = feb,
       volume = {159},
       number = {2},
          eid = {63},
        pages = {63},
          doi = {10.3847/1538-3881/ab5b11},
archivePrefix = {arXiv},
       eprint = {1911.10569},
 primaryClass = {astro-ph.EP},
       adsurl = {https://ui.adsabs.harvard.edu/abs/2020AJ....159...63B}
}

@ARTICLE{2018AJ....156..123A,
       author = {{Astropy Collaboration} and {Price-Whelan}, A.~M. and {Sip{\H{o}}cz}, B.~M. and {G{\"u}nther}, H.~M. and {Lim}, P.~L. and {Crawford}, S.~M. and {Conseil}, S. and {Shupe}, D.~L. and {Craig}, M.~W. and {Dencheva}, N. and {Ginsburg}, A. and {VanderPlas}, J.~T. and {Bradley}, L.~D. and {P{\'e}rez-Su{\'a}rez}, D. and {de Val-Borro}, M. and {Aldcroft}, T.~L. and {Cruz}, K.~L. and {Robitaille}, T.~P. and {Tollerud}, E.~J. and {Ardelean}, C. and {Babej}, T. and {Bach}, Y.~P. and {Bachetti}, M. and {Bakanov}, A.~V. and {Bamford}, S.~P. and {Barentsen}, G. and {Barmby}, P. and {Baumbach}, A. and {Berry}, K.~L. and {Biscani}, F. and {Boquien}, M. and {Bostroem}, K.~A. and {Bouma}, L.~G. and {Brammer}, G.~B. and {Bray}, E.~M. and {Breytenbach}, H. and {Buddelmeijer}, H. and {Burke}, D.~J. and {Calderone}, G. and {Cano Rodr{\'\i}guez}, J.~L. and {Cara}, M. and {Cardoso}, J.~V.~M. and {Cheedella}, S. and {Copin}, Y. and {Corrales}, L. and {Crichton}, D. and {D'Avella}, D. and {Deil}, C. and {Depagne}, {\'E}. and {Dietrich}, J.~P. and {Donath}, A. and {Droettboom}, M. and {Earl}, N. and {Erben}, T. and {Fabbro}, S. and {Ferreira}, L.~A. and {Finethy}, T. and {Fox}, R.~T. and {Garrison}, L.~H. and {Gibbons}, S.~L.~J. and {Goldstein}, D.~A. and {Gommers}, R. and {Greco}, J.~P. and {Greenfield}, P. and {Groener}, A.~M. and {Grollier}, F. and {Hagen}, A. and {Hirst}, P. and {Homeier}, D. and {Horton}, A.~J. and {Hosseinzadeh}, G. and {Hu}, L. and {Hunkeler}, J.~S. and {Ivezi{\'c}}, {\v{Z}}. and {Jain}, A. and {Jenness}, T. and {Kanarek}, G. and {Kendrew}, S. and {Kern}, N.~S. and {Kerzendorf}, W.~E. and {Khvalko}, A. and {King}, J. and {Kirkby}, D. and {Kulkarni}, A.~M. and {Kumar}, A. and {Lee}, A. and {Lenz}, D. and {Littlefair}, S.~P. and {Ma}, Z. and {Macleod}, D.~M. and {Mastropietro}, M. and {McCully}, C. and {Montagnac}, S. and {Morris}, B.~M. and {Mueller}, M. and {Mumford}, S.~J. and {Muna}, D. and {Murphy}, N.~A. and {Nelson}, S. and {Nguyen}, G.~H. and {Ninan}, J.~P. and {N{\"o}the}, M. and {Ogaz}, S. and {Oh}, S. and {Parejko}, J.~K. and {Parley}, N. and {Pascual}, S. and {Patil}, R. and {Patil}, A.~A. and {Plunkett}, A.~L. and {Prochaska}, J.~X. and {Rastogi}, T. and {Reddy Janga}, V. and {Sabater}, J. and {Sakurikar}, P. and {Seifert}, M. and {Sherbert}, L.~E. and {Sherwood-Taylor}, H. and {Shih}, A.~Y. and {Sick}, J. and {Silbiger}, M.~T. and {Singanamalla}, S. and {Singer}, L.~P. and {Sladen}, P.~H. and {Sooley}, K.~A. and {Sornarajah}, S. and {Streicher}, O. and {Teuben}, P. and {Thomas}, S.~W. and {Tremblay}, G.~R. and {Turner}, J.~E.~H. and {Terr{\'o}n}, V. and {van Kerkwijk}, M.~H. and {de la Vega}, A. and {Watkins}, L.~L. and {Weaver}, B.~A. and {Whitmore}, J.~B. and {Woillez}, J. and {Zabalza}, V. and {Astropy Contributors}},
        title = "{The Astropy Project: Building an Open-science Project and Status of the v2.0 Core Package}",
      journal = {\aj},
         year = 2018,
        month = sep,
       volume = {156},
       number = {3},
          eid = {123},
        pages = {123},
          doi = {10.3847/1538-3881/aabc4f},
archivePrefix = {arXiv},
       eprint = {1801.02634},
 primaryClass = {astro-ph.IM},
       adsurl = {https://ui.adsabs.harvard.edu/abs/2018AJ....156..123A}
}

@ARTICLE{2013A&A...558A..33A,
       author = {{Astropy Collaboration} and {Robitaille}, Thomas P. and
         {Tollerud}, Erik J. and {Greenfield}, Perry and {Droettboom}, Michael and
         {Bray}, Erik and {Aldcroft}, Tom and {Davis}, Matt and
         {Ginsburg}, Adam and {Price-Whelan}, Adrian M. and
         {Kerzendorf}, Wolfgang E. and {Conley}, Alexander and {Crighton}, Neil and
         {Barbary}, Kyle and {Muna}, Demitri and {Ferguson}, Henry and
         {Grollier}, Fr{\'e}d{\'e}ric and {Parikh}, Madhura M. and
         {Nair}, Prasanth H. and {Unther}, Hans M. and {Deil}, Christoph and
         {Woillez}, Julien and {Conseil}, Simon and {Kramer}, Roban and
         {Turner}, James E.~H. and {Singer}, Leo and {Fox}, Ryan and
         {Weaver}, Benjamin A. and {Zabalza}, Victor and {Edwards}, Zachary I. and
         {Azalee Bostroem}, K. and {Burke}, D.~J. and {Casey}, Andrew R. and
         {Crawford}, Steven M. and {Dencheva}, Nadia and {Ely}, Justin and
         {Jenness}, Tim and {Labrie}, Kathleen and {Lim}, Pey Lian and
         {Pierfederici}, Francesco and {Pontzen}, Andrew and {Ptak}, Andy and
         {Refsdal}, Brian and {Servillat}, Mathieu and {Streicher}, Ole},
        title = "{Astropy: A community Python package for astronomy}",
      journal = {\aap},
         year = "2013",
        month = "Oct",
       volume = {558},
          eid = {A33},
        pages = {A33},
          doi = {10.1051/0004-6361/201322068},
archivePrefix = {arXiv},
       eprint = {1307.6212},
 primaryClass = {astro-ph.IM},
       adsurl = {https://ui.adsabs.harvard.edu/abs/2013A&A...558A..33A}
}

@ARTICLE{Manara2017,
       author = {{Manara}, C.~F. and {Frasca}, A. and {Alcal{\'a}}, J.~M. and {Natta}, A. and {Stelzer}, B. and {Testi}, L.},
        title = "{An extensive VLT/X-shooter library of photospheric templates of pre-main sequence stars}",
      journal = {\aap},
         year = 2017,
        month = sep,
       volume = {605},
          eid = {A86},
        pages = {A86},
          doi = {10.1051/0004-6361/201730807},
archivePrefix = {arXiv},
       eprint = {1705.10075},
 primaryClass = {astro-ph.SR},
       adsurl = {https://ui.adsabs.harvard.edu/abs/2017A&A...605A..86M}
}

@ARTICLE{Carter2023,
       author = {{Carter}, Ethan J. and {Stamatellos}, Dimitris},
        title = "{On the survivability of a population of gas giant planets on wide orbits}",
      journal = {\mnras},
         year = 2023,
        month = oct,
       volume = {525},
       number = {2},
        pages = {1912-1921},
          doi = {10.1093/mnras/stad2314},
archivePrefix = {arXiv},
       eprint = {2307.14908},
 primaryClass = {astro-ph.EP},
       adsurl = {https://ui.adsabs.harvard.edu/abs/2023MNRAS.525.1912C}
}

@ARTICLE{Bowler2025,
       author = {{Bowler}, Brendan P. and {Zhou}, Yifan and {Biddle}, Lauren I. and {Yushu Jiang}, Lillian and {Bae}, Jaehan and {Close}, Laird M. and {Follette}, Katherine B. and {Franson}, Kyle and {Kraus}, Adam L. and {Sanghi}, Aniket and {Tran}, Quang and {Ward-Duong}, Kimberly and {Wu}, Ya-Lin and {Zhu}, Zhaohuan},
        title = "{H$\alpha$ Variability of AB Aur b with the Hubble Space Telescope: Probing the Nature of a Protoplanet Candidate with Accretion Light Echoes}",
      journal = {arXiv e-prints},
         year = 2025,
        month = feb,
          eid = {arXiv:2502.14736},
        pages = {arXiv:2502.14736},
          doi = {10.48550/arXiv.2502.14736},
archivePrefix = {arXiv},
       eprint = {2502.14736},
 primaryClass = {astro-ph.EP},
       adsurl = {https://ui.adsabs.harvard.edu/abs/2025arXiv250214736B}
}

@ARTICLE{Oliveira2013A&A...549A.123A,
       author = {{Alves de Oliveira}, C. and {Moraux}, E. and {Bouvier}, J. and {Duch{\^e}ne}, G. and {Bouy}, H. and {Maschberger}, T. and {Hudelot}, P.},
        title = "{Spectroscopy of brown dwarf candidates in IC 348 and the determination of its substellar IMF down to planetary masses}",
      journal = {\aap},
         year = 2013,
        month = jan,
       volume = {549},
          eid = {A123},
        pages = {A123},
          doi = {10.1051/0004-6361/201220229},
archivePrefix = {arXiv},
       eprint = {1211.4029},
 primaryClass = {astro-ph.GA},
       adsurl = {https://ui.adsabs.harvard.edu/abs/2013A&A...549A.123A}
}

@ARTICLE{Bailer-Jones2021AJ....161..147B,
       author = {{Bailer-Jones}, C.~A.~L. and {Rybizki}, J. and {Fouesneau}, M. and {Demleitner}, M. and {Andrae}, R.},
        title = "{Estimating Distances from Parallaxes. V. Geometric and Photogeometric Distances to 1.47 Billion Stars in Gaia Early Data Release 3}",
      journal = {\aj},
         year = 2021,
        month = mar,
       volume = {161},
       number = {3},
          eid = {147},
        pages = {147},
          doi = {10.3847/1538-3881/abd806},
archivePrefix = {arXiv},
       eprint = {2012.05220},
 primaryClass = {astro-ph.SR},
       adsurl = {https://ui.adsabs.harvard.edu/abs/2021AJ....161..147B}
}

@ARTICLE{Fortney2008b,
       author = {{Fortney}, J.~J. and {Lodders}, K. and {Marley}, M.~S. and {Freedman}, R.~S.},
        title = "{A Unified Theory for the Atmospheres of the Hot and Very Hot Jupiters: Two Classes of Irradiated Atmospheres}",
      journal = {\apj},
         year = 2008,
        month = may,
       volume = {678},
       number = {2},
        pages = {1419-1435},
          doi = {10.1086/528370},
archivePrefix = {arXiv},
       eprint = {0710.2558},
 primaryClass = {astro-ph},
       adsurl = {https://ui.adsabs.harvard.edu/abs/2008ApJ...678.1419F}
}

@ARTICLE{Kervella2022,
       author = {{Kervella}, Pierre and {Arenou}, Fr{\'e}d{\'e}ric and {Th{\'e}venin}, Fr{\'e}d{\'e}ric},
        title = "{Stellar and substellar companions from Gaia EDR3. Proper-motion anomaly and resolved common proper-motion pairs}",
      journal = {\aap},
         year = 2022,
        month = jan,
       volume = {657},
          eid = {A7},
        pages = {A7},
          doi = {10.1051/0004-6361/202142146},
archivePrefix = {arXiv},
       eprint = {2109.10912},
 primaryClass = {astro-ph.SR},
       adsurl = {https://ui.adsabs.harvard.edu/abs/2022A&A...657A...7K}
}

@dataset{Cutri2012,
       author = {{Cutri}, R.~M. and {Skrutskie}, M.~F. and {van Dyk}, S. and {Beichman}, C.~A. and {Carpenter}, J.~M. and {Chester}, T. and {Cambresy}, L. and {Evans}, T. and {Fowler}, J. and {Gizis}, J. and {Howard}, E. and {Huchra}, J. and {Jarrett}, T. and {Kopan}, E.~L. and {Kirkpatrick}, J.~D. and {Light}, R.~M. and {Marsh}, K.~A. and {McCallon}, H. and {Schneider}, S. and {Stiening}, R. and {Sykes}, M. and {Weinberg}, M. and {Wheaton}, W.~A. and {Wheelock}, S. and {Zacharias}, N.},
        title = "{VizieR Online Data Catalog: 2MASS 6X Point Source Working Database / Catalog (Cutri+ 2006)}",
 howpublished = {VizieR On-line Data Catalog: II/281.  Originally published in: 2012yCat.2281....0C},
         year = 2012,
        month = feb,
          eid = {II/281},
       adsurl = {https://ui.adsabs.harvard.edu/abs/2012yCat.2281....0C}
}

@ARTICLE{Bowler2013,
       author = {{Bowler}, Brendan P. and {Liu}, Michael C. and {Shkolnik}, Evgenya L. and {Dupuy}, Trent J.},
        title = "{Planets around Low-mass Stars. III. A Young Dusty L Dwarf Companion at the Deuterium-burning Limit}",
      journal = {\apj},
         year = 2013,
        month = sep,
       volume = {774},
       number = {1},
          eid = {55},
        pages = {55},
          doi = {10.1088/0004-637X/774/1/55},
archivePrefix = {arXiv},
       eprint = {1307.2237},
 primaryClass = {astro-ph.SR},
       adsurl = {https://ui.adsabs.harvard.edu/abs/2013ApJ...774...55B}
}

@ARTICLE{Holtzman1995,
       author = {{Holtzman}, Jon A. and {Hester}, J. Jeff and {Casertano}, Stefano and {Trauger}, John T. and {Watson}, Alan M. and {Ballester}, Gilda E. and {Burrows}, Christopher J. and {Clarke}, John T. and {Crisp}, David and {Evans}, Robin W. and {Gallagher}, III, John S. and {Griffiths}, Richard E. and {Hoessel}, John G. and {Matthews}, Lynn D. and {Mould}, Jeremy R. and {Scowen}, Paul A. and {Stapelfeldt}, Karl R. and {Westphal}, James A.},
        title = "{The Performance and Calibration of WFPC2 on the Hubble Space Telescope}",
      journal = {\pasp},
         year = 1995,
        month = feb,
       volume = {107},
        pages = {156},
          doi = {10.1086/133533},
       adsurl = {https://ui.adsabs.harvard.edu/abs/1995PASP..107..156H}
}

@INPROCEEDINGS{Allard2014,
       author = {{Allard}, F.},
        title = "{The BT-Settl Model Atmospheres for Stars, Brown Dwarfs and Planets}",
    booktitle = {Exploring the Formation and Evolution of Planetary Systems},
         year = 2014,
       editor = {{Booth}, Mark and {Matthews}, Brenda C. and {Graham}, James R.},
       series = {IAU Symposium},
       volume = {299},
        month = jan,
        pages = {271-272},
          doi = {10.1017/S1743921313008545},
       adsurl = {https://ui.adsabs.harvard.edu/abs/2014IAUS..299..271A}
}

@ARTICLE{Zhou2025,
       author = {{Zhou}, Yifan and {Bowler}, Brendan P. and {Sanghi}, Aniket and {Marleau}, Gabriel-Dominique and {Takasao}, Shinsuke and {Aoyama}, Yuhiko and {Hasegawa}, Yasuhiro and {Thanathibodee}, Thanawuth and {Uyama}, Taichi and {Hashimoto}, Jun and {Wagner}, Kevin and {Calvet}, Nuria and {Demars}, Dorian and {Wu}, Ya-Lin and {Biddle}, Lauren I. and {Haffert}, Sebastiaan Y. and {Bryan}, Marta L.},
        title = "{Evidence for Variable Accretion onto PDS 70 c and Implications for Protoplanet Detections}",
      journal = {\apjl},
         year = 2025,
        month = feb,
       volume = {980},
       number = {2},
          eid = {L39},
        pages = {L39},
          doi = {10.3847/2041-8213/adb134},
archivePrefix = {arXiv},
       eprint = {2502.14024},
 primaryClass = {astro-ph.EP},
       adsurl = {https://ui.adsabs.harvard.edu/abs/2025ApJ...980L..39Z}
}

@ARTICLE{Lada2006,
       author = {{Lada}, Charles J. and {Muench}, August A. and {Luhman}, K.~L. and {Allen}, Lori and {Hartmann}, Lee and {Megeath}, Tom and {Myers}, Philip and {Fazio}, Giovanni and {Wood}, Kenneth and {Muzerolle}, James and {Rieke}, George and {Siegler}, Nick and {Young}, Erick},
        title = "{Spitzer Observations of IC 348: The Disk Population at 2-3 Million Years}",
      journal = {\aj},
         year = 2006,
        month = mar,
       volume = {131},
       number = {3},
        pages = {1574-1607},
          doi = {10.1086/499808},
archivePrefix = {arXiv},
       eprint = {astro-ph/0511638},
 primaryClass = {astro-ph},
       adsurl = {https://ui.adsabs.harvard.edu/abs/2006AJ....131.1574L}
}

@ARTICLE{Luhman2003,
       author = {{Luhman}, K.~L. and {Stauffer}, John R. and {Muench}, A.~A. and {Rieke}, G.~H. and {Lada}, E.~A. and {Bouvier}, J. and {Lada}, C.~J.},
        title = "{A Census of the Young Cluster IC 348}",
      journal = {\apj},
         year = 2003,
        month = aug,
       volume = {593},
       number = {2},
        pages = {1093-1115},
          doi = {10.1086/376594},
archivePrefix = {arXiv},
       eprint = {astro-ph/0304409},
 primaryClass = {astro-ph},
       adsurl = {https://ui.adsabs.harvard.edu/abs/2003ApJ...593.1093L}
}

@ARTICLE{Baraffe2003,
       author = {{Baraffe}, I. and {Chabrier}, G. and {Barman}, T.~S. and {Allard}, F. and {Hauschildt}, P.~H.},
        title = "{Evolutionary models for cool brown dwarfs and extrasolar giant planets. The case of HD 209458}",
      journal = {\aap},
         year = 2003,
        month = may,
       volume = {402},
        pages = {701-712},
          doi = {10.1051/0004-6361:20030252},
archivePrefix = {arXiv},
       eprint = {astro-ph/0302293},
 primaryClass = {astro-ph},
       adsurl = {https://ui.adsabs.harvard.edu/abs/2003A&A...402..701B}
}

@ARTICLE{Burrows1997,
       author = {{Burrows}, A. and {Marley}, M. and {Hubbard}, W.~B. and {Lunine}, J.~I. and {Guillot}, T. and {Saumon}, D. and {Freedman}, R. and {Sudarsky}, D. and {Sharp}, C.},
        title = "{A Nongray Theory of Extrasolar Giant Planets and Brown Dwarfs}",
      journal = {\apj},
         year = 1997,
        month = dec,
       volume = {491},
       number = {2},
        pages = {856-875},
          doi = {10.1086/305002},
archivePrefix = {arXiv},
       eprint = {astro-ph/9705201},
 primaryClass = {astro-ph},
       adsurl = {https://ui.adsabs.harvard.edu/abs/1997ApJ...491..856B}
}

@ARTICLE{Saumon2008,
       author = {{Saumon}, D. and {Marley}, Mark S.},
        title = "{The Evolution of L and T Dwarfs in Color-Magnitude Diagrams}",
      journal = {\apj},
         year = 2008,
        month = dec,
       volume = {689},
       number = {2},
        pages = {1327-1344},
          doi = {10.1086/592734},
archivePrefix = {arXiv},
       eprint = {0808.2611},
 primaryClass = {astro-ph},
       adsurl = {https://ui.adsabs.harvard.edu/abs/2008ApJ...689.1327S}
}

@ARTICLE{Marley2007,
       author = {{Marley}, Mark S. and {Fortney}, Jonathan J. and {Hubickyj}, Olenka and {Bodenheimer}, Peter and {Lissauer}, Jack J.},
        title = "{On the Luminosity of Young Jupiters}",
      journal = {\apj},
         year = 2007,
        month = jan,
       volume = {655},
       number = {1},
        pages = {541-549},
          doi = {10.1086/509759},
archivePrefix = {arXiv},
       eprint = {astro-ph/0609739},
 primaryClass = {astro-ph},
       adsurl = {https://ui.adsabs.harvard.edu/abs/2007ApJ...655..541M}
}

@ARTICLE{Fortney2008,
       author = {{Fortney}, J.~J. and {Marley}, M.~S. and {Saumon}, D. and {Lodders}, K.},
        title = "{Synthetic Spectra and Colors of Young Giant Planet Atmospheres: Effects of Initial Conditions and Atmospheric Metallicity}",
      journal = {\apj},
         year = 2008,
        month = aug,
       volume = {683},
       number = {2},
        pages = {1104-1116},
          doi = {10.1086/589942},
archivePrefix = {arXiv},
       eprint = {0805.1066},
 primaryClass = {astro-ph},
       adsurl = {https://ui.adsabs.harvard.edu/abs/2008ApJ...683.1104F}
}

@ARTICLE{Boss1997,
       author = {{Boss}, A.~P.},
        title = "{Giant planet formation by gravitational instability.}",
      journal = {Science},
         year = 1997,
        month = jan,
       volume = {276},
        pages = {1836-1839},
          doi = {10.1126/science.276.5320.1836},
       adsurl = {https://ui.adsabs.harvard.edu/abs/1997Sci...276.1836B}
}

@ARTICLE{Bate2003,
       author = {{Bate}, Matthew R. and {Bonnell}, Ian A. and {Bromm}, Volker},
        title = "{The formation of a star cluster: predicting the properties of stars and brown dwarfs}",
      journal = {\mnras},
         year = 2003,
        month = mar,
       volume = {339},
       number = {3},
        pages = {577-599},
          doi = {10.1046/j.1365-8711.2003.06210.x},
archivePrefix = {arXiv},
       eprint = {astro-ph/0212380},
 primaryClass = {astro-ph},
       adsurl = {https://ui.adsabs.harvard.edu/abs/2003MNRAS.339..577B}
}

@ARTICLE{Pollack1996,
       author = {{Pollack}, James B. and {Hubickyj}, Olenka and {Bodenheimer}, Peter and {Lissauer}, Jack J. and {Podolak}, Morris and {Greenzweig}, Yuval},
        title = "{Formation of the Giant Planets by Concurrent Accretion of Solids and Gas}",
      journal = {\icarus},
         year = 1996,
        month = nov,
       volume = {124},
       number = {1},
        pages = {62-85},
          doi = {10.1006/icar.1996.0190},
       adsurl = {https://ui.adsabs.harvard.edu/abs/1996Icar..124...62P}
}

@ARTICLE{Cumming2008,
       author = {{Cumming}, Andrew and {Butler}, R. Paul and {Marcy}, Geoffrey W. and {Vogt}, Steven S. and {Wright}, Jason T. and {Fischer}, Debra A.},
        title = "{The Keck Planet Search: Detectability and the Minimum Mass and Orbital Period Distribution of Extrasolar Planets}",
      journal = {\pasp},
         year = 2008,
        month = may,
       volume = {120},
       number = {867},
        pages = {531},
          doi = {10.1086/588487},
archivePrefix = {arXiv},
       eprint = {0803.3357},
 primaryClass = {astro-ph},
       adsurl = {https://ui.adsabs.harvard.edu/abs/2008PASP..120..531C}
}

@ARTICLE{Hartmann2016,
       author = {{Hartmann}, Lee and {Herczeg}, Gregory and {Calvet}, Nuria},
        title = "{Accretion onto Pre-Main-Sequence Stars}",
      journal = {\araa},
         year = 2016,
        month = sep,
       volume = {54},
        pages = {135-180},
          doi = {10.1146/annurev-astro-081915-023347},
       adsurl = {https://ui.adsabs.harvard.edu/abs/2016ARA&A..54..135H}
}

@ARTICLE{Betti2023,
       author = {{Betti}, S.~K. and {Follette}, K.~B. and {Ward-Duong}, K. and {Peck}, A.~E. and {Aoyama}, Y. and {Bary}, J. and {Dacus}, B. and {Edwards}, S. and {Marleau}, G. -D. and {Mohamed}, K. and {Palmo}, J. and {Plunkett}, C. and {Robinson}, C. and {Wang}, H.},
        title = "{The Comprehensive Archive of Substellar and Planetary Accretion Rates}",
      journal = {\aj},
         year = 2023,
        month = dec,
       volume = {166},
       number = {6},
          eid = {262},
        pages = {262},
          doi = {10.3847/1538-3881/ad06b8},
archivePrefix = {arXiv},
       eprint = {2310.00072},
 primaryClass = {astro-ph.SR},
       adsurl = {https://ui.adsabs.harvard.edu/abs/2023AJ....166..262B}
}

@ARTICLE{Stamatellos2015,
       author = {{Stamatellos}, Dimitris and {Herczeg}, Gregory J.},
        title = "{The properties of discs around planets and brown dwarfs as evidence for disc fragmentation}",
      journal = {\mnras},
         year = 2015,
        month = jun,
       volume = {449},
       number = {4},
        pages = {3432-3440},
          doi = {10.1093/mnras/stv526},
archivePrefix = {arXiv},
       eprint = {1503.05209},
 primaryClass = {astro-ph.GA},
       adsurl = {https://ui.adsabs.harvard.edu/abs/2015MNRAS.449.3432S}
}

@ARTICLE{Ginzburg2019,
       author = {{Ginzburg}, Sivan and {Chiang}, Eugene},
        title = "{The endgame of gas giant formation: accretion luminosity and contraction post-runaway}",
      journal = {\mnras},
         year = 2019,
        month = dec,
       volume = {490},
       number = {3},
        pages = {4334-4343},
          doi = {10.1093/mnras/stz2901},
archivePrefix = {arXiv},
       eprint = {1910.05350},
 primaryClass = {astro-ph.EP},
       adsurl = {https://ui.adsabs.harvard.edu/abs/2019MNRAS.490.4334G}
}

@ARTICLE{Fernandez2017,
       author = {{Fernandez}, M.~A. and {Covey}, Kevin R. and {De Lee}, Nathan and {Chojnowski}, S. Drew and {Nidever}, David and {Ballantyne}, Richard and {Cottaar}, Michiel and {Da Rio}, Nicola and {Foster}, Jonathan B. and {Majewski}, Steven R. and {Meyer}, Michael R. and {Reyna}, A.~M. and {Roberts}, G.~W. and {Skinner}, Jacob and {Stassun}, Keivan and {Tan}, Jonathan C. and {Troup}, Nicholas and {Zasowski}, Gail},
        title = "{IN-SYNC VI. Identification and Radial Velocity Extraction for 100+ Double-Lined Spectroscopic Binaries in the APOGEE/IN-SYNC Fields}",
      journal = {\pasp},
         year = 2017,
        month = aug,
       volume = {129},
       number = {978},
        pages = {084201},
          doi = {10.1088/1538-3873/aa77e0},
archivePrefix = {arXiv},
       eprint = {1706.01161},
 primaryClass = {astro-ph.SR},
       adsurl = {https://ui.adsabs.harvard.edu/abs/2017PASP..129h4201F}
}

@ARTICLE{Marois2008,
       author = {{Marois}, Christian and {Macintosh}, Bruce and {Barman}, Travis and {Zuckerman}, B. and {Song}, Inseok and {Patience}, Jennifer and {Lafreni{\`e}re}, David and {Doyon}, Ren{\'e}},
        title = "{Direct Imaging of Multiple Planets Orbiting the Star HR 8799}",
      journal = {Science},
         year = 2008,
        month = nov,
       volume = {322},
       number = {5906},
        pages = {1348},
          doi = {10.1126/science.1166585},
archivePrefix = {arXiv},
       eprint = {0811.2606},
 primaryClass = {astro-ph},
       adsurl = {https://ui.adsabs.harvard.edu/abs/2008Sci...322.1348M}
}

@ARTICLE{Biller2013,
       author = {{Biller}, Beth A. and {Liu}, Michael C. and {Wahhaj}, Zahed and {Nielsen}, Eric L. and {Hayward}, Thomas L. and {Males}, Jared R. and {Skemer}, Andrew and {Close}, Laird M. and {Chun}, Mark and {Ftaclas}, Christ and {Clarke}, Fraser and {Thatte}, Niranjan and {Shkolnik}, Evgenya L. and {Reid}, I. Neill and {Hartung}, Markus and {Boss}, Alan and {Lin}, Douglas and {Alencar}, Silvia H.~P. and {de Gouveia Dal Pino}, Elisabete and {Gregorio-Hetem}, Jane and {Toomey}, Douglas},
        title = "{The Gemini/NICI Planet-Finding Campaign: The Frequency of Planets around Young Moving Group Stars}",
      journal = {\apj},
         year = 2013,
        month = nov,
       volume = {777},
       number = {2},
          eid = {160},
        pages = {160},
          doi = {10.1088/0004-637X/777/2/160},
archivePrefix = {arXiv},
       eprint = {1309.1462},
 primaryClass = {astro-ph.EP},
       adsurl = {https://ui.adsabs.harvard.edu/abs/2013ApJ...777..160B}
}

@ARTICLE{Chambers2016,
       author = {{Chambers}, K.~C. and {Magnier}, E.~A. and {Metcalfe}, N. and {Flewelling}, H.~A. and {Huber}, M.~E. and {Waters}, C.~Z. and {Denneau}, L. and {Draper}, P.~W. and {Farrow}, D. and {Finkbeiner}, D.~P. and {Holmberg}, C. and {Koppenhoefer}, J. and {Price}, P.~A. and {Rest}, A. and {Saglia}, R.~P. and {Schlafly}, E.~F. and {Smartt}, S.~J. and {Sweeney}, W. and {Wainscoat}, R.~J. and {Burgett}, W.~S. and {Chastel}, S. and {Grav}, T. and {Heasley}, J.~N. and {Hodapp}, K.~W. and {Jedicke}, R. and {Kaiser}, N. and {Kudritzki}, R. -P. and {Luppino}, G.~A. and {Lupton}, R.~H. and {Monet}, D.~G. and {Morgan}, J.~S. and {Onaka}, P.~M. and {Shiao}, B. and {Stubbs}, C.~W. and {Tonry}, J.~L. and {White}, R. and {Ba{\~n}ados}, E. and {Bell}, E.~F. and {Bender}, R. and {Bernard}, E.~J. and {Boegner}, M. and {Boffi}, F. and {Botticella}, M.~T. and {Calamida}, A. and {Casertano}, S. and {Chen}, W. -P. and {Chen}, X. and {Cole}, S. and {Deacon}, N. and {Frenk}, C. and {Fitzsimmons}, A. and {Gezari}, S. and {Gibbs}, V. and {Goessl}, C. and {Goggia}, T. and {Gourgue}, R. and {Goldman}, B. and {Grant}, P. and {Grebel}, E.~K. and {Hambly}, N.~C. and {Hasinger}, G. and {Heavens}, A.~F. and {Heckman}, T.~M. and {Henderson}, R. and {Henning}, T. and {Holman}, M. and {Hopp}, U. and {Ip}, W. -H. and {Isani}, S. and {Jackson}, M. and {Keyes}, C.~D. and {Koekemoer}, A.~M. and {Kotak}, R. and {Le}, D. and {Liska}, D. and {Long}, K.~S. and {Lucey}, J.~R. and {Liu}, M. and {Martin}, N.~F. and {Masci}, G. and {McLean}, B. and {Mindel}, E. and {Misra}, P. and {Morganson}, E. and {Murphy}, D.~N.~A. and {Obaika}, A. and {Narayan}, G. and {Nieto-Santisteban}, M.~A. and {Norberg}, P. and {Peacock}, J.~A. and {Pier}, E.~A. and {Postman}, M. and {Primak}, N. and {Rae}, C. and {Rai}, A. and {Riess}, A. and {Riffeser}, A. and {Rix}, H.~W. and {R{\"o}ser}, S. and {Russel}, R. and {Rutz}, L. and {Schilbach}, E. and {Schultz}, A.~S.~B. and {Scolnic}, D. and {Strolger}, L. and {Szalay}, A. and {Seitz}, S. and {Small}, E. and {Smith}, K.~W. and {Soderblom}, D.~R. and {Taylor}, P. and {Thomson}, R. and {Taylor}, A.~N. and {Thakar}, A.~R. and {Thiel}, J. and {Thilker}, D. and {Unger}, D. and {Urata}, Y. and {Valenti}, J. and {Wagner}, J. and {Walder}, T. and {Walter}, F. and {Watters}, S.~P. and {Werner}, S. and {Wood-Vasey}, W.~M. and {Wyse}, R.},
        title = "{The Pan-STARRS1 Surveys}",
      journal = {arXiv e-prints},
         year = 2016,
        month = dec,
          eid = {arXiv:1612.05560},
        pages = {arXiv:1612.05560},
          doi = {10.48550/arXiv.1612.05560},
archivePrefix = {arXiv},
       eprint = {1612.05560},
 primaryClass = {astro-ph.IM},
       adsurl = {https://ui.adsabs.harvard.edu/abs/2016arXiv161205560C}
}

@ARTICLE{Lagrange2010,
       author = {{Lagrange}, A. -M. and {Bonnefoy}, M. and {Chauvin}, G. and {Apai}, D. and {Ehrenreich}, D. and {Boccaletti}, A. and {Gratadour}, D. and {Rouan}, D. and {Mouillet}, D. and {Lacour}, S. and {Kasper}, M.},
        title = "{A Giant Planet Imaged in the Disk of the Young Star {\ensuremath{\beta}} Pictoris}",
      journal = {Science},
         year = 2010,
        month = jul,
       volume = {329},
       number = {5987},
        pages = {57},
          doi = {10.1126/science.1187187},
archivePrefix = {arXiv},
       eprint = {1006.3314},
 primaryClass = {astro-ph.EP},
       adsurl = {https://ui.adsabs.harvard.edu/abs/2010Sci...329...57L}
}

@ARTICLE{Macintosh2015,
       author = {{Macintosh}, B. and {Graham}, J.~R. and {Barman}, T. and {De Rosa}, R.~J. and {Konopacky}, Q. and {Marley}, M.~S. and {Marois}, C. and {Nielsen}, E.~L. and {Pueyo}, L. and {Rajan}, A. and {Rameau}, J. and {Saumon}, D. and {Wang}, J.~J. and {Patience}, J. and {Ammons}, M. and {Arriaga}, P. and {Artigau}, E. and {Beckwith}, S. and {Brewster}, J. and {Bruzzone}, S. and {Bulger}, J. and {Burningham}, B. and {Burrows}, A.~S. and {Chen}, C. and {Chiang}, E. and {Chilcote}, J.~K. and {Dawson}, R.~I. and {Dong}, R. and {Doyon}, R. and {Draper}, Z.~H. and {Duch{\^e}ne}, G. and {Esposito}, T.~M. and {Fabrycky}, D. and {Fitzgerald}, M.~P. and {Follette}, K.~B. and {Fortney}, J.~J. and {Gerard}, B. and {Goodsell}, S. and {Greenbaum}, A.~Z. and {Hibon}, P. and {Hinkley}, S. and {Cotten}, T.~H. and {Hung}, L. -W. and {Ingraham}, P. and {Johnson-Groh}, M. and {Kalas}, P. and {Lafreniere}, D. and {Larkin}, J.~E. and {Lee}, J. and {Line}, M. and {Long}, D. and {Maire}, J. and {Marchis}, F. and {Matthews}, B.~C. and {Max}, C.~E. and {Metchev}, S. and {Millar-Blanchaer}, M.~A. and {Mittal}, T. and {Morley}, C.~V. and {Morzinski}, K.~M. and {Murray-Clay}, R. and {Oppenheimer}, R. and {Palmer}, D.~W. and {Patel}, R. and {Perrin}, M.~D. and {Poyneer}, L.~A. and {Rafikov}, R.~R. and {Rantakyr{\"o}}, F.~T. and {Rice}, E.~L. and {Rojo}, P. and {Rudy}, A.~R. and {Ruffio}, J. -B. and {Ruiz}, M.~T. and {Sadakuni}, N. and {Saddlemyer}, L. and {Salama}, M. and {Savransky}, D. and {Schneider}, A.~C. and {Sivaramakrishnan}, A. and {Song}, I. and {Soummer}, R. and {Thomas}, S. and {Vasisht}, G. and {Wallace}, J.~K. and {Ward-Duong}, K. and {Wiktorowicz}, S.~J. and {Wolff}, S.~G. and {Zuckerman}, B.},
        title = "{Discovery and spectroscopy of the young jovian planet 51 Eri b with the Gemini Planet Imager}",
      journal = {Science},
         year = 2015,
        month = oct,
       volume = {350},
       number = {6256},
        pages = {64-67},
          doi = {10.1126/science.aac5891},
archivePrefix = {arXiv},
       eprint = {1508.03084},
 primaryClass = {astro-ph.EP},
       adsurl = {https://ui.adsabs.harvard.edu/abs/2015Sci...350...64M}
}

@ARTICLE{alma2018,
       author = {{Ru{\'\i}z-Rodr{\'\i}guez}, D. and {Cieza}, L.~A. and {Williams}, J.~P. and {Andrews}, S.~M. and {Principe}, D.~A. and {Caceres}, C. and {Canovas}, H. and {Casassus}, S. and {Schreiber}, M.~R. and {Kastner}, J.~H.},
        title = "{ALMA survey of circumstellar discs in the young stellar cluster IC 348}",
      journal = {\mnras},
         year = 2018,
        month = aug,
       volume = {478},
       number = {3},
        pages = {3674-3692},
          doi = {10.1093/mnras/sty1351},
archivePrefix = {arXiv},
       eprint = {1805.07590},
 primaryClass = {astro-ph.SR},
       adsurl = {https://ui.adsabs.harvard.edu/abs/2018MNRAS.478.3674R}
}

@ARTICLE{Spiegel2012,
       author = {{Spiegel}, David S. and {Burrows}, Adam},
        title = "{Spectral and Photometric Diagnostics of Giant Planet Formation Scenarios}",
      journal = {\apj},
         year = 2012,
        month = feb,
       volume = {745},
       number = {2},
          eid = {174},
        pages = {174},
          doi = {10.1088/0004-637X/745/2/174},
archivePrefix = {arXiv},
       eprint = {1108.5172},
 primaryClass = {astro-ph.EP},
       adsurl = {https://ui.adsabs.harvard.edu/abs/2012ApJ...745..174S}
}

@ARTICLE{Marleau2014,
       author = {{Marleau}, G. -D. and {Cumming}, A.},
        title = "{Constraining the initial entropy of directly detected exoplanets}",
      journal = {\mnras},
         year = 2014,
        month = jan,
       volume = {437},
       number = {2},
        pages = {1378-1399},
          doi = {10.1093/mnras/stt1967},
archivePrefix = {arXiv},
       eprint = {1302.1517},
 primaryClass = {astro-ph.EP},
       adsurl = {https://ui.adsabs.harvard.edu/abs/2014MNRAS.437.1378M}
}

@ARTICLE{Bowler2015,
       author = {{Bowler}, Brendan P. and {Liu}, Michael C. and {Shkolnik}, Evgenya L. and {Tamura}, Motohide},
        title = "{Planets around Low-mass Stars (PALMS). IV. The Outer Architecture of M Dwarf Planetary Systems}",
      journal = {\apjs},
         year = 2015,
        month = jan,
       volume = {216},
       number = {1},
          eid = {7},
        pages = {7},
          doi = {10.1088/0067-0049/216/1/7},
archivePrefix = {arXiv},
       eprint = {1411.3722},
 primaryClass = {astro-ph.EP},
       adsurl = {https://ui.adsabs.harvard.edu/abs/2015ApJS..216....7B}
}

@ARTICLE{Baron2019,
       author = {{Baron}, Fr{\'e}d{\'e}rique and {Lafreni{\`e}re}, David and {Artigau}, {\'E}tienne and {Gagn{\'e}}, Jonathan and {Rameau}, Julien and {Delorme}, Philippe and {Naud}, Marie-Eve},
        title = "{Constraints on the Occurrence and Distribution of 1-20 M $_{Jup}$ Companions to Stars at Separations of 5-5000 au from a Compilation of Direct Imaging Surveys}",
      journal = {\aj},
         year = 2019,
        month = nov,
       volume = {158},
       number = {5},
          eid = {187},
        pages = {187},
          doi = {10.3847/1538-3881/ab4130},
archivePrefix = {arXiv},
       eprint = {1909.06255},
 primaryClass = {astro-ph.EP},
       adsurl = {https://ui.adsabs.harvard.edu/abs/2019AJ....158..187B}
}

@ARTICLE{Luhman2024,
       author = {{Luhman}, K.~L. and {Alves de Oliveira}, C. and {Baraffe}, I. and {Chabrier}, G. and {Geballe}, T.~R. and {Parker}, R.~J. and {Pendleton}, Y.~J. and {Tremblin}, P.},
        title = "{A JWST Survey for Planetary Mass Brown Dwarfs in IC 348}",
      journal = {\aj},
         year = 2024,
        month = jan,
       volume = {167},
       number = {1},
          eid = {19},
        pages = {19},
          doi = {10.3847/1538-3881/ad00b7},
       adsurl = {https://ui.adsabs.harvard.edu/abs/2024AJ....167...19L}
}

@ARTICLE{Aoyama2021,
       author = {{Aoyama}, Yuhiko and {Marleau}, Gabriel-Dominique and {Ikoma}, Masahiro and {Mordasini}, Christoph},
        title = "{Comparison of Planetary H{\ensuremath{\alpha}}-emission Models: A New Correlation with Accretion Luminosity}",
      journal = {\apjl},
         year = 2021,
        month = aug,
       volume = {917},
       number = {2},
          eid = {L30},
        pages = {L30},
          doi = {10.3847/2041-8213/ac19bd},
archivePrefix = {arXiv},
       eprint = {2108.01277},
 primaryClass = {astro-ph.EP},
       adsurl = {https://ui.adsabs.harvard.edu/abs/2021ApJ...917L..30A}
}

@ARTICLE{Duchene2013,
       author = {{Duch{\^e}ne}, Gaspard and {Kraus}, Adam},
        title = "{Stellar Multiplicity}",
      journal = {\araa},
         year = 2013,
        month = aug,
       volume = {51},
       number = {1},
        pages = {269-310},
          doi = {10.1146/annurev-astro-081710-102602},
archivePrefix = {arXiv},
       eprint = {1303.3028},
 primaryClass = {astro-ph.SR},
       adsurl = {https://ui.adsabs.harvard.edu/abs/2013ARA&A..51..269D}
}

@ARTICLE{Olivares2023,
       author = {{Olivares}, J. and {Bouy}, H. and {Miret-Roig}, N. and {Galli}, P.~A.~B. and {Sarro}, L.~M. and {Moraux}, E. and {Berihuete}, A.},
        title = "{The cosmic DANCe of Perseus. I. Membership, phase-space structure, mass, and energy distributions}",
      journal = {\aap},
         year = 2023,
        month = mar,
       volume = {671},
          eid = {A1},
        pages = {A1},
          doi = {10.1051/0004-6361/202245098},
archivePrefix = {arXiv},
       eprint = {2212.06291},
 primaryClass = {astro-ph.SR},
       adsurl = {https://ui.adsabs.harvard.edu/abs/2023A&A...671A...1O}
}

@BOOK{Binney2008,
       author = {{Binney}, James and {Tremaine}, Scott},
        title = "{Galactic Dynamics: Second Edition}",
         year = 2008,
       adsurl = {https://ui.adsabs.harvard.edu/abs/2008gady.book.....B}
}

@ARTICLE{Taylor2026,
       author = {{Taylor}, Aster G. and {Adams}, Fred C.},
        title = "{A retrieval framework for observationally constraining the parameters of circumplanetary disks}",
      journal = {\icarus},
         year = 2026,
        month = dec,
       volume = {460},
          eid = {117264},
        pages = {117264},
          doi = {10.1016/j.icarus.2026.117264},
archivePrefix = {arXiv},
       eprint = {2607.08026},
 primaryClass = {astro-ph.EP},
       adsurl = {https://ui.adsabs.harvard.edu/abs/2026Icar..46017264T}
}

@ARTICLE{Deacon2014,
       author = {{Deacon}, Niall R. and {Liu}, Michael C. and {Magnier}, Eugene A. and {Aller}, Kimberly M. and {Best}, William M.~J. and {Dupuy}, Trent and {Bowler}, Brendan P. and {Mann}, Andrew W. and {Redstone}, Joshua A. and {Burgett}, William S. and {Chambers}, Kenneth C. and {Draper}, Peter W. and {Flewelling}, H. and {Hodapp}, Klaus W. and {Kaiser}, Nick and {Kudritzki}, Rolf-Peter and {Morgan}, Jeff S. and {Metcalfe}, Nigel and {Price}, Paul A. and {Tonry}, John L. and {Wainscoat}, Richard J.},
        title = "{Wide Cool and Ultracool Companions to Nearby Stars from Pan-STARRS 1}",
      journal = {\apj},
         year = 2014,
        month = sep,
       volume = {792},
       number = {2},
          eid = {119},
        pages = {119},
          doi = {10.1088/0004-637X/792/2/119},
archivePrefix = {arXiv},
       eprint = {1407.2938},
 primaryClass = {astro-ph.SR},
       adsurl = {https://ui.adsabs.harvard.edu/abs/2014ApJ...792..119D}
}

@ARTICLE{Cottaar2015,
       author = {{Cottaar}, Michiel and {Covey}, Kevin R. and {Foster}, Jonathan B. and {Meyer}, Michael R. and {Tan}, Jonathan C. and {Nidever}, David L. and {Chojnowski}, S. Drew and {da Rio}, Nicola and {Flaherty}, Kevin M. and {Frinchaboy}, Peter M. and {Majewski}, Steve and {Skrutskie}, Michael F. and {Wilson}, John C. and {Zasowski}, Gail},
        title = "{IN-SYNC. III. The Dynamical State of IC 348 - A Super-virial Velocity Dispersion and a Puzzling Sign of Convergence}",
      journal = {\apj},
         year = 2015,
        month = jul,
       volume = {807},
       number = {1},
          eid = {27},
        pages = {27},
          doi = {10.1088/0004-637X/807/1/27},
archivePrefix = {arXiv},
       eprint = {1505.07504},
 primaryClass = {astro-ph.SR},
       adsurl = {https://ui.adsabs.harvard.edu/abs/2015ApJ...807...27C}
}

@ARTICLE{Lada1995,
       author = {{Lada}, Elizabeth A. and {Lada}, Charles J.},
        title = "{Near-Infrared Images of IC 348 and the Luminosity Functions of Young Embedded Star Clusters}",
      journal = {\aj},
         year = 1995,
        month = apr,
       volume = {109},
        pages = {1682},
          doi = {10.1086/117396},
       adsurl = {https://ui.adsabs.harvard.edu/abs/1995AJ....109.1682L}
}

@ARTICLE{Li2023,
       author = {{Li}, Ya-Ping and {Chen}, Yi-Xian and {Lin}, Douglas N.~C.},
        title = "{3D global simulations of accretion onto gap-opening planets: implications for circumplanetary disc structures and accretion rates}",
      journal = {\mnras},
         year = 2023,
        month = dec,
       volume = {526},
       number = {4},
        pages = {5346-5364},
          doi = {10.1093/mnras/stad3049},
archivePrefix = {arXiv},
       eprint = {2310.02822},
 primaryClass = {astro-ph.EP},
       adsurl = {https://ui.adsabs.harvard.edu/abs/2023MNRAS.526.5346L}
}

@ARTICLE{Davis2025,
       author = {{Davis}, C. Evan and {Fortney}, Jonathan J. and {Iyer}, Aishwarya and {Mukherjee}, Sagnick and {Morley}, Caroline V. and {Marley}, Mark S. and {Line}, Michael and {Muirhead}, Philip S.},
        title = "{The Sonora Substellar Atmosphere Models. VI. Red Diamondback: Extending Diamondback with SPHINX for Brown Dwarf Early Evolution}",
      journal = {\apj},
         year = 2025,
        month = dec,
       volume = {994},
       number = {2},
          eid = {198},
        pages = {198},
          doi = {10.3847/1538-4357/ae1015},
archivePrefix = {arXiv},
       eprint = {2510.08694},
 primaryClass = {astro-ph.SR},
       adsurl = {https://ui.adsabs.harvard.edu/abs/2025ApJ...994..198D}
}

@ARTICLE{Ward-Duong2015,
       author = {{Ward-Duong}, K. and {Patience}, J. and {De Rosa}, R.~J. and {Bulger}, J. and {Rajan}, A. and {Goodwin}, S.~P. and {Parker}, Richard J. and {McCarthy}, D.~W. and {Kulesa}, C.},
        title = "{The M-dwarfs in Multiples (MINMS) survey - I. Stellar multiplicity among low-mass stars within 15 pc}",
      journal = {\mnras},
         year = 2015,
        month = may,
       volume = {449},
       number = {3},
        pages = {2618-2637},
          doi = {10.1093/mnras/stv384},
archivePrefix = {arXiv},
       eprint = {1503.00724},
 primaryClass = {astro-ph.SR},
       adsurl = {https://ui.adsabs.harvard.edu/abs/2015MNRAS.449.2618W}
}

@ARTICLE{Bowler2012,
       author = {{Bowler}, Brendan P. and {Liu}, Michael C. and {Shkolnik}, Evgenya L. and {Dupuy}, Trent J. and {Cieza}, Lucas A. and {Kraus}, Adam L. and {Tamura}, Motohide},
        title = "{Planets around Low-mass Stars (PALMS). I. A Substellar Companion to the Young M Dwarf 1RXS J235133.3+312720}",
      journal = {\apj},
         year = 2012,
        month = jul,
       volume = {753},
       number = {2},
          eid = {142},
        pages = {142},
          doi = {10.1088/0004-637X/753/2/142},
archivePrefix = {arXiv},
       eprint = {1205.2084},
 primaryClass = {astro-ph.SR},
       adsurl = {https://ui.adsabs.harvard.edu/abs/2012ApJ...753..142B}
}

@ARTICLE{Plunkett2025,
       author = {{Plunkett}, Cailin and {Follette}, Katherine B. and {Marleau}, Gabriel-Dominique and {Nielsen}, Eric L.},
        title = "{Occurrence Rates of Accreting Companions from a New Method for Computing Emission-line Survey Sensitivity: Application to the H{\ensuremath{\alpha}} Giant Accreting Protoplanet Survey}",
      journal = {\aj},
         year = 2025,
        month = may,
       volume = {169},
       number = {5},
          eid = {262},
        pages = {262},
          doi = {10.3847/1538-3881/adc09d},
archivePrefix = {arXiv},
       eprint = {2408.01491},
 primaryClass = {astro-ph.EP},
       adsurl = {https://ui.adsabs.harvard.edu/abs/2025AJ....169..262P}
}

@ARTICLE{Launhardt2020,
       author = {{Launhardt}, R. and {Henning}, Th. and {Quirrenbach}, A. and {S{\'e}gransan}, D. and {Avenhaus}, H. and {van Boekel}, R. and {Brems}, S.~S. and {Cheetham}, A.~C. and {Cugno}, G. and {Girard}, J. and {Godoy}, N. and {Kennedy}, G.~M. and {Maire}, A. -L. and {Metchev}, S. and {M{\"u}ller}, A. and {Musso Barcucci}, A. and {Olofsson}, J. and {Pepe}, F. and {Quanz}, S.~P. and {Queloz}, D. and {Reffert}, S. and {Rickman}, E.~L. and {Ruh}, H.~L. and {Samland}, M.},
        title = "{ISPY-NACO Imaging Survey for Planets around Young stars. Survey description and results from the first 2.5 years of observations}",
      journal = {\aap},
         year = 2020,
        month = mar,
       volume = {635},
          eid = {A162},
        pages = {A162},
          doi = {10.1051/0004-6361/201937000},
archivePrefix = {arXiv},
       eprint = {2002.01807},
 primaryClass = {astro-ph.EP},
       adsurl = {https://ui.adsabs.harvard.edu/abs/2020A&A...635A.162L}
}

@ARTICLE{Cugno2023naco,
       author = {{Cugno}, G. and {Pearce}, T.~D. and {Launhardt}, R. and {Bonse}, M.~J. and {Ma}, J. and {Henning}, T. and {Quirrenbach}, A. and {S{\'e}gransan}, D. and {Matthews}, E.~C. and {Quanz}, S.~P. and {Kennedy}, G.~M. and {M{\"u}ller}, A. and {Reffert}, S. and {Rickman}, E.~L.},
        title = "{ISPY: NACO Imaging Survey for Planets around Young stars. The demographics of forming planets embedded in protoplanetary disks}",
      journal = {\aap},
         year = 2023,
        month = jan,
       volume = {669},
          eid = {A145},
        pages = {A145},
          doi = {10.1051/0004-6361/202244891},
archivePrefix = {arXiv},
       eprint = {2211.15434},
 primaryClass = {astro-ph.EP},
       adsurl = {https://ui.adsabs.harvard.edu/abs/2023A&A...669A.145C}
}

@ARTICLE{Aoyama2018_1dmodel,
       author = {{Aoyama}, Yuhiko and {Ikoma}, Masahiro and {Tanigawa}, Takayuki},
        title = "{Theoretical Model of Hydrogen Line Emission from Accreting Gas Giants}",
      journal = {\apj},
         year = 2018,
        month = oct,
       volume = {866},
       number = {2},
          eid = {84},
        pages = {84},
          doi = {10.3847/1538-4357/aadc11},
archivePrefix = {arXiv},
       eprint = {1808.06776},
 primaryClass = {astro-ph.EP},
       adsurl = {https://ui.adsabs.harvard.edu/abs/2018ApJ...866...84A}
}

@ARTICLE{Vigan2021,
       author = {{Vigan}, A. and {Fontanive}, C. and {Meyer}, M. and {Biller}, B. and {Bonavita}, M. and {Feldt}, M. and {Desidera}, S. and {Marleau}, G. -D. and {Emsenhuber}, A. and {Galicher}, R. and {Rice}, K. and {Forgan}, D. and {Mordasini}, C. and {Gratton}, R. and {Le Coroller}, H. and {Maire}, A. -L. and {Cantalloube}, F. and {Chauvin}, G. and {Cheetham}, A. and {Hagelberg}, J. and {Lagrange}, A. -M. and {Langlois}, M. and {Bonnefoy}, M. and {Beuzit}, J. -L. and {Boccaletti}, A. and {D'Orazi}, V. and {Delorme}, P. and {Dominik}, C. and {Henning}, Th. and {Janson}, M. and {Lagadec}, E. and {Lazzoni}, C. and {Ligi}, R. and {Menard}, F. and {Mesa}, D. and {Messina}, S. and {Moutou}, C. and {M{\"u}ller}, A. and {Perrot}, C. and {Samland}, M. and {Schmid}, H.~M. and {Schmidt}, T. and {Sissa}, E. and {Turatto}, M. and {Udry}, S. and {Zurlo}, A. and {Abe}, L. and {Antichi}, J. and {Asensio-Torres}, R. and {Baruffolo}, A. and {Baudoz}, P. and {Baudrand}, J. and {Bazzon}, A. and {Blanchard}, P. and {Bohn}, A.~J. and {Brown Sevilla}, S. and {Carbillet}, M. and {Carle}, M. and {Cascone}, E. and {Charton}, J. and {Claudi}, R. and {Costille}, A. and {De Caprio}, V. and {Delboulb{\'e}}, A. and {Dohlen}, K. and {Engler}, N. and {Fantinel}, D. and {Feautrier}, P. and {Fusco}, T. and {Gigan}, P. and {Girard}, J.~H. and {Giro}, E. and {Gisler}, D. and {Gluck}, L. and {Gry}, C. and {Hubin}, N. and {Hugot}, E. and {Jaquet}, M. and {Kasper}, M. and {Le Mignant}, D. and {Llored}, M. and {Madec}, F. and {Magnard}, Y. and {Martinez}, P. and {Maurel}, D. and {M{\"o}ller-Nilsson}, O. and {Mouillet}, D. and {Moulin}, T. and {Orign{\'e}}, A. and {Pavlov}, A. and {Perret}, D. and {Petit}, C. and {Pragt}, J. and {Puget}, P. and {Rabou}, P. and {Ramos}, J. and {Rickman}, E.~L. and {Rigal}, F. and {Rochat}, S. and {Roelfsema}, R. and {Rousset}, G. and {Roux}, A. and {Salasnich}, B. and {Sauvage}, J. -F. and {Sevin}, A. and {Soenke}, C. and {Stadler}, E. and {Suarez}, M. and {Wahhaj}, Z. and {Weber}, L. and {Wildi}, F.},
        title = "{The SPHERE infrared survey for exoplanets (SHINE). III. The demographics of young giant exoplanets below 300 au with SPHERE}",
      journal = {\aap},
         year = 2021,
        month = jul,
       volume = {651},
          eid = {A72},
        pages = {A72},
          doi = {10.1051/0004-6361/202038107},
archivePrefix = {arXiv},
       eprint = {2007.06573},
 primaryClass = {astro-ph.EP},
       adsurl = {https://ui.adsabs.harvard.edu/abs/2021A&A...651A..72V}
}

@ARTICLE{Nielsen2019,
       author = {{Nielsen}, Eric L. and {De Rosa}, Robert J. and {Macintosh}, Bruce and {Wang}, Jason J. and {Ruffio}, Jean-Baptiste and {Chiang}, Eugene and {Marley}, Mark S. and {Saumon}, Didier and {Savransky}, Dmitry and {Ammons}, S. Mark and {Bailey}, Vanessa P. and {Barman}, Travis and {Blain}, C{\'e}lia and {Bulger}, Joanna and {Burrows}, Adam and {Chilcote}, Jeffrey and {Cotten}, Tara and {Czekala}, Ian and {Doyon}, Rene and {Duch{\^e}ne}, Gaspard and {Esposito}, Thomas M. and {Fabrycky}, Daniel and {Fitzgerald}, Michael P. and {Follette}, Katherine B. and {Fortney}, Jonathan J. and {Gerard}, Benjamin L. and {Goodsell}, Stephen J. and {Graham}, James R. and {Greenbaum}, Alexandra Z. and {Hibon}, Pascale and {Hinkley}, Sasha and {Hirsch}, Lea A. and {Hom}, Justin and {Hung}, Li-Wei and {Dawson}, Rebekah Ilene and {Ingraham}, Patrick and {Kalas}, Paul and {Konopacky}, Quinn and {Larkin}, James E. and {Lee}, Eve J. and {Lin}, Jonathan W. and {Maire}, J{\'e}r{\^o}me and {Marchis}, Franck and {Marois}, Christian and {Metchev}, Stanimir and {Millar-Blanchaer}, Maxwell A. and {Morzinski}, Katie M. and {Oppenheimer}, Rebecca and {Palmer}, David and {Patience}, Jennifer and {Perrin}, Marshall and {Poyneer}, Lisa and {Pueyo}, Laurent and {Rafikov}, Roman R. and {Rajan}, Abhijith and {Rameau}, Julien and {Rantakyr{\"o}}, Fredrik T. and {Ren}, Bin and {Schneider}, Adam C. and {Sivaramakrishnan}, Anand and {Song}, Inseok and {Soummer}, Remi and {Tallis}, Melisa and {Thomas}, Sandrine and {Ward-Duong}, Kimberly and {Wolff}, Schuyler},
        title = "{The Gemini Planet Imager Exoplanet Survey: Giant Planet and Brown Dwarf Demographics from 10 to 100 au}",
      journal = {\aj},
         year = 2019,
        month = jul,
       volume = {158},
       number = {1},
          eid = {13},
        pages = {13},
          doi = {10.3847/1538-3881/ab16e9},
archivePrefix = {arXiv},
       eprint = {1904.05358},
 primaryClass = {astro-ph.EP},
       adsurl = {https://ui.adsabs.harvard.edu/abs/2019AJ....158...13N}
}

@ARTICLE{Kounkel2019,
       author = {{Kounkel}, Marina and {Covey}, Kevin and {Moe}, Maxwell and {Kratter}, Kaitlin M. and {Su{\'a}rez}, Genaro and {Stassun}, Keivan G. and {Rom{\'a}n-Z{\'u}{\~n}iga}, Carlos and {Hernandez}, Jesus and {Kim}, Jinyoung Serena and {Pe{\~n}a Ram{\'\i}rez}, Karla and {Roman-Lopes}, Alexandre and {Stringfellow}, Guy S. and {Jaehnig}, Karl O. and {Borissova}, Jura and {Tofflemire}, Benjamin and {Krolikowski}, Daniel and {Rizzuto}, Aaron and {Kraus}, Adam and {Badenes}, Carles and {Longa-Pe{\~n}a}, Pen{\'e}lope and {G{\'o}mez Maqueo Chew}, Yilen and {Barba}, Rodolfo and {Nidever}, David L. and {Brown}, Cody and {De Lee}, Nathan and {Pan}, Kaike and {Bizyaev}, Dmitry and {Oravetz}, Daniel and {Oravetz}, Audrey},
        title = "{Close Companions around Young Stars}",
      journal = {\aj},
         year = 2019,
        month = may,
       volume = {157},
       number = {5},
          eid = {196},
        pages = {196},
          doi = {10.3847/1538-3881/ab13b1},
archivePrefix = {arXiv},
       eprint = {1903.10523},
 primaryClass = {astro-ph.SR},
       adsurl = {https://ui.adsabs.harvard.edu/abs/2019AJ....157..196K}
}

@ARTICLE{Stone2018,
       author = {{Stone}, Jordan M. and {Skemer}, Andrew J. and {Hinz}, Philip M. and {Bonavita}, Mariangela and {Kratter}, Kaitlin M. and {Maire}, Anne-Lise and {Defrere}, Denis and {Bailey}, Vanessa P. and {Spalding}, Eckhart and {Leisenring}, Jarron M. and {Desidera}, S. and {Bonnefoy}, M. and {Biller}, Beth and {Woodward}, Charles E. and {Henning}, Th. and {Skrutskie}, Michael F. and {Eisner}, J.~A. and {Crepp}, Justin R. and {Patience}, Jennifer and {Weigelt}, Gerd and {De Rosa}, Robert J. and {Schlieder}, Joshua and {Brandner}, Wolfgang and {Apai}, D{\'a}niel and {Su}, Kate and {Ertel}, Steve and {Ward-Duong}, Kimberly and {Morzinski}, Katie M. and {Schertl}, Dieter and {Hofmann}, Karl-Heinz and {Close}, Laird M. and {Brems}, Stefan S. and {Fortney}, Jonathan J. and {Oza}, Apurva and {Buenzli}, Esther and {Bass}, Brandon},
        title = "{The LEECH Exoplanet Imaging Survey: Limits on Planet Occurrence Rates under Conservative Assumptions}",
      journal = {\aj},
         year = 2018,
        month = dec,
       volume = {156},
       number = {6},
          eid = {286},
        pages = {286},
          doi = {10.3847/1538-3881/aaec00},
archivePrefix = {arXiv},
       eprint = {1810.10560},
 primaryClass = {astro-ph.EP},
       adsurl = {https://ui.adsabs.harvard.edu/abs/2018AJ....156..286S}
}

@ARTICLE{Matthews2024,
       author = {{Matthews}, E.~C. and {Carter}, A.~L. and {Pathak}, P. and {Morley}, C.~V. and {Phillips}, M.~W. and {P.~M.}, S. Krishanth and {Feng}, F. and {Bonse}, M.~J. and {Boogaard}, L.~A. and {Burt}, J.~A. and {Crossfield}, I.~J.~M. and {Douglas}, E.~S. and {Henning}, Th. and {Hom}, J. and {Ko}, C. -L. and {Kasper}, M. and {Lagrange}, A. -M. and {Petit dit de la Roche}, D. and {Philipot}, F.},
        title = "{A temperate super-Jupiter imaged with JWST in the mid-infrared}",
      journal = {\nat},
         year = 2024,
        month = sep,
       volume = {633},
       number = {8031},
        pages = {789-792},
          doi = {10.1038/s41586-024-07837-8},
       adsurl = {https://ui.adsabs.harvard.edu/abs/2024Natur.633..789M}
}

@ARTICLE{Vigan2017,
       author = {{Vigan}, A. and {Bonavita}, M. and {Biller}, B. and {Forgan}, D. and {Rice}, K. and {Chauvin}, G. and {Desidera}, S. and {Meunier}, J. -C. and {Delorme}, P. and {Schlieder}, J.~E. and {Bonnefoy}, M. and {Carson}, J. and {Covino}, E. and {Hagelberg}, J. and {Henning}, T. and {Janson}, M. and {Lagrange}, A. -M. and {Quanz}, S.~P. and {Zurlo}, A. and {Beuzit}, J. -L. and {Boccaletti}, A. and {Buenzli}, E. and {Feldt}, M. and {Girard}, J.~H.~V. and {Gratton}, R. and {Kasper}, M. and {Le Coroller}, H. and {Mesa}, D. and {Messina}, S. and {Meyer}, M. and {Montagnier}, G. and {Mordasini}, C. and {Mouillet}, D. and {Moutou}, C. and {Reggiani}, M. and {Segransan}, D. and {Thalmann}, C.},
        title = "{The VLT/NaCo large program to probe the occurrence of exoplanets and brown dwarfs at wide orbits. IV. Gravitational instability rarely forms wide, giant planets}",
      journal = {\aap},
         year = 2017,
        month = jul,
       volume = {603},
          eid = {A3},
        pages = {A3},
          doi = {10.1051/0004-6361/201630133},
archivePrefix = {arXiv},
       eprint = {1703.05322},
 primaryClass = {astro-ph.EP},
       adsurl = {https://ui.adsabs.harvard.edu/abs/2017A&A...603A...3V}
}

@ARTICLE{Herczeg2008,
       author = {{Herczeg}, Gregory J. and {Hillenbrand}, Lynne A.},
        title = "{UV Excess Measures of Accretion onto Young Very Low Mass Stars and Brown Dwarfs}",
      journal = {\apj},
         year = 2008,
        month = jul,
       volume = {681},
       number = {1},
        pages = {594-625},
          doi = {10.1086/586728},
archivePrefix = {arXiv},
       eprint = {0801.3525},
 primaryClass = {astro-ph},
       adsurl = {https://ui.adsabs.harvard.edu/abs/2008ApJ...681..594H}
}

@ARTICLE{Herczeg2009,
       author = {{Herczeg}, Gregory J. and {Cruz}, Kelle L. and {Hillenbrand}, Lynne A.},
        title = "{Measuring Tiny Mass Accretion Rates Onto Young Brown Dwarfs}",
      journal = {\apj},
         year = 2009,
        month = may,
       volume = {696},
       number = {2},
        pages = {1589-1599},
          doi = {10.1088/0004-637X/696/2/1589},
archivePrefix = {arXiv},
       eprint = {0901.3684},
 primaryClass = {astro-ph.SR},
       adsurl = {https://ui.adsabs.harvard.edu/abs/2009ApJ...696.1589H}
}

@ARTICLE{Zhou2014,
       author = {{Zhou}, Yifan and {Herczeg}, Gregory J. and {Kraus}, Adam L. and {Metchev}, Stanimir and {Cruz}, Kelle L.},
        title = "{Accretion onto Planetary Mass Companions of Low-mass Young Stars}",
      journal = {\apjl},
         year = 2014,
        month = mar,
       volume = {783},
       number = {1},
          eid = {L17},
        pages = {L17},
          doi = {10.1088/2041-8205/783/1/L17},
archivePrefix = {arXiv},
       eprint = {1401.6545},
 primaryClass = {astro-ph.SR},
       adsurl = {https://ui.adsabs.harvard.edu/abs/2014ApJ...783L..17Z}
}

@ARTICLE{Herbig1998,
       author = {{Herbig}, G.~H.},
        title = "{The Young Cluster IC 348}",
      journal = {\apj},
         year = 1998,
        month = apr,
       volume = {497},
       number = {2},
        pages = {736-758},
          doi = {10.1086/305500},
       adsurl = {https://ui.adsabs.harvard.edu/abs/1998ApJ...497..736H}
}

@ARTICLE{zhang2020,
       author = {{Zhang}, Keming and {Bloom}, Joshua S.},
        title = "{deepCR: Cosmic Ray Rejection with Deep Learning}",
      journal = {\apj},
         year = 2020,
        month = jan,
       volume = {889},
       number = {1},
          eid = {24},
        pages = {24},
          doi = {10.3847/1538-4357/ab3fa6},
archivePrefix = {arXiv},
       eprint = {1907.09500},
 primaryClass = {astro-ph.IM},
       adsurl = {https://ui.adsabs.harvard.edu/abs/2020ApJ...889...24Z}
}

@ARTICLE{Bowler2011,
       author = {{Bowler}, Brendan P. and {Liu}, Michael C. and {Kraus}, Adam L. and {Mann}, Andrew W. and {Ireland}, Michael J.},
        title = "{A Disk around the Planetary-mass Companion GSC 06214-00210 b: Clues about the Formation of Gas Giants on Wide Orbits}",
      journal = {\apj},
         year = 2011,
        month = dec,
       volume = {743},
       number = {2},
          eid = {148},
        pages = {148},
          doi = {10.1088/0004-637X/743/2/148},
archivePrefix = {arXiv},
       eprint = {1109.5693},
 primaryClass = {astro-ph.EP},
       adsurl = {https://ui.adsabs.harvard.edu/abs/2011ApJ...743..148B}
}

@INCOLLECTION{Pagul2024,
       author = {{Pagul}, Amanda and {Rivera}, Isabel},
        title = "{WFC3 Data Handbook v. 6}",
    booktitle = {WFC3 Data Handbook v. 6},
         year = 2024,
       volume = {6},
        pages = {6},
       adsurl = {https://ui.adsabs.harvard.edu/abs/2024wfcd.book....6P}
}

@ARTICLE{Muzerolle2005,
       author = {{Muzerolle}, James and {Luhman}, Kevin L. and {Brice{\~n}o}, C{\'e}sar and {Hartmann}, Lee and {Calvet}, Nuria},
        title = "{Measuring Accretion in Young Substellar Objects: Approaching the Planetary Mass Regime}",
      journal = {\apj},
         year = 2005,
        month = jun,
       volume = {625},
       number = {2},
        pages = {906-912},
          doi = {10.1086/429483},
archivePrefix = {arXiv},
       eprint = {astro-ph/0502023},
 primaryClass = {astro-ph},
       adsurl = {https://ui.adsabs.harvard.edu/abs/2005ApJ...625..906M}
}

@ARTICLE{2011PASP..123..622B,
       author = {{Bellini}, A. and {Anderson}, J. and {Bedin}, L.~R.},
        title = "{Astrometry and Photometry with HST WFC3. II. Improved Geometric-Distortion Corrections for 10 Filters of the UVIS Channel}",
      journal = {\pasp},
         year = 2011,
        month = may,
       volume = {123},
       number = {903},
        pages = {622},
          doi = {10.1086/659878},
archivePrefix = {arXiv},
       eprint = {1102.5218},
 primaryClass = {astro-ph.IM},
       adsurl = {https://ui.adsabs.harvard.edu/abs/2011PASP..123..622B}
}

@ARTICLE{2021PASP..133f4505C,
       author = {{Casetti-Dinescu}, Dana I. and {Girard}, Terrence M. and {Kozhurina-Platais}, Vera and {Platais}, Imants and {Anderson}, Jay and {Horch}, Elliott P.},
        title = "{A Comprehensive Astrometric Calibration of HST's WFPC2. I. Distortion Mapping}",
      journal = {\pasp},
         year = 2021,
        month = jun,
       volume = {133},
       number = {1024},
          eid = {064505},
        pages = {064505},
          doi = {10.1088/1538-3873/abf32c},
archivePrefix = {arXiv},
       eprint = {2105.02330},
 primaryClass = {astro-ph.IM},
       adsurl = {https://ui.adsabs.harvard.edu/abs/2021PASP..133f4505C}
}

@ARTICLE{Bowler2018,
       author = {{Bowler}, Brendan P. and {Dupuy}, Trent J. and {Endl}, Michael and {Cochran}, William D. and {MacQueen}, Phillip J. and {Fulton}, Benjamin J. and {Petigura}, Erik A. and {Howard}, Andrew W. and {Hirsch}, Lea and {Kratter}, Kaitlin M. and {Crepp}, Justin R. and {Biller}, Beth A. and {Johnson}, Marshall C. and {Wittenmyer}, Robert A.},
        title = "{Orbit and Dynamical Mass of the Late-T Dwarf GL 758 B}",
      journal = {\aj},
         year = 2018,
        month = apr,
       volume = {155},
       number = {4},
          eid = {159},
        pages = {159},
          doi = {10.3847/1538-3881/aab2a6},
archivePrefix = {arXiv},
       eprint = {1802.10126},
 primaryClass = {astro-ph.EP},
       adsurl = {https://ui.adsabs.harvard.edu/abs/2018AJ....155..159B}
}

@ARTICLE{Lachapelle2015,
       author = {{Lachapelle}, Fran{\c{c}}ois-Ren{\'e} and {Lafreni{\`e}re}, David and {Gagn{\'e}}, Jonathan and {Jayawardhana}, Ray and {Janson}, Markus and {Helling}, Christiane and {Witte}, Soeren},
        title = "{Characterization of Low-mass, Wide-separation Substellar Companions to Stars in Upper Scorpius: Near-infrared Photometry and Spectroscopy}",
      journal = {\apj},
         year = 2015,
        month = mar,
       volume = {802},
       number = {1},
          eid = {61},
        pages = {61},
          doi = {10.1088/0004-637X/802/1/61},
archivePrefix = {arXiv},
       eprint = {1503.07586},
 primaryClass = {astro-ph.SR},
       adsurl = {https://ui.adsabs.harvard.edu/abs/2015ApJ...802...61L}
}

@ARTICLE{Zhou2021,
       author = {{Zhou}, Yifan and {Bowler}, Brendan P. and {Wagner}, Kevin R. and {Schneider}, Glenn and {Apai}, D{\'a}niel and {Kraus}, Adam L. and {Close}, Laird M. and {Herczeg}, Gregory J. and {Fang}, Min},
        title = "{Hubble Space Telescope UV and H{\ensuremath{\alpha}} Measurements of the Accretion Excess Emission from the Young Giant Planet PDS 70 b}",
      journal = {\aj},
         year = 2021,
        month = may,
       volume = {161},
       number = {5},
          eid = {244},
        pages = {244},
          doi = {10.3847/1538-3881/abeb7a},
archivePrefix = {arXiv},
       eprint = {2104.13934},
 primaryClass = {astro-ph.EP},
       adsurl = {https://ui.adsabs.harvard.edu/abs/2021AJ....161..244Z}
}

@ARTICLE{Balmer2022,
       author = {{Balmer}, William O. and {Follette}, Katherine B. and {Close}, Laird M. and {Males}, Jared R. and {De Rosa}, Robert J. and {Adams Redai}, J{\'e}a I. and {Watson}, Alex and {Weinberger}, Alycia J. and {Morzinski}, Katie M. and {Morales}, Julio and {Ward-Duong}, Kimberly and {Pueyo}, Laurent},
        title = "{Improved Orbital Constraints and H{\ensuremath{\alpha}} Photometric Monitoring of the Directly Imaged Protoplanet Analog HD 142527 B}",
      journal = {\aj},
         year = 2022,
        month = jul,
       volume = {164},
       number = {1},
          eid = {29},
        pages = {29},
          doi = {10.3847/1538-3881/ac73f4},
archivePrefix = {arXiv},
       eprint = {2206.00687},
 primaryClass = {astro-ph.EP},
       adsurl = {https://ui.adsabs.harvard.edu/abs/2022AJ....164...29B}
}

@ARTICLE{Bowler2016,
       author = {{Bowler}, Brendan P.},
        title = "{Imaging Extrasolar Giant Planets}",
      journal = {\pasp},
         year = 2016,
        month = oct,
       volume = {128},
       number = {968},
        pages = {102001},
          doi = {10.1088/1538-3873/128/968/102001},
archivePrefix = {arXiv},
       eprint = {1605.02731},
 primaryClass = {astro-ph.EP},
       adsurl = {https://ui.adsabs.harvard.edu/abs/2016PASP..128j2001B}
}

@ARTICLE{DeRosa2023,
       author = {{De Rosa}, Robert J. and {Nielsen}, Eric L. and {Wahhaj}, Zahed and {Ruffio}, Jean-Baptiste and {Kalas}, Paul G. and {Peck}, Anne E. and {Hirsch}, Lea A. and {Roberson}, William},
        title = "{Direct imaging discovery of a super-Jovian around the young Sun-like star AF Leporis}",
      journal = {\aap},
         year = 2023,
        month = apr,
       volume = {672},
          eid = {A94},
        pages = {A94},
          doi = {10.1051/0004-6361/202345877},
archivePrefix = {arXiv},
       eprint = {2302.06332},
 primaryClass = {astro-ph.EP},
       adsurl = {https://ui.adsabs.harvard.edu/abs/2023A&A...672A..94D}
}
\bibliographystyle{aasjournal}

\end{document}